\documentclass{amsart}

\usepackage{slashed}
\usepackage{mathtools}
\usepackage{float}
\usepackage{amsmath}
\usepackage{amsfonts}
\usepackage{amssymb}
\usepackage{graphicx}
\usepackage{hyperref}
\usepackage{mathrsfs}
\usepackage{pb-diagram}
\usepackage{epstopdf}
\usepackage{amsmath,amsfonts,amsthm,enumerate,amscd,latexsym,curves}
\usepackage{bbm}
\usepackage{epsfig,epsf,xypic,epic}
\usepackage{caption}
\usepackage{subcaption}
\usepackage{tikz}
\usepackage{geometry}
\usetikzlibrary{matrix,arrows,decorations.pathmorphing}
\usetikzlibrary{cd}
\usepackage{tikz-cd}
\usepackage{enumitem}
\usepackage{comment}
\usepackage{todonotes}
\makeatletter
\newcommand{\xslalph}[1]{\expandafter\@xslalph\csname c@#1\endcsname}
\newcommand{\@xslalph}[1]{
    \ifcase#1\or a\or b\or c\or \or d\or e\or f\or g\or h\or i
    \or j\or k\or l\or m\or n\or o\or p\or r\or s\or 
    \or t\or u\or v\or z\or \v{z}
    \else\@ctrerr\fi
}
\AddEnumerateCounter{\xslalph}{\@xslalph}{m}
\makeatother

\usetikzlibrary{matrix,arrows,decorations.pathmorphing}

\theoremstyle{theorem}
\newtheorem{theorem}{Theorem}[section]

\newtheorem{lemma}[theorem]{Lemma}
\newtheorem{corollary}[theorem]{Corollary}
\newtheorem{proposition}[theorem]{Proposition}

\theoremstyle{definition}
\newtheorem{definition}[theorem]{Definition}

\newtheorem{assumption}[theorem]{Assumption}

\newtheorem{remark}[theorem]{Remark}

\numberwithin{equation}{section}

\newcommand{\Id}{\mathrm{Id}}

\newcommand{\im}{\mathrm{Im}}
\newcommand{\re}{\mathrm{Re}}

\newcommand{\End}{\mathrm{End}}

\newcommand{\lcm}{\mathrm{lcm}}
\newcommand{\uf}{\mathrm{uf}}

\newcommand{\Li}{\mathrm{Li}}

\newcommand{\rank}{\mathrm{rank}}
\newcommand{\Pf}{\mathrm{Pf}}

\newcommand{\nc}{\mathrm{nc}}

\newcommand{\Span}{\mathrm{Span}}

\newcommand{\Hom}{\mathrm{Hom}}

\newcommand{\pd}[2]{\frac{\partial #1}{\partial #2}}

\newcommand{\inner}[1]{\left\langle #1\right\rangle}

\newcommand{\bb}[1]{\mathbb{#1}}

\newcommand{\cu}[1]{\mathcal{#1}}
\newcommand{\til}[1]{\widetilde{#1}}
\newcommand{\msc}[1]{\mathscr{#1}}

\newcommand{\mf}[1]{\mathfrak{#1}}

\newcommand{\Spec}{\mathrm{Spec}}

\def\Hom{\text{\rm Hom}}

\newif\ifshow 
\showfalse 

\ifshow
  \includecomment{wrap}
\else
  \excludecomment{wrap} 
\fi

\renewcommand{\arraystretch}{1}
\begin{document}

\title[Representations of quantum cluster algebras via branes and mirror symmetry]{Representations of quantum cluster algebras via branes and mirror symmetry}

\author[Suen and Yau]{Yat-Hin Suen and YuTung Yau}

\address{Department of Mathematics, National Cheng Kung University, Tainan City, Taiwan}
\email{yhsuen@gs.ncku.edu.tw}
\address{Yau Mathematical Sciences Center, Tsinghua University, Beijing, China}
\email{ytyau@tsinghua.edu.cn}

\thanks{}

\maketitle

\begin{abstract}
Under a non-degeneracy and integrality assumption on Fock--Goncharov dual cluster varieties $\mathcal A_\Gamma$ and $\mathcal X_{\Gamma^\vee}$, we construct space-filling coisotropic A-branes
$\mathcal B_{cc}^{(k)}$ on
$\mathcal X_{\Gamma^\vee}$ and proposed mirror
B-branes $\check{\mathcal B}_{cc}^{(k)}$ on
$\mathcal A_\Gamma$, for each level $k \in \mathbb{Z}_{>0}$. Our construction combines local SYZ
transforms, brane quantization, and gluing across cluster mutations in the complex analytic setting. We define $\Hom_A(\mathcal{B}_{cc}^{(k)},\mathcal{B}_{cc}^{(k)})$ through a \v{C}ech complex of analytic quantum
tori at roots of unity and construct a graded algebra isomorphism with $\Hom_B(\check{\mathcal{B}}_{cc}^{(k)},\check{\mathcal{B}}_{cc}^{(k)})$. For the positive locus
$\cu{X}_{\Gamma^\vee}(\bb{R}_{>0})\subset\mathcal X_{\Gamma^\vee}$, we also construct the degree-zero morphism space
$\operatorname{Hom}_A^0(X_{\Gamma^\vee}(\bb{R}_{>0}),\mathcal B_{cc}^{(k)})$
and identify it with
$\operatorname{Hom}_B^0(\mathcal O_{\mathcal A_\Gamma},
\check{\mathcal B}_{cc}^{(k)})$ as a module under
the endomorphism-algebra correspondence.
These results give a mirror-symmetry interpretation
of root-of-unity cluster quantization, its large
center, and the dilogarithmic gluing data.
Finally, we establish WKB asymptotics comparing
the transition operators defining $\operatorname{Hom}_A^0(\cu{X}_{\Gamma^\vee}(\bb{R}_{>0}),\mathcal B_{cc}^{(k)})$ with the mutations gluing $\cu{X}_{\Gamma^\vee}(\bb{R}_{>0})$.
\end{abstract}

\section{Introduction}
Cluster varieties, introduced by Fock and Goncharov \cite{FocGon2009a}, are constructed by gluing algebraic tori through mutations. Their connections with mirror symmetry \cite{ArgBou2023,GamLe2022,GroHacKee_cluster15,GroHacKeeKon2018} motivate viewing the Fock--Goncharov dual cluster varieties $\cu{A}_\Gamma$ and $\cu{X}_{\Gamma^\vee}$ as mirror partners, where $\Gamma$ denotes a collection of \emph{fixed data} defined by Gross-Hacking--Keel \cite{GroHacKee_cluster15} and $\Gamma^\vee$ its Langlands dual. This perspective has proved fruitful, for example in advancing the canonical-basis conjectures of Fock--Goncharov \cite{GroHacKeeKon2018}.

Cluster mutations also exhibit rich connections with
dilogarithms and quantization, already prominent in the work of Fock--Goncharov \cite{FocGon2009a}. A particularly striking phenomenon is that the canonical quantization of the $\cu{X}$-cluster variety acquires a large center at roots of unity.
These motivate the following question:
\begin{center}
    \emph{how do dilogarithms, quantization, and the large-center phenomenon fit into a mirror-symmetry picture?}
\end{center}

In this paper, we provide such a picture through
a dictionary relating these phenomena to the geometry
of branes, drawing on SYZ mirror symmetry \cite{SYZ}
and brane quantization \cite{GukWit2009}. Throughout,
we impose the following assumption, stated precisely
in Assumption \ref{ass:nondeg}.

\begin{assumption}[Informal form]
    The skew-symmetric pairing $h$ in the fixed data $\Gamma$ is non-degenerate and satisfies an integrality condition.
\end{assumption}

We work in the complex analytic setting, using the same notation for the cluster varieties and their analytifications, which are complex manifolds under our standing assumption. The non-degeneracy of $h$ makes
the natural holomorphic Poisson structure on
$\cu{X}_{\Gamma^\vee}$ non-degenerate, whose inverse gives a holomorphic symplectic form $\Omega$. Motivated by brane quantization, we introduce a positive integer $k$, called the \emph{level}. For each level $k$, we equip the Fock--Goncharov
dual pair with the geometric structures
\[
\left(\cu{X}_{\Gamma^\vee},k\omega\right)
\qquad\text{and}\qquad
\left(\cu{A}_\Gamma,J\right),
\]
where $\omega =\operatorname{Im}\Omega$ and $J$ is the standard complex structure on $\cu{A}_\Gamma$. Our proposed mirror relationship of this pair is motivated by a local SYZ description. Using $k$-dependent identifications with torus fibrations, the seed charts corresponding to each vertex of the mutation tree form a semi-flat SYZ mirror pair. Cluster mutations, however, generally do not preserve these local torus fibrations.

On these spaces, we construct a space-filling A-brane $\cu{B}_{cc}^{(k)}$ and a space-filling B-brane $\check{\cu{B}}_{cc}^{(k)}$, respectively, by gluing local models over the seed charts. Here the integrality condition in our standing assumption ensures the existence of the local A-branes. The mirror correspondence between these local models was studied at the level of branes in
\cite{ChaLeuZha2018} and at the level of morphisms in
\cite{ChaLeuLiSueYau2026} (see also \cite{SueYau2026}). We interpret the resulting
global branes as mirror partners. Supporting this
interpretation, we show that the local mirror
transforms of endomorphisms from
\cite{ChaLeuLiSueYau2026} glue to a global transform,
yielding our first main result.

\begin{theorem}
For every $k\in\mathbb{Z}_{>0}$, the global mirror
transform defines a graded algebra isomorphism
\[
\Phi^{(k)}:
\operatorname{Hom}_{A}
(\cu{B}_{cc}^{(k)},\cu{B}_{cc}^{(k)})
\xrightarrow{\sim}
\operatorname{Hom}_{B}
(\check{\cu{B}}_{cc}^{(k)},
      \check{\cu{B}}_{cc}^{(k)})
\]
between the A-model and B-model endomorphism algebras
of these branes.
\end{theorem}

A distinctive feature of our construction is that the A-brane $\cu{B}_{cc}^{(k)}$ is non-Lagrangian. It belongs to the class of \emph{coisotropic A-branes} introduced by Kapustin and Orlov \cite{KapOrl2003}, who argued that the
A-model category must include such objects beyond Lagrangian branes to accommodate homological mirror symmetry in general. 

A rank-one space-filling coisotropic A-brane on a symplectic manifold $(X,\omega_X)$ consists of a $U(1)$-line bundle $L$ over its support $X$ with a unitary connection $\nabla$ such that $F_\nabla+\sqrt{-1}\,\omega_X$ is a holomorphic symplectic form for the induced complex structure on $X$. Here $F_\nabla$ is the real normalized curvature of $\nabla$. In our construction, 
$$\cu{B}_{cc}^{(k)} = (\cu{X}_{\Gamma^\vee}, L^{\otimes k}, \nabla^{\otimes k}),$$
for some $k$-independent $U(1)$-line bundle $(L, \nabla)$ on $\cu{X}_{\Gamma^\vee}$ satisfying $F_\nabla + \sqrt{-1}\omega = \Omega$.

Beyond the endomorphism algebras themselves, mirror
symmetry should also explain their representations.
A natural pair of branes for this purpose is the positive locus $\cu{X}_{\Gamma^\vee}(\bb{R}_{>0})$ and the structure sheaf
$\cu{O}_{\cu{A}_\Gamma}$. Our second main result suggests a global mirror relationship between the two branes.

\begin{theorem}
    For every $k \in \mathbb{Z}_{>0}$, there is a linear isomorphism $$\Psi^{(k)}:\Hom_A^0(\cu{X}_{\Gamma^\vee}(\mathbb{R}_{>0}),\cu{B}_{cc}^{(k)})\xrightarrow{\sim} \Hom_B^0(\cu{O}_{\cu{A}_{\Gamma}},\check{\cu{B}}_{cc}^{(k)})$$ intertwining the $\Hom_A^0(\cu{B}_{cc}^{(k)},\cu{B}_{cc}^{(k)})$-module and  $\Hom_B^0(\check{\cu{B}}_{cc}^{(k)},\check{\cu{B}}_{cc}^{(k)})$-module structures through the mirror transform identification $\Phi^{(k)}$ of algebras.
\end{theorem}

The degree-zero A-model morphism space in this theorem is constructed by quantizing the positive loci of dual seed charts $\cu X_{\mathbf s^\vee}$ and relating the resulting spaces $\cu{H}_{{\bf{s}}^{\vee}}^{(k)}$ across mutations by transition operators $\widehat g_\gamma^{(k)}$. Each positive locus is a symplectic vector space for $\operatorname{Re}\Omega$, with a chosen Lagrangian splitting $\cu X_{\mathbf s^\vee}(\bb R_{>0}) \cong N_{1,\bb R}\oplus N_{2,\bb R}$. Quantization in the real polarization $N_{2,\bb R}$ realizes $\cu H_{\mathbf s^\vee}^{(k)}$ as a space of half-densities on $N_{1,\bb R}$ whose coefficients admit holomorphic extensions satisfying suitable decay conditions.

The restriction $\mu_\gamma$ of the mutation to $\cu X_{\mathbf s^\vee}(\bb R_{>0})$ is a symplectomorphism with a level-$k$ prequantum lift $g_\gamma^k$ obtained from restricting the gauge factors gluing $\cu B_{cc}^{(k)}$. Our final main result gives WKB asymptotics supporting the interpretation of $\widehat g_\gamma^{(k)}$ as a
quantization of this lifted symplectomorphism. Let $e_\gamma$ be the corresponding seed vector, $d_\gamma$ its skew-symmetrizer, and $D$ the least common multiple of the skew-symmetrizers.

\begin{theorem}
    Let $\phi \in \cu{H}_{{\bf{s}}^{\vee}}^{(k)}$,
    and, for $x_1\in N_{1,\bb R}$, set $x'=(x_1',x_2'):=\mu_\gamma(x_1,0)$. Then there exists $r>0$ such that, whenever $e^{\frac{\pi}{D}h(d_\gamma e_\gamma,x_1)}<r$, the following pointwise estimate holds as $k \to \infty$:
    \begin{equation}
        (\widehat{g}_{\gamma}^{(k)}\cdot \phi)(x_1')
        = e^{-\frac{k\pi\sqrt{-1}}{2D}h(x_1',x_2')} \cdot (g_{\gamma}(x'))^k \cdot \phi (x_1)+O(k^{-1}).
    \end{equation}
\end{theorem}

The combined factor $e^{-\frac{k\pi\sqrt{-1}}{2D}h(x_1',x_2')}(g_\gamma(x'))^k$ is the local WKB oscillatory factor associated with the Lagrangian $\mu_\gamma(N_{1,\bb R}\times\{0\})$, expressed in our chosen prequantum trivializations.

The level $k$ determines a quantum
deformation parameter, which is the primitive $2kD$-th root
of unity
\[
q_k:=e^{\frac{\pi\sqrt{-1}}{kD}}.
\]
Together, our main results interpret quantum cluster algebras at $q_k$ and their representations in terms of branes and their morphism spaces on the proposed mirror pair, as summarized below.

\begin{center}
\renewcommand{\arraystretch}{1.8}
\begin{tabular}{|c|c|}
\hline
\textbf{Cluster-theoretic object or phenomenon}
&
\textbf{Mirror-symmetry interpretation}
\\
\hline
Modified Rogers dilogarithm function \cite{Nak2024}
&
Gluing data for $\cu{B}_{cc}^{(k)}$
\\
\hline
Faddeev's quantum dilogarithm 
&
Gluing data for $\check{\cu{B}}_{cc}^{(k)}$
\\
\hline
Large-center phenomenon at $q_k$
&
Structure sheaf $\cu{O}_{\cu{A}_\Gamma}$
\\
\hline
Quantum cluster algebra at $q_k$ \cite{FocGon2009a}
& $\operatorname{Hom}_A
(\cu{B}_{cc}^{(k)},\cu{B}_{cc}^{(k)}) \simeq \operatorname{Hom}_B
(\check{\cu{B}}_{cc}^{(k)},\check{\cu{B}}_{cc}^{(k)})$
\\
\hline
Quantum cluster algebra representation & $\operatorname{Hom}_A
(\cu{X}_{\Gamma^\vee}(\mathbb{R}_{>0}),\cu{B}_{cc}^{(k)}) \simeq \operatorname{Hom}_B
(\cu{O}_{\cu{A}_\Gamma},\check{\cu{B}}_{cc}^{(k)})$
\\
\hline
\end{tabular}
\end{center}

A related perspective on root-of-unity cluster quantization through analytic vector bundles and Azumaya algebras was announced by Goncharov \cite{GonMIT2021}.

Our results complement the homological mirror
symmetry theorem of Gammage--Le \cite{GamLe2022},
which relates algebraic coherent sheaves on a
truncated cluster variety to the wrapped Fukaya
category of a Weinstein mirror. The space-filling A-branes considered here lie beyond the Lagrangian objects defining that category, while our B-branes and their endomorphisms are defined analytically. Our correspondence therefore addresses a different aspect of mirror symmetry of cluster varieties.

The B-model morphism spaces are the usual Ext groups of
coherent analytic sheaves. We next explain our definition of the A-model morphism spaces and the gluing constructions underlying this dictionary within the framework of brane quantization.

\subsection*{Local brane quantization and the large-center phenomenon}

While a general theory of morphisms between coisotropic
A-branes remains incomplete, Gukov--Witten's
\emph{brane-quantization} framework \cite{GukWit2009} provides two guiding predictions. First, the endomorphism algebra of a space-filling A-brane
$\cu B_{cc}=(X,L,\nabla)$ should be described by a
quantization of its underlying holomorphic symplectic
manifold. Second, morphisms from a Lagrangian A-brane $\cu B$ to $\cu B_{cc}$ should form a representation of this algebra. When the support of $\cu B$ is $F_\nabla$-symplectic, this representation is expected to arise from geometric quantization of that support, with the induced prequantum data and a suitable polarization.

We apply these predictions locally. Each vertex $w$
of the mutation tree labels a seed chart $\cu A_w$
of $\cu A_\Gamma$ and a dual seed chart $\cu X_w$
of $\cu X_{\Gamma^\vee}$. Under the level-$k$
identifications described above, these charts form a semi-flat SYZ mirror pair. We construct a prequantum line bundle $(L_w,\nabla_w)$ of $(\cu{X}_w, \operatorname{Re}\Omega)$, whose $k$th tensor power defines a space-filling A-brane $\cu B_{cc,w}^{(k)}$ on $(\cu X_w,k\omega)$. The SYZ transform
\cite{ChaLeuZha2018}, reformulated through fiberwise
geometric quantization in \cite{ChaLeuLiSueYau2026}, produces a mirror bundle $\check E_w^{(k)}$ on $\cu A_w$.

Our earlier joint work with Chan--Leung--Li \cite{ChaLeuLiSueYau2026} realizes the first prediction through an algebra isomorphism
\[
    \Phi_w^{(k)}:
    \mathscr D_w^{(k)}
    \xrightarrow{\sim}
    H^0(
        \cu A_w,\operatorname{End}(\check E_w^{(k)})
    ),
\]
where $\mathscr D_w^{(k)}$ is the analytic quantum
torus specialized at $q_k$. As $k$ varies, these
algebras form a non-formal deformation quantization
of $\cu X_w$. Their centers correspond under
$\Phi_w^{(k)}$ to scalar endomorphisms and hence to
$\mathcal O(\cu A_w)$, giving a local mirror-symmetry
interpretation of the large-center phenomenon.

To realize the second prediction, we consider the positive real locus $\cu X_w(\mathbb R_{>0})$, which is $\omega$-Lagrangian and
$\operatorname{Re}\Omega$-symplectic. Using the prequantum data $\left(
        L_w^{\otimes k}|_{\cu X_w(\mathbb R_{>0})},
        \nabla_w^{\otimes k}|_{\cu X_w(\mathbb R_{>0})}
    \right)$ and a real polarization, we construct a space of
quantum states $\cu H_w^{(k)}$ carrying a $\mathscr D_w^{(k)}$-representation and take it as our definition of $\operatorname{Hom}_A^0
\left(\cu X_w(\mathbb R_{>0}),\cu B_{cc,w}^{(k)}\right)$. Being the zero section of the local SYZ fibration, $\cu X_w(\mathbb R_{>0})$ corresponds to the structure sheaf $\cu O_{\cu A_w}$ on the mirror. Consistent with this correspondence, a holomorphic version of the Weil--Brezin transform \cite{BaiMouNun2010} gives
an isomorphism
\[
    \Psi_w^{(k)}:
    \cu H_w^{(k)}
    \xrightarrow{\sim}
    H^0(\cu A_w,\check E_w^{(k)})
\]
of $\mathscr D_w^{(k)}$-modules, where the action
on the right is induced by $\Phi_w^{(k)}$.

The maps $\Phi_w^{(k)}$ and $\Psi_w^{(k)}$ are
the local counterparts of our first and second
main results. The global constructions below
establish their compatibility across mutations
and glue the corresponding local branes.

\subsection*{Mutations and dilogarithm functions as gluing data}
The global A-brane $\cu B_{cc}^{(k)}$ is constructed by gluing $\cu B_{cc,w}^{(k)}$ via connection-preserving bundle isomorphisms lifting the mutation maps, with gauge factors determined by the \emph{modified Rogers dilogarithm}. This construction admits a Hamiltonian interpretation. After separating the change of seed basis and choosing suitable logarithmic branches, the nonlinear part of a mutation is a time-one Hamiltonian transformation generated by the Euler dilogarithm \cite{GekNakRup17}. Its Kostant--Souriau prequantum lift combines parallel transport with a phase determined by the integrated Hamiltonian, providing a geometric interpretation of the modified Rogers dilogarithm in our gauge factors.

To make the first brane-quantization prediction precise globally, we interpret quantization as a construction of a non-commutative space itself. Unlike formal deformation quantization, which deforms the structure sheaf on a fixed underlying space, our construction at actual parameter values need not produce a sheaf on $\cu X_{\Gamma^\vee}$. We use the Fock--Goncharov quantum mutation formulas \cite{FocGon2009a} to identify the local analytic
quantum tori on their overlaps. Heuristically,
these data define a structure sheaf $\msc D^{(k)}$
on a quantized space $\cu X_{\nc}^{(k)}$, whose
underlying space may differ from the original
cluster variety. Accordingly, we define
\[
    \operatorname{Hom}_A
    (\cu B_{cc}^{(k)},\cu B_{cc}^{(k)})
    :=
    H^\bullet(\cu X_{\nc}^{(k)},\msc D^{(k)}).
\]
Here the right-hand side is defined through the \v{C}ech complex of the overlap algebras, with product induced by quantum multiplication; see Section~\ref{sec:B_cc}.



We construct the proposed mirror B-brane $\check{\cu B}_{cc}^{(k)}
=(\cu A_\Gamma,\check E_\Gamma^{(k)})$ by gluing the local mirror bundles $\check E_w^{(k)}$. The local SYZ transforms alone do not provide this gluing, since cluster mutations generally do not preserve the chosen SYZ fibrations. The categorical perspective of mirror symmetry suggests requiring bundle isomorphisms covering the classical $\cu A$-mutations to intertwine
the local mirror transforms $\Phi_w^{(k)}$ with quantum mutations at the level of endomorphisms. \emph{Quantum-dilogarithm conjugation formulas} guide
the construction of these gauge transformations, whose scalar factors remain undetermined by the intertwining condition.

The B-side gluing also reflects the second prediction of brane quantization, applied to the positive real locus $\cu X_{\Gamma^\vee}(\mathbb R_{>0})$. Cluster mutations preserve the local SYZ zero sections, which together form $\cu X_{\Gamma^\vee}(\mathbb R_{>0})$. Their local mirrors are the structure sheaves of the $\cu A$-seed charts, which glue canonically to $\cu O_{\cu A_\Gamma}$.

Heuristically, the local quantization spaces $\cu H_w^{(k)}$ should describe local sections of a sheaf of $\msc D^{(k)}$-modules on $\cu X_{\nc}^{(k)}$. Since mutations need not preserve the chosen real polarizations, we construct transition operators quantizing the induced symplectomorphisms on $\cu X_w(\mathbb R_{>0})$ and intertwining the quantum-torus representations. These operators are expressed through functional calculus of \emph{Faddeev's quantum dilogarithm}.

Rather than construct the full module sheaf, we define
$$\operatorname{Hom}_A^0(\cu X_{\Gamma^\vee}(\mathbb R_{>0}),\cu B_{cc}^{(k)})$$
as the space of local states compatible with
these transition operators, interpreted
heuristically as its global sections.
Through the local transforms $\Psi_w^{(k)}$,
these compatibility conditions correspond to
the B-side gluing conditions. Consequently,
the maps $\Psi_w^{(k)}$ assemble into the global
isomorphism of our second mirror theorem,
while the intertwining property ensures the
compatibility of the endomorphism transforms
$\Phi_w^{(k)}$.






\subsection*{Organization of the paper}

Section \ref{Section: Cluster varieties} reviews cluster varieties, Langlands duality, and the dilogarithm functions used throughout the paper.
Section \ref{Section: Fock--Goncharov dual} describes the analytic and symplectic geometry
of the proposed mirror pair, including the local SYZ
models and the positive real locus.

Section \ref{sec:B_cc} constructs the coisotropic A-brane using
the modified Rogers dilogarithm and defines its
endomorphism algebra through root-of-unity cluster
quantization. Section \ref{sec:B-brane} constructs the mirror B-brane and its gluing maps, involving matrix specializations
of the cyclic dilogarithm. Section \ref{sec:mirror theorem}  proves the first mirror theorem by identifying the corresponding
endomorphism algebras. Section \ref{sec:sec mirror thm} establishes the second mirror theorem using quantum-torus representations, Faddeev's quantum dilogarithm, and a holomorphic Weil--Brezin transform.

Finally, Section \ref{sec:asymptotic of Faddeev} studies the semiclassical asymptotics of the Faddeev intertwiners, relating them to the classical mutations restricted to the positive locus.

\subsection*{Acknowledgement} 
Both authors would like to thank Ki Fung Chan, Kwokwai Chan, Heng Zhi Chin, Cheol Hyun Cho, Sergey Galkin, Nai Chung Conan Leung, Ziming Nikolas Ma for their comments, suggestions, and interest in this work. The work of Y.-H. Suen was supported by the National Science and Technology Council (Project No. 113-2115-M-006-016-MY2) and partially supported by the Yushan Fellow Program by the Ministry of Education (MOE), Taiwan. (MOE-114-YSFMS-0005-001-P1). The work of Y. Yau was supported by research start-up funding from Yau Mathematical Sciences Center (050-53331007726).

\subsection*{Disclosure of AI use}
The authors used OpenAI's ChatGPT 6.0 to assist with language editing and the formulation and checking of mathematical arguments. The authors take full responsibility for all results and the final content of this manuscript.

\section{Cluster varieties and quantum dilogarithms}
\label{Section: Cluster varieties}

We begin by reviewing the basic construction of cluster ensembles and Langlands duality. We follow the construction in \cite{GroHacKee_cluster15} with minor changes in notation.

\begin{definition}
    A collection of \emph{fixed data} $\Gamma$ consists of
    \begin{itemize}
        \item a lattice $N$ of finite rank;
        \item a saturated sublattice $N_{\uf}\subset N$ and a sublattice $N^{\circ}\subset N$ of finite index;
        \item an index set $I$ with $|I|=\rank(N)$ and a subset $I_{\uf}\subset I$ with $|I_{\uf}|=\rank(N_{\uf})$;
        \item a collection of positive integers $\{d_{\alpha}\}_{\alpha\in I}$, called a \emph{skew-symmetrizer}, with $\gcd\{d_{\alpha}\,|\,\alpha\in I\}=1$;
        \item a skew-symmetric pairing
        $$h:N\times N\to\bb{Q},$$
        such that $h(N_{\uf},N^{\circ})\subset\bb{Z}$ and $h(N,N_{\uf}\cap N^{\circ})\subset\bb{Z}$.
    \end{itemize}
\end{definition}

Throughout, we are given a collection of fixed data $\Gamma$, and we define the dual lattices
\[
    M := \Hom_{\bb{Z}}(N,\bb{Z}), \quad M^\circ := \Hom_{\bb{Z}}(N^\circ,\bb{Z}).
\]

\begin{definition}
    A \emph{seed} is a basis ${\bf{s}}:=\{e_{\alpha}|\alpha\in I\}$ of $N$ such that $\{e_{\alpha}|\alpha\in I_{\uf}\}$ is a basis of $N_{\uf}$ and $\{d_{\alpha}e_{\alpha}|\alpha\in I\}$ is a basis of $N^{\circ}$.
\end{definition}

Given a seed ${\bf{s}}$, one constructs the two spaces
$$\cu{X}_{{\bf{s}}}:=\Spec(\bb{C}[N]), \quad \cu{A}_{{\bf{s}}}: =\Spec(\bb{C}[M^{\circ}]),$$
as local models of two schemes associated with the fixed data $\Gamma$, respectively. Transitions from $\cu{X}_{{\bf{s}}}$ (resp. $\cu{A}_{{\bf{s}}}$) to other local models are described by birational maps, whose precise definition will be given below. They are determined by the \emph{exchange matrix} $(\epsilon_{\alpha\beta})$ \emph{with respect to} ${\bf{s}}$, which is the matrix over $\bb{Q}$ given by
$$\epsilon_{\alpha\beta}:=h(e_{\alpha},d_{\beta}e_{\beta}), \quad \alpha, \beta \in I.$$
By the integrality conditions on $h$, $\epsilon_{\alpha\beta}\in\bb{Z}$ if $\alpha\in I_{\uf}$ or $\beta\in I_{\uf}$. Moreover, the following condition holds:
$$d_{\alpha}\epsilon_{\alpha\beta}=-d_{\beta}\epsilon_{\beta\alpha}.$$
This is why $\{d_{\alpha}\}_{\alpha\in I}$ is called a skew-symmetrizer. Now, denote by $\{e_{\alpha}^*|\alpha\in I\}$ the dual basis of $M$ and set $$f_{\alpha}:=d_{\alpha}^{-1}e_{\alpha}^*.$$
Then $\{f_{\alpha}|\alpha\in I\}$ is the basis of $M^\circ$ dual to $\{ d_{\alpha} e_{\alpha} | \alpha \in I \}$.


For each $\gamma\in I_{\uf}$, the \emph{seed mutation map} is the $\mathbb{Z}$-linear map $\mu_\gamma: N \to N$ given by
\begin{equation}
    \label{Equation: seed mutation}\mu_{\gamma}:e_{\alpha}\mapsto\begin{dcases}
    -e_{\gamma} & \text{ if }\alpha=\gamma,\\
    e_{\alpha}+[\epsilon_{\alpha\gamma}]_+e_{\gamma} & \text{ if }\alpha\neq \gamma,
\end{dcases}
\end{equation}
where for any rational $r\in\bb{Q}$, $[r]_+:=\max\{0,r\}$. This gives a new seed $\mu_{\gamma}({\bf{s}}):=\{\mu_{\gamma}(e_{\alpha})|\alpha\in I\}$. We also define $\mu_{\gamma}:\cu{X}_{{\bf{s}}}\dashrightarrow\cu{X}_{\mu_{\gamma}({\bf{s}})}$ to be the birational map induced by
$$\mu_{\gamma}^*:Z^n\mapsto Z^n(1+Z^{e_{\gamma}})^{-h(n,d_{\gamma}e_{\gamma})},$$
called the \emph{mutation map}.

Dually, we have the $\mathbb{Z}$-linear map $\mu_\gamma: M^\circ \to M^\circ$ given by
$$\mu_{\gamma}:f_{\alpha}\mapsto\begin{dcases}
    -f_{\gamma}+\sum_{\beta \in I} [-\epsilon_{\gamma\beta}]_+f_{\beta} & \text{ if }\alpha=\gamma,\\
    f_{\alpha} & \text{ if }\alpha\neq \gamma,
\end{dcases}$$
and the mutation maps
$$\mu_{\gamma}^*: Z^m\mapsto Z^m(1+ Z^{h(e_{\gamma},-)})^{-\inner{m,d_{\gamma}e_{\gamma}}}.$$
They induces the birational maps $\mu_{\gamma}:\cu{A}_{{\bf{s}}}\dashrightarrow\cu{A}_{\mu_{\gamma}({\bf{s}})}$.

\begin{remark}
    We have used the same notation $\mu_{\gamma}$ and $\mu_{\gamma}^*$ for the mutation maps of both the $\cu{A}$- and $\cu{X}$-clusters. The cluster under consideration will always be clear from the context and the lattice in which the exponent of the corresponding monomial lies.
\end{remark}

To finish the construction of the two schemes associated with $\Gamma$, we introduce the oriented rooted tree $\mf{T}$ with $|I_{\uf}|$ outgoing edges from each vertex, labelled by the elements of $I_{\uf}$. We further associate a seed ${\bf{s}}_0$, named the \emph{initial seed}, to the root vertex of $\mf{T}$. For each vertex $w$ of $\mf{T}$, one obtains a seed given by successive application of seed mutations to the initial seed along the directed path from the root vertex to $w$. We denote this seed by ${\bf{s}}_w$ \footnote{It may happen that ${\bf{s}}_w={\bf{s}}_{w'}$ for two different vertices $w,w'$.}. Paths in $\mf{T}$ are called \emph{mutation paths}. For a mutation path $P=(\gamma_1,\dots\gamma_t)$, we write $\mu_P^*$ for the composition $\mu_{\gamma_1}^*\circ\cdots\circ\mu_{\gamma_t}^*$ and $\mu_P$ for the induced birational map $\mu_{\gamma_t}\circ\cdots\circ\mu_{\gamma_1}$. We also use $\mu_{<i}^*$ for the composition $\mu_{\gamma_1}^*\circ\cdots\circ\mu_{\gamma_{i-1}}^*$ and $\mu_{<i}$ for the induced birational map.

For a pair of vertices, $w,w'\in V(\mf{T})$, there exists a unique mutation path $P$ from $w$ to $w'$. This gives a birational map $\mu_P:\cu{X}_{{\bf{s}}_w}\dashrightarrow\cu{X}_{{\bf{s}}_{w'}}$. Let $U_P$ be the maximum domain of definition of $\mu_P$. Then $\mu_P:U_P\to\mu_P(U_P)$ is an honest isomorphism.

\begin{definition}
    The \emph{cluster varieties} $\cu{X}_{\Gamma}$ and $\cu{A}_{\Gamma}$ are the schemes defined by gluing $\{\cu{X}_{{\bf{s}}_w}\}_{w\in V(\mf{T})}$ and $\{\cu{A}_{{\bf{s}}_w}\}_{w\in V(\mf{T})}$, respectively, via their corresponding mutation maps $\{\mu_P\}$ along the maximum domains of definition of each mutation map.
\end{definition}

The validity of the above gluing is given by \cite[Proposition 2.4]{GroHacKee_cluster15}.

Next, we recall Langlands duality for the fixed data and the associated cluster varieties.

\begin{definition}
    The \emph{Langlands dual} of $\Gamma$ is the fixed data $\Gamma^{\vee}$ with
    \begin{itemize}
        \item $N^{\vee}:=N^{\circ}$
        \item $N_{\uf}^{\vee}:=N_{\uf}\cap N^\circ$ and $(N^{\vee})^{\circ}:=DN$, where $D=\lcm\{d_{\alpha}\,|\,\alpha\in I\}$.
        \item $I^{\vee}:=I$, $I_{\uf}^{\vee}:=I_{\uf}$.
        \item $d_{\alpha}^{\vee}:=Dd_{\alpha}^{-1}$, for $\alpha\in I$.
        \item $h^{\vee}:=D^{-1}h$.
    \end{itemize}
    For a seed ${\bf{s}}=\{e_{\alpha}\,|\,\alpha\in I\}$ of $\Gamma$, its \emph{dual seed} ${\bf{s}}^{\vee}$ is defined to be $\{d_{\alpha}e_{\alpha}\,|\,\alpha\in I\}$.
\end{definition}

\begin{remark}
    \label{Remark: dual seed commutes with mutation}
    Let ${\bf{s}}=\{e_{\alpha}\,|\,\alpha\in I\}$ be a seed of the fixed data $\Gamma$ and let $\gamma \in I_{\uf} = I_{\uf}^{\vee}$. Let $\mu_{\gamma, {\bf{s}}}: N \to N$ and $\mu_{\gamma, {\bf{s}}^\vee}: N^\circ \to N^\circ$ be the seed mutation maps associated with ${\bf{s}}$ and ${\bf{s}}^\vee$, respectively. Then the new seed $\mu_{\gamma, {\bf{s}}^\vee}({\bf{s}}^\vee)$ of the Langlands dual fixed data $\Gamma^\vee$ is the dual seed of $\mu_{\gamma, {\bf{s}}}({\bf{s}})$. Indeed, the exchange matrix with respect to the dual seed ${\bf{s}}^\vee$ is
$$\epsilon_{\alpha\beta}^{\vee}
  =
  h^{\vee}(e_{\alpha}^{\vee},d_\beta^{\vee} e_\beta^{\vee})
  =
  -\epsilon_{\beta\alpha} = \frac{d_\alpha}{d_\beta} \epsilon_{\alpha\beta}.$$
  A direct computation using \eqref{Equation: seed mutation} shows that for all $\alpha \in I$, $\mu_{\gamma, {\bf{s}}^\vee}(e_\alpha^\vee) = d_\alpha \mu_{\gamma, {\bf{s}}}(e_\alpha)$.
\end{remark}

From now on, let $\cu{X}_\Gamma$ and $\cu{A}_\Gamma$ be the cluster varieties obtained from an initial seed ${\bf{s}}_0$, and let $\cu{X}_{\Gamma^\vee}$ and $\cu{A}_{\Gamma^\vee}$ be the cluster varieties obtained from the dual seed ${\bf{s}}_0^\vee$ as an initial seed. For any vertex $w \in V(\mf{T})$, we denote by ${\bf{s}}_w^\vee$ the seed associated with $w$ in the constructions of $\cu{X}_{\Gamma^\vee}$ and $\cu{A}_{\Gamma^\vee}$. By the above remark, it is precisely the dual of the seed ${\bf{s}}_w$, so the notation would not cause any confusion.

\subsection{Quantum dilogarithm functions}
We briefly review the dilogarithm functions used in this paper. Each is a function of a single complex variable \(z\) and is either meromorphic or multivalued.

The \emph{(Euler) dilogarithm function} is defined by
\begin{equation}
    \label{Equation: dilog}
    \Li_2(z):=-\int_0^z\frac{\log(1-t)}{t}dt.
\end{equation}
On the unit disk $|z|<1$, its principal branch is given by the convergent power series $\Li_2(z)=\sum_{n=1}^{\infty}\frac{z^n}{n^2}$. The \emph{modified Rogers dilogarithm function} is defined by
\begin{equation}
    \label{Equation: mrdilog}
  \til{L}(z):=-\frac{1}{2}\log(1+z)\log(z)-\Li_2(-z).
\end{equation}

Let $N \in \mathbb{Z}_{>0}$. For a primitive $N$-th root of unity $\zeta$, \emph{Kashaev's cyclic dilogarithm function} is defined as
$$D_N(z;\zeta):=\prod_{j=1}^{N-1}(1-\zeta^jz)^{\frac{j}{N}}.$$
On the unit disk $|z|<1$, a branch of $D_N(z;\zeta)$ is defined by interpreting each fractional power using the principal logarithm of $1-\zeta^jz$. For a primitive $2N$th root of unity $\zeta$, the \emph{cyclic dilogarithm function} \cite[Definition 3.3]{IpYam2016} is defined as
    \begin{equation}
        \label{eqn: cyclic dilogarithm function}
        P_N(z; \zeta):= \prod_{j=0}^{N-1}(1+\zeta^{2j+1} z)^{\frac{2j-(N-1)}{2N}}.
    \end{equation}
    It can be alternatively expressed as
    \begin{equation}
    \label{Equation: two cyclic dilogarithms}
    P_N(z; \zeta)
    = (1+(-z)^N)^{-\frac{N-1}{2N}} D_N(-\zeta z;\zeta^2).
\end{equation}
Similarly, a branch of $P_N(z;\zeta)$ on $|z|<1$ is defined
by interpreting each fractional power using the principal logarithm of $1+\zeta^{2j+1}z$.

For $b\in\bb{C}$ with $\re(b^2)>0$, let $c_b:=\frac{\sqrt{-1}}{2}(b+b^{-1})$. The \emph{Faddeev's quantum dilogarithm} is defined by
\begin{equation}
    \label{Equation: Faddeev quantum dilogarithm}
    \Phi_b^F(z):=\exp\left(\frac{1}{4}\int_C\frac{e^{-2\sqrt{-1}xz}}{\sinh(xb)\sinh(xb^{-1})}\frac{dx}{x}\right),
\end{equation}
on the strip $|\operatorname{Im}(z)|<|\operatorname{Im}(c_b)|$, where $C$ is oriented from $-\infty$ to $+\infty$ and coincides with the real axis except for a small upward bump around the origin. This formula defines a nowhere-vanishing holomorphic function on the strip, which extends uniquely to a meromorphic function on $\mathbb C$, also denoted by $\Phi_b^F$.
Its zeros are precisely at points in $-c_b - \sqrt{-1}\mathbb{N} b - \sqrt{-1} \mathbb{N} b^{-1}$, while its poles are precisely at points in $c_b + \sqrt{-1} \mathbb{N} b + \sqrt{-1} \mathbb{N} b^{-1}$.

In later sections, we will use the following beautiful relation among dilogarithm functions.

\begin{theorem}[=\cite{IpYam2016} Proposition 4.1 and \cite{GarStaKas15_FQD} Theorem 1.9]\label{thm:Faddeev DQ identity}
    For a coprime pair of $M,N\in\bb{Z}_{>0}$, we put
    $$b:=\sqrt{\frac{M}{N}},\quad s:=\sqrt{MN}\,$$
    and $\zeta_{\pm}:=e^{2\pi\sqrt{-1}b^{\pm 2}}$, so $\zeta_+$ is an $N$-th root of unity while $\zeta_-$ is a $M$-th root of unity. The Faddeev's quantum dilogarithm satisfies
    $$\Phi_b^F\left(\frac{z}{2\pi s}-c_b\right)=\frac{e^{\frac{\sqrt{-1}}{2\pi s^2}\Li_2(e^z)}(1-e^z)^{1+\frac{\sqrt{-1}z}{2\pi s^2}}}{D_N(e^{z/N};\zeta_+)D_M(e^{z/M};\zeta_-)}.$$
\end{theorem}

For $\operatorname{Re}z<0$, the identity holds with the branches of $\Li_2$, $D_N$, and $D_M$ specified above, and with the complex power of $1-e^z$ defined using its principal logarithm. Elsewhere, the identity is understood by simultaneous analytic continuation of these branches.


In this paper, we will apply the above theorem with $M=1$.
In this case, $D_M(e^{z/M};\zeta_-)=1$.
Set $\zeta:=e^{\pi\sqrt{-1}/N}$, so that
$\zeta^2=\zeta_+$. Under the substitution $z=Nu+\pi\sqrt{-1}(N+1)$, we have
\[
    \frac{z}{2\pi s}-c_b=\frac{u}{2\pi b},
    \qquad e^{z/N}=-\zeta e^u, \qquad 
    e^z=-(-1)^Ne^{Nu}.
\]
Using \eqref{Equation: two cyclic dilogarithms}, we obtain
\begin{equation}
    \label{eqn:Faddeev DQ identity}
    \Phi_b^F\left(\frac{u}{2\pi b} \right)
    = \frac{e^{\frac{\sqrt{-1}}{2\pi N}\Li_2(-(-1)^N e^{Nu})}(1+(-1)^N e^{Nu})^{\frac{\sqrt{-1} u}{2\pi}}}{P_N(e^u; \zeta)}.
\end{equation}
For $\operatorname{Re}u<0$, this formula holds with the branches of $\Li_2$ and $P_N$ specified above, and with the complex power of $1+(-1)^N e^{Nu}$ defined using its principal logarithm.

\begin{lemma}[=a special case of \cite{GarStaKas21_FQD_estimate} Corollary 1.4] \label{lem:scalar Faddeev along real line}
    Let $\delta\in (0,\pi)$. Then as $b\to0^+$,
    $$\log \Phi_b^F\left(\frac{z}{2\pi b}\right)=\frac{1}{2\pi\sqrt{-1}b^2}\Li_2(-e^z)+O(b^2),$$
    uniformly for $z$ in compact subsets of
    $\{z\in\bb C:|\im(z)|<\pi-\delta\}$.
\end{lemma}

\section{A mirror symmetry picture of Fock--Goncharov dual pairs}
\label{Section: Fock--Goncharov dual}
In this section, we describe the geometric setting
for our proposed mirror pair
\[
(\cu{X}_{\Gamma^\vee},\cu{A}_\Gamma),
\]
assuming that the pairing $h$ in the fixed data
$\Gamma$ is non-degenerate. We specify the geometric
structures below, taking $\cu{X}_{\Gamma^\vee}$
as the A-side and $\cu{A}_\Gamma$
as the B-side. Related mirror-symmetry
perspectives appear in \cite{GamLe2022, GroHacKee_cluster15}.

The canonical identification
$(\Gamma^\vee)^\vee\cong\Gamma$ sends each
double-dual seed $({\bf{s}}^\vee)^\vee$
to ${\bf{s}}$. Thus, replacing $\Gamma$
by $\Gamma^\vee$, our results also apply to
$(\cu{X}_\Gamma,\cu{A}_{\Gamma^\vee})$ whenever
$\Gamma^\vee$ satisfies the corresponding assumptions.

\subsection{Analytifications of cluster varieties}
We work analytically over $\bb{C}$. By
\cite[Theorem 3.14]{GroHacKee_cluster15}, the canonical morphism from $\cu{A}_\Gamma$ to the spectrum of its ring
of global regular functions is an open immersion. In particular, $\cu{A}_\Gamma$ is separated. Since it is covered by algebraic tori, it is also smooth, and its analytification is therefore a complex manifold. The same holds for $\cu{A}_{\Gamma^\vee}$. The following proposition shows that, when $h$ is non-degenerate, the analytifications of $\cu{X}_\Gamma$ and $\cu{X}_{\Gamma^\vee}$ are likewise complex manifolds.

\begin{proposition}
    \label{Proposition: separated}
    If the pairing $h$ in the fixed data $\Gamma$ is non-degenerate, then $\cu{X}_{\Gamma}$ and $\cu{X}_{\Gamma^\vee}$ are separated.
\end{proposition}
\begin{proof}
    As in \cite{GroHacKee_cluster15}, we can choose $p^*:N\to M^{\circ}$ such that it agrees with $n\mapsto h(n,-)$ when $n\in N_{\uf}$ and the induced quotient $p^*:N\to M^{\circ}/N_{\uf}^{\perp}$ agrees with $n\mapsto h(n,-) \text{ mod }N_{\uf}^{\perp}$ when $n\in N$. Two choices differ by a map $N/N_{\uf}\to N_{\uf}^{\perp}$. Any choice of such $p^*$ commutes with mutations and hence induces a map $p:\cu{A}_{\Gamma}\to\cu{X}_{\Gamma}$. We show that $p^*$ can be made injective under the assumption $h$ is non-degenerate. Using the basis $\{e_{\alpha}\}$ and $\{f_{\alpha}\}$, we express $p^*$ as the matrix
    $$\begin{pmatrix}
        h_{\uf,\uf} & h_{\uf,\text{f}}\\
        h_{\text{f},\uf} & B
    \end{pmatrix},$$
    where $h_{\uf,\uf},h_{\uf,\text{f}},h_{\text{f},\uf}$ are uniquely determined by $h$ and $B$ is a rational matrix that determines the choice of $p^*$. Write
    $$B=\sum_{\alpha,\beta\notin I_{\uf}}b_{\alpha\beta}e_{\alpha}^*\otimes f_{\beta}.$$
    Then $(b_{\alpha\beta})\mapsto\det(p^*)(b_{\alpha\beta})$ is a polynomial in $b_{\alpha\beta}$'s with rational coefficients. Since $h$ is non-degenerate, $\det(p^*)$ is not identically zero. Hence there exist $b_{\alpha\beta}\in\bb{Z}$ such that $\det(p^*)(b_{\alpha\beta})\neq 0$. Since $\rank(N)=\rank(M^{\circ})=2d$, this gives an injective choice of such $p^*:N\to M^{\circ}$ with finite cokernel. Hence it induces, for any seed ${\bf{s}}$, a covering map $p:\cu{A}_{{\bf{s}}}\to\cu{X}_{{\bf{s}}}$ of finite degree.
    
    Now, define $G:=\Hom(M^{\circ}/p^*(N),\bb{C}^{\times})$, which is a finite group. It acts on $\cu{A}_s$ via
    $$g\cdot Z^m:=g([m])Z^m,$$
    for $m\in M^{\circ}$. It is straightforward to show that the action commutes with mutations. Thus $G$ acts on $\cu{A}_{\Gamma}$ and hence $\cu{A}_{\Gamma}/G$ is separated.

    It remains to show that $\cu{A}_{\Gamma}/G=\cu{X}_{\Gamma}$. To do so, we must show that for any mutation path $P$, the maximal domain of definition $U_P^{\cu{X}}$ of $\mu_P^{\cu{X}}$ pulls back to that of $\mu_P^{\cu{A}}$, that is, $p^{-1}(U_P^{\cu{X}})=U_P^{\cu{A}}$. But this simply follows from the fact that $p^*$ commutes with the mutation maps and hence interchanges zeroes and poles of the mutation maps on $\cu{X}_{\Gamma}$ with that on $\cu{A}_{\Gamma}$.

    Since 
    $N^\vee = N^\circ$ is a finite index sublattice of $N$, $h^\vee = D^{-1} h: N^\circ \times N^\circ \to \mathbb{Q}$ is also non-degenerate. Applying the above argument again, we show that $\cu{X}_{\Gamma^{\vee}}$ is separated.
\end{proof}

Henceforth, we use the same notation $\cu{A}_\Gamma$ and
$\cu{X}_{\Gamma^\vee}$ for their analytifications.
For a complex manifold $X$, we denote its sheaf of
holomorphic functions by $\mathcal{O}_X$, or simply
$\mathcal{O}$ when the underlying manifold is clear.

\subsection{Symplectic structures on $\cu{X}_{\Gamma^\vee}$ and complex structures on $\cu{A}_{\Gamma}$}
\label{Subsection: symplectic and complex structures}
Assume that $h$ is non-degenerate. The natural
holomorphic Poisson structure on
$\cu{X}_{\Gamma^\vee}$ is then non-degenerate
and determines a holomorphic symplectic form.
We use the normalization
\[
\Omega\big|_{\cu{X}_{{\bf{s}}^\vee}}
=\frac{1}{4D}h(dz,dz)
\]
on each seed chart, where $z\in N_{\bb{C}}$
are the affine complex coordinate on its
logarithmic cover characterized by
$$Z^n = e^{\frac{\pi}{D}h(n,z)},\quad n\in N^{\circ}.$$
Its imaginary part $\omega:=\operatorname{Im}\Omega$
is a real symplectic form on $\cu{X}_{\Gamma^\vee}$.

For each $k\in\bb{Z}_{>0}$, called the
\emph{(quantization) level}, we regard
\[
(\cu{X}_{\Gamma^\vee},k\omega)
\qquad\text{and}\qquad
(\cu{A}_\Gamma,J)
\]
as a proposed mirror pair, where $J$ is the
standard complex structure on $\cu{A}_\Gamma$. We keep this complex structure fixed; the dependence on $k$ enters through the following identifications with the local semi-flat models.

For each seed ${\bf{s}}$, the pairing $h$ gives an identification
\[
\cu{X}_{{\bf{s}}^\vee}
\cong T^*N_{\bb{R}}/M^\circ,
\qquad
z=x+2D\sqrt{-1}\,h^{-1}(y,-).
\]
Here $x=\sum_{\alpha\in I}x_\alpha e_\alpha$ and $y=\sum_{\alpha\in I}y^\alpha e_\alpha^*$ are the base and cotangent fibre coordinates, respectively. Then
\[
\omega
\big|_{\cu{X}_{{\bf{s}}^{\vee}}}
= dx\wedge dy:= \sum_{\alpha\in I}dx_\alpha\wedge dy^\alpha.
\]
On the logarithmic cover of
$\cu{A}_{{\bf{s}}}$, introduce the rescaled affine complex coordinate $\check z_{(k)}$ by
$$Z^m:=e^{2k\pi \inner{m,\check{z}_{(k)}}},\quad m\in M^{\circ}.$$
Thus the characters $Z^m$ remain fixed, while
$\check z_{(k)}= \tfrac{1}{k}\check z_{(1)}$. We take an identification
\[
\cu{A}_{{\bf{s}}} \cong TN_{\bb{R}}/N^\circ, \qquad \check z_{(k)}=x+\frac{\sqrt{-1}}{k}\check y,
\]
where $y=\sum_{\alpha\in I}\check y_\alpha e_\alpha$ are the tangent fibre coordinates. Under this $k$-dependent identification, $J$ pulls back to the complex structure $J_k$
defined by $x+\frac{\sqrt{-1}}{k}\check y$. Consequently, the seed charts
$(\cu{X}_{{\bf{s}}^\vee},k\omega)$ and
$(\cu{A}_{{\bf{s}}},J)$ realize the local
semi-flat SYZ mirror pair
\begin{equation}
    \label{Equation: local
semi-flat SYZ mirror pair}
    \left(T^*N_{\bb{R}}/M^\circ,k\,dx\wedge dy\right),
\qquad
\left(TN_{\bb{R}}/N^\circ,J_k\right).
\end{equation}



\subsection{The positive real locus $\cu{X}_{\Gamma^\vee}(\mathbb{R}_{>0})$ as a Lagrangian submanifold}
The positive atlas of $\cu{X}_{\Gamma^\vee}$ determines
its positive real locus
$\cu{X}_{\Gamma^\vee}(\mathbb{R}_{>0})$;
see \cite[Section 1.1]{FocGon2009a}. In each seed chart, this consists of points whose cluster coordinates are all positive real numbers. Mutations and their inverses restrict to diffeomorphisms between these loci, identifying them across all seed charts.

Assume now that $h$ is non-degenerate. In the coordinates $(x,y)$, the positive real locus in each seed chart is precisely the zero section $y=0$, which is closed in the analytic topology. Since $\omega=dx\wedge dy$ on each chart, $\cu{X}_{\Gamma^\vee}(\mathbb{R}_{>0})$ is a closed embedded Lagrangian submanifold of $(\cu{X}_{\Gamma^\vee},\omega)$.


\section{A space-filling brane on $\cu{X}_{\Gamma^{\vee}}$}\label{sec:B_cc}

Let $h$ be non-degenerate and let $h^{-1}:M_{\bb{Q}}\times M_{\bb{Q}}\to\bb{Q}$ be the inverse pairing. In this section, we construct a space-filling coisotropic A-brane on $\cu{X}_{\Gamma^{\vee}}$. As the brane data will be given by a $U(1)$-line bundle with curvature proportional to $h^{-1}$, we come up with the following

\begin{assumption}\label{ass:nondeg}
    The pairing $h$ is non-degenerate and its inverse $h^{-1}:M_{\bb{Q}}\times M_{\bb{Q}}\to\bb{Q}$ restricts to a pairing $Dh^{-1}:M^{\circ}\times M^{\circ}\to\bb{Z}$. In particular, $\rank(N)=2d$ for some $d\in\bb{Z}_{>0}$.
\end{assumption}

\begin{remark}
    Non-degeneracy of $h$ alone already guarantees that $D'h^{-1}$ is integral on $M^\circ\times M^\circ$ for some positive integer $D'$, obtained by clearing denominators.
\end{remark}

From now on, we impose Assumption \ref{ass:nondeg} throughout the article. 

Let ${\bf{s}}$ be a seed. Define on $\cu{X}_{{\bf{s}}^{\vee}}$ a $U(1)$-line bundle $(L_{{\bf{s}}^{\vee}},\nabla_{{\bf{s}}^{\vee}})$ induced by the automorphic factor
$$\tau_{{\bf{s}}^{\vee}}(y,m):=\exp\left(2\pi\sqrt{-1}Dh^{-1}(m,y)\right),\quad m\in M^{\circ},$$
and the $U(1)$-connection
$$\nabla_{{\bf{s}}^{\vee}}:=d-\pi\sqrt{-1}\left(\frac{1}{2D}h(x,dx)+2Dh^{-1}(y,dy)\right)$$
on the universal cover $T^*N_{\bb{R}}$. Here, $(x, y)$ are the coordinates introduced in Subsection \ref{Subsection: symplectic and complex structures}. We show that $\{(L_{{\bf{s}}^{\vee}_w},\nabla_{{\bf{s}}^{\vee}_w})\}_{w\in V(\mf{T})}$ can be glued to a $U(1)$-line bundle on $\cu{X}_{\Gamma^{\vee}}$.

To do so, we need to compare $\mu_{\gamma}^*\nabla_{\mu_{\gamma}({\bf{s}}^{\vee})}$ and $\nabla_{{\bf{s}}^{\vee}}$. Choose a branch $U\subset T^*N_{\bb{R}}$ for which $\log(1+Z^{d_{\gamma}e_{\gamma}})$ is defined. In affine coordinates on $U$, the mutation $\mu_{\gamma}$ gives
$$\mu_{\gamma}:\begin{dcases}
    x \mapsto x-\frac{D}{\pi}\log|1+Z^{d_{\gamma}e_{\gamma}}|\otimes e_{\gamma},\\
    2Dh^{-1}(y,-)\mapsto 2Dh^{-1}(y,-)-\frac{D}{\pi}\arg(1+Z^{d_{\gamma}e_{\gamma}})\otimes e_{\gamma}.
\end{dcases}$$
Using
\begin{align*}
    h(h^{-1}(y,-),-)=&\,y\\
    h(h^{-1}(y,-),h^{-1}(dy,-))=&\,-h^{-1}(y,dy)
\end{align*}
we compute that
$$\mu_{\gamma}^*\nabla_{\mu_{\gamma}({\bf{s}}^{\vee})}-\nabla_{{\bf{s}}^{\vee}}=-\frac{d_{\gamma}^{\vee}\sqrt{-1}}{2\pi}Re\left(d\left(\log(1+Z^{d_{\gamma}e_{\gamma}})\log(Z^{d_{\gamma}e_{\gamma}})\right)-2\log(1+Z^{d_{\gamma}e_{\gamma}})d\log(Z^{d_{\gamma}e_{\gamma}})\right).$$
Thus
\begin{align*}
    \mu_{\gamma}^*\nabla_{\mu_{\gamma}({\bf{s}}^{\vee})}-\nabla_{{\bf{s}}^{\vee}}=&\,-\frac{ d_{\gamma}^{\vee}\sqrt{-1}}{2\pi}dRe\left(\log(1+Z^{d_{\gamma}e_{\gamma}})\log(Z^{d_{\gamma}e_{\gamma}})+2\Li_2(-Z^{d_{\gamma}e_{\gamma}})\right)\\
    =&\,\frac{d_{\gamma}^{\vee}\sqrt{-1}}{\pi}dRe\left(\til{L}(Z^{d_{\gamma}e_{\gamma}})\right)
\end{align*}
where $\Li_2$ is the dilogarithm function and $\til{L}$ is the modified Rogers dilogarithm function (see \eqref{Equation: dilog} and \eqref{Equation: mrdilog}). This means $\mu_{\gamma}^*\nabla_{\mu_{\gamma}({\bf{s}}^{\vee})}$ is gauge equivalent to $\nabla_{{\bf{s}}^{\vee}}$ via the gauge transformation
\begin{equation}
    \label{Equation: A-side gauge}
    g_{\gamma}(x,y):=\exp\left(-\frac{d_{\gamma}^{\vee}\sqrt{-1}}{\pi}\re\left(\til{L}(Z^{d_{\gamma}e_{\gamma}})\right)\right),
\end{equation}

Since $\Li_2(-Z^{d_{\gamma}e_{\gamma}})$ is invariant under $M^{\circ}$-translation, a straightforward calculation shows that
$$g_{\gamma}(x,y+m)\cdot\tau_{{\bf{s}}^{\vee}}(y,m)=\mu_{\gamma}^*\tau_{\mu_{\gamma}({\bf{s}}^{\vee})}(y,m)\cdot g_{\gamma}(x,y)$$
on $U$, meaning that $g_{\gamma}$ gives an isomorphism $L_{{\bf{s}}^{\vee}}|_U\xrightarrow{\sim}\mu_{\gamma}^*L_{\mu_{\gamma}({\bf{s}}^{\vee})}|_U$.

Next, we need to show that on different branches $U,U'$ of $\log(1+Z^{d_{\gamma}e_{\gamma}})$, the induced maps $g_{\gamma}:L_{{\bf{s}}^{\vee}}|_U\to\mu_{\gamma}^*L_{\mu_{\gamma}({\bf{s}}^{\vee})}|_U$ and $g_{\gamma}':L_{{\bf{s}}^{\vee}}|_{U'}\to\mu_{\gamma}^*L_{\mu_{\gamma}({\bf{s}}^{\vee})}|_{U'}$ agree on the overlap $U\cap U'$. To do so, we first decompose $U\cap U'$ into a disjoint union of open sets:
$$U\cap U'=\bigsqcup_{\lambda\in\bb{Z}}U_{\lambda}.$$
On each $U_{\lambda}$, two branches of $\log(1+Z^{d_{\gamma}e_{\gamma}})$ differ by $2\pi\sqrt{-1}n_{\lambda}$ for some $n_{\lambda}\in\bb{Z}$. Then
$$\mu_{\gamma}'^*2Dh^{-1}(y,-)=\mu_{\gamma}^*2Dh^{-1}(y,-)-2Dn_{\lambda}e_{\gamma},$$
and the two terms in the Rogers dilogarithm function receive monodromy correspondingly:
\begin{align*}
    \Li_2(-Z^{d_{\gamma}e_{\gamma}})&\,\mapsto \Li_2(-Z^{d_{\gamma}e_{\gamma}})-2\pi\sqrt{-1}n_{\lambda}\left(\frac{\pi}{D}h(d_{\gamma}e_{\gamma},z)+\pi\sqrt{-1}\right),\\
    \frac{1}{2}\log(1+Z^{d_{\gamma}e_{\gamma}})\log(Z^{d_{\gamma}e_{\gamma}})&\,\mapsto \frac{1}{2}\log(1+Z^{d_{\gamma}e_{\gamma}})\log(Z^{d_{\gamma}e_{\gamma}})+\pi\sqrt{-1}n_{\lambda}\frac{\pi}{D}h(d_{\gamma}e_{\gamma},z).
\end{align*}
Thus the gauge $g_{\gamma}'$ corresponds to the branch $U'$ is given by
$$g_{\gamma}'(x,y)=\exp(-2Dn_{\lambda}\pi\sqrt{-1}\inner{y,e_{\gamma}})g_{\gamma}(x,y)=\mu_{\gamma}^*\tau_{\mu_{\gamma}({\bf{s}}^{\vee})}(y,h(-n_{\lambda}e_{\gamma},-))g_{\gamma}(x,y).$$
As a whole
$$(\mu_{\gamma}'(z),g_{\gamma}'(x,y)v)=(\mu_{\gamma}(z)-\sqrt{-1}2Dn_{\lambda}e_{\gamma},\mu_{\gamma}^*\tau_{\mu_{\gamma}({\bf{s}}^{\vee})}(y,h(-n_{\lambda}e_{\gamma},-))g_{\gamma}(x,y)v),$$
meaning that $g_{\gamma}|_{U\cap U'}=g_{\gamma}'|_{U\cap U'}$ and giving a global isomorphism $g_{\gamma}:L_{{\bf{s}}^{\vee}}\xrightarrow{\sim}\mu_{\gamma}^*L_{\mu_{\gamma}({\bf{s}}^{\vee})}$.

Next, we prove that for any mutation path $P$ the maximal domain of definition of $g_P$ contains that of $\mu_P$.

\begin{proposition}\label{prop:extend g_P}
    Let $P$ be a mutation path and $U_P\subset T^*N_{\bb{R}}$ the maximum domain of definition of $\mu_P$. The maximum domain of definition of $g_P$ contains $U_P$.
\end{proposition}
\begin{proof}
Let $U_{\gamma}\subset T^*N_{\bb{R}}$ be a branch of $\log(1+Z^{d_{\gamma}e_{\gamma}})$ and $D_{\gamma}^{\vee}\subset T^*N_{\bb{R}}$ be the preimage of the divisor $\{1+Z^{d_{\gamma}e_{\gamma}}=0\}$ under the covering map $T^*N_{\bb{R}}\to\cu{X}_{{\bf{s}}^{\vee}}$. A straightforward calculation shows that
\begin{equation}\label{eqn:extend g}
    \mu_{\gamma}^*h(z,dz)=h(z,dz)-\frac{2D\sqrt{-1}}{\pi}d\log\left(\exp\left(-\frac{d_{\gamma}^{\vee}\sqrt{-1}}{\pi}\til{L}(Z^{d_{\gamma}e_{\gamma}})\right)\right).
\end{equation}
Let
$$G_{\gamma}:=\exp\left(-\frac{d_{\gamma}^{\vee}\sqrt{-1}}{\pi}\til{L}(Z^{d_{\gamma}e_{\gamma}})\right)$$
and note that $g_{\gamma}$ is the (non-constant) angular part of $G_{\gamma}$. Thus it suffices to show that the maximum domain of definition of $G_P$ contains $U_P$.

Write $P=(\gamma_1,\dots,\gamma_t)$. Iterating \eqref{eqn:extend g}, we have
$$\mu_P^*h(z,dz)-h(z,dz)=-\frac{2D\sqrt{-1}}{\pi}d\log(G_P)$$
on $U_{\gamma_1}\cap\cdots\cap U_{\gamma_t}$. If $\mu_P$ extends to a divisor $D_{\gamma_i}^{\vee}\subset T^*N_{\bb{R}}$, then the left hand side extends to $D_{\gamma_i}^{\vee}$. Hence $d\log(G_P)$ is a holomorphic 1-form that is extendable to $D_{\gamma_i}^{\vee}$. Thus, $G_P$ also extends to $D_{\gamma_i}^{\vee}$.
\end{proof}

As a summary, we obtain a $U(1)$-line bundle $(L_{\Gamma^{\vee}},\nabla_{\Gamma^{\vee}})$ on $\cu{X}_{\Gamma^{\vee}}$ with (the normalized) curvature
$$F_{\nabla_{\Gamma^{\vee}}}=\frac{1}{2}\left(\frac{1}
{2D}h(dx,dx)+2Dh^{-1}(dy,dy)\right).$$
Moreover, the holomorphic symplectic form $\Omega_{\Gamma^{\vee}}$ satisfies
\begin{align*}
    \Omega_{\Gamma^{\vee}}=&\,\frac{1}{4D}h(dz,dz)
    \\=&\,\frac{1}{2}\left(\frac{1}{2D}h(dx,dx)-2Dh(h^{-1}(dy,-),h^{-1}(dy,-))\right)+\frac{\sqrt{-1}}{2}\left(h(dx,h^{-1}(dy,-))+h(h^{-1}(dy,-),dx)\right)
    \\=&\,\frac{1}{2}\left(\frac{1}{2D}h(dx,dx)+2Dh^{-1}(dy,dy)\right)+\sqrt{-1}dx\wedge dy
    \\=&\,F_{\nabla_{\Gamma^{\vee}}}+\sqrt{-1}\omega_{\Gamma^{\vee}}.
\end{align*}
Thus $\cu{B}_{cc}:=(\cu{X}_{\Gamma^{\vee}},L_{\Gamma^{\vee}},\nabla_{\Gamma^{\vee}})$ defines a space-filling A-brane on the symplectic manifold $(\cu{X}_{\Gamma^{\vee}},\omega_{\Gamma^{\vee}})$. Similarly, for each $k \in \mathbb{Z}_{>0}$, $\cu{B}_{cc}^{(k)}:=(\cu{X}_{\Gamma^{\vee}},L_{\Gamma^{\vee}}^{\otimes k},\nabla_{\Gamma^{\vee}}^{\otimes k})$ is a space-filling A-brane on $(\cu{X}_{\Gamma^{\vee}},k\omega_{\Gamma^{\vee}})$.

\begin{remark}
    For each $\gamma$-labelled edge $w\to w'$ of the mutation
    tree, one may multiply $g_\gamma$ by an arbitrary constant $c_{\gamma,w} \in U(1)$ to obtain alternative gauge transformations. Since the mutation tree has no cycles, these changes can be absorbed by constant unitary rescalings of the local frames. Thus all such choices yield isomorphic Hermitian
    line bundles with unitary connection on $\cu X_{\Gamma^\vee}$.
\end{remark}

\subsection{The definition of $\Hom_A(\cu{B}_{cc}^{(k)},\cu{B}_{cc}^{(k)})$}\label{sec:Hom_A}
Fix a level $k\in\mathbb Z_{>0}$ and set $q:=e^{\frac{\pi\sqrt{-1}}{kD}}$, a primitive $2kD$-root of unity. Our definition of $\operatorname{Hom}_A
(\cu B_{cc}^{(k)},\cu B_{cc}^{(k)})$
uses an analytic realization of the Fock--Goncharov quantum mutation formulas \cite[Section 3.3]{FocGon2009a}, specialized at $q$.

We first recall these formulas in the algebraic setting. To each dual seed $\mathbf s^\vee$, we associate the algebraic quantum torus
$(\mathbb C[N^\circ],\star_{k^{-1}})$, with multiplication
\[
    Z^n\star_{k^{-1}}Z^{n'}=q^{-\frac{1}{2}h(n,n')}Z^{n+n'}.
\]
By Assumption \ref{ass:nondeg}, the assignment $Z^m \mapsto Z^{2kDh^{-1}(m)}$, $m \in M^\circ$, defines a $\mathbb C$-algebra isomorphism
\[
    \iota: \bb{C}[M^\circ] \to Z(\mathbb C[N^\circ],\star_{k^{-1}}),
\]
where $Z(\mathbb C[N^\circ],\star_{k^{-1}})$ is the center of $(\mathbb C[N^\circ],\star_{k^{-1}})$.

For $\gamma\in I_{\uf}$, the \emph{quantum mutation map}
$\widehat\mu_\gamma^*$ is an isomorphism from the noncommutative fraction field of the quantum torus
associated with $\mu_\gamma(\mathbf s^\vee)$ to that associated with $\mathbf s^\vee$, given by
\begin{equation}\label{eqn:quantum_wall}
    \widehat{\mu}_{\gamma}^*:Z^n\mapsto
    \begin{dcases}
        Z^n\star_{k^{-1}} \left( \prod_{j=1}^{h(n,e_{\gamma})}(1+q^{d_{\gamma}(j-\frac{1}{2})}Z^{d_{\gamma}e_{\gamma}}) \right)^{-1} & \text{ if }h(n,e_{\gamma})>0,\\
        Z^n\star_{k^{-1}}\prod_{j=1}^{-h(n,e_{\gamma})}(1+q^{-d_{\gamma}(j-\frac{1}{2})}Z^{d_{\gamma}e_{\gamma}}) & \text{ if }h(n,e_{\gamma})<0,\\
        Z^n & \text{ if }h(n,e_{\gamma})=0.
    \end{dcases}
\end{equation}
Since $\star_{k^{-1}}$ agrees with ordinary multiplication for rational functions of $Z^{d_\gamma e_\gamma}$, the products and inverses in the factors following $Z^n\star_{k^{-1}}$ are understood in the ordinary commutative sense. As $k\to\infty$, we have $q\to1$, and \eqref{eqn:quantum_wall} recovers the classical mutation formula for $\cu{X}_{\Gamma^\vee}$. Thus the quantum mutation maps deform the classical mutation maps, compatibly with the quantization of the seed tori.

For a path $P=(\gamma_1,\ldots,\gamma_t)$, the composition
$\widehat\mu_P^*:=\widehat\mu_{\gamma_1}^*\circ\cdots\circ
\widehat\mu_{\gamma_t}^*$ is an isomorphism from the noncommutative fraction field of the terminal seed quantum torus to that of the initial seed quantum torus.

\begin{proposition}\label{Proposition: Laurent phenomenon}
    For every $n\in N^\circ$, there exists
$r_{n}\in\mathbb{Z}_{\geq0}$ such that
\[
    \iota\left(
        \mu_P^*\left(\prod_{\alpha\in I}
        Z^{\mu_P(f_\alpha)}\right)
    \right)^{r_{n}} \star_{k^{-1}} \widehat{\mu}_P^*(Z^n) \in \bb{C}[N^\circ],
\]
where $\{f_\alpha | \alpha \in I \}$ is the basis of $M^\circ$ associated with the initial seed of $P$.
\end{proposition}

Thus, central localization over the maximal domain of
the classical $\cu A_\Gamma$-cluster mutation $\mu_P$ suffices to
define $\widehat{\mu}_P^*(Z^n)$. This allows us to pass to analytic localizations.

The proof uses the quantum Laurent phenomenon at roots of unity
\cite[Theorem 3.10]{NguTraYak2025} and is deferred until after
the construction of $\operatorname{Hom}_A(\cu B_{cc}^{(k)},\cu B_{cc}^{(k)})$. We first verify the proposition directly in the one-edge case, where the localization mechanism is explicit. The case $h(n, e_\gamma) \leq 0$ is immediate, so we focus on $h(n, e_\gamma) > 0$.

For $r \in \mathbb{Z}_{>0}$, since $2kd_\gamma^\vee$ is even and the numbers $q^{d_\gamma(j-\frac12)}$, $1\leq j\leq 2kd_\gamma^\vee \cdot r$, run through all $2kd_\gamma^\vee$-th roots of $-1$, each $r$ times, we have
    $$\prod_{j=1}^{2kd_{\gamma}^{\vee} \cdot r}(1+q^{d_{\gamma}(j-\frac{1}{2})}Z^{d_{\gamma}e_{\gamma}})=\left( 1+(Z^{d_{\gamma}e_{\gamma}})^{2kd_{\gamma}^{\vee}} \right)^r
    = \iota \left( 1+Z^{h(e_\gamma,-)} \right)^r.$$
    Put $r_n = \left\lceil \frac{h(n, e_\gamma)}{2k d_\gamma^\vee} \right\rceil$.
Then \eqref{eqn:quantum_wall} becomes
\[
\widehat\mu_\gamma^*(Z^n)
=
\iota\left( 1+Z^{h(e_\gamma,-)} \right)^{-r_n} \star_{k^{-1}} \left( Z^n \star_{k^{-1}} \prod_{j= h(n,e_{\gamma}) +1}^{2k d_\gamma^\vee \cdot r_n}(1+q^{d_{\gamma}(j-\frac{1}{2})}Z^{d_{\gamma}e_{\gamma}}) \right).
\]
A direct computation using classical mutations formulas gives 
\[
    \left( 1+Z^{h(e_\gamma,-)} \right)^{-r_n} = \left( \mu_\gamma^*(F_\gamma) \right)^{-r_n} F_\gamma^{r_n},
\]
where $F_\gamma := \prod_{\alpha \in I} Z^{\mu_\gamma(f_\alpha)}$. Thus, $\iota\left( \mu_\gamma^*(F_\gamma) \right)^{r_n} \star_{k^{-1}} \widehat{\mu}_\gamma^*(Z^n) \in \bb{C}[N^\circ]$.

At a fixed non-formal value of $q$, the quantum mutation formulas \eqref{eqn:quantum_wall} do not directly define a sheaf of algebras on $\cu X_{\Gamma^\vee}$. Fock--Goncharov organize quantum tori and their mutation maps into a \emph{quantum space}, formulated as a functor from a groupoid to a category whose objects are quantum tori \cite[Proposition 3.8]{FocGon2009a}.

We now turn to the analytic construction. For each vertex $w$, define the \emph{analytic quantum torus}
$$\msc{D}_w^{(k)} := \left( \mathcal O(\cu{X}_{{\bf{s}}_w^\vee}), \star_{k^{-1}} \right),$$
where the quantum-torus product extends continuously from Laurent polynomials to holomorphic functions in the compact-open Fr\'echet topology. Heuristically, we regard $\{\msc{D}_w^{(k)}\}_{w\in V(\mf{T})}$ as the coordinate algebras of an atlas for a non-commutative space $\cu{X}_{\Gamma^\vee}^{\nc}$, whose structure sheaf $\msc{D}_{\Gamma^\vee}^{(k)}$ is encoded by the overlap algebras and quantum mutation maps. Together with Fock--Goncharov's functorial viewpoint, this suggests a description by a site equipped with a sheaf of non-commutative algebras, whose cohomology should describe the A-model endomorphism algebra $\operatorname{Hom}_A
(\cu B_{cc}^{(k)},\cu B_{cc}^{(k)})$.

Guided by this interpretation, we define the endomorphism algebra through the \v{C}ech complex of a presheaf on the following category. Its objects are finite subsets of $V(\mf{T})$, including $\emptyset$, with an arrow $J\to I$
whenever $I\subseteq J$. We first define the presheaf on objects $I \neq \emptyset$.

Choose a vertex $w\in I$. The isomorphism $\iota: \bb{C}[M^\circ] \to Z(\bb{C}[N^\circ], \star_{k^{-1}})$ extends to a $\mathbb C$-algebra isomorphism from $\mathcal O(\cu A_{{\bf{s}}_w})$ to the center of $\msc D_{w}^{(k)}$. For any complete set of representatives $\Delta \subset N^\circ$ of $N^\circ/2kDh^{-1}(M^\circ)$, $\{Z^n\mid n\in\Delta \}$ forms an $\mathcal O(\cu A_{{\bf s}_w})$-module basis of $\msc D_{w}^{(k)}$. In particular, $\msc D_{w}^{(k)}$ is a free $\mathcal O(\cu A_{{\bf{s}}_w})$-module of rank $[N^\circ:2kDh^{-1}(M^\circ)]$. Let $U_I^w\subset\cu A_{\mathbf{s}_w}$ denote the common overlap expressed in the reference chart. We define
\[
    \msc D_I^{(k);w}
    :=
    \mathcal O(U_I^w)
    \otimes_{\mathcal O(\cu A_{\mathbf{s}_w})}
    \msc D_w^{(k)},
\]
with multiplication given by the
$\mathcal O(U_I^w)$-bilinear extension of
$\star_{k^{-1}}$. This replaces algebraic central localization by extension to arbitrary holomorphic central coefficients on $U_I^w$.
For $I=\{w\}$, this recovers $\msc D_w^{(k)}$.

For distinct $w,w'\in I$, let $P$ be the mutation path
from $w$ to $w'$, and set $F_P:=\prod_{\alpha \in I} Z^{\mu_P(f_\alpha)}$,
where $\{f_\alpha| \alpha \in I \}$ is the basis of $M^\circ$ associated with $\mathbf s_w$.
Since $\mu_P^*(F_P)$ is nowhere vanishing on $U_I^w$,
Proposition \ref{Proposition: Laurent phenomenon} ensures that
the algebraic quantum mutation takes every monomial into
$\msc D_I^{(k);w}$. By the finite free module descriptions and compatibility with classical pullback on the center, we extend it to an algebra homomorphism
\[
    \widehat\mu_P^*:
    \msc D_I^{(k);w'}\to\msc D_I^{(k);w}.
\]
Explicitly, for $n\in N^\circ$ and $f\in\mathcal O(U_I^{w'})$,
\[
    \widehat\mu_P^*(f\otimes Z^n)
    =
    \mu_P^*(f\,F_P^{-r_n})\otimes Q_n,
\]
where $r_n\in\mathbb Z_{\geq0}$ is as in
Proposition \ref{Proposition: Laurent phenomenon} and $Q_n:=
    \iota(\mu_P^*(F_P))^{r_n}\star_{k^{-1}}
    \widehat\mu_P^*(Z^n)\in\mathbb C[N^\circ]$. The extension is independent of the choice of $r_n$. The inverse quantum mutation extends in the same way, so $\widehat\mu_P^*$ is an isomorphism. These extensions inherit the cocycle identities of the algebraic quantum mutations. Consequently, they canonically identify the algebras $\msc D_I^{(k);w}$ for all $w\in I$, defining an overlap algebra $\msc D_I^{(k)}$ independent of the reference vertex, with
$\msc D_{\{w\}}^{(k)}=\msc D_w^{(k)}$.

For $I\subseteq J$, further localization gives the restriction map $\msc D_I^{(k)}\to\msc D_J^{(k)}$. Writing
$\msc D_{w_0\cdots w_p}^{(k)}
:=\msc D_{\{w_0,\ldots,w_p\}}^{(k)}$,
we obtain the complex
$$\prod_{w_0}\msc{D}_{w_0}^{(k)} \overset{\delta_0}{\longrightarrow} \prod_{w_0,w_1}\msc{D}_{w_0w_1}^{(k)} \overset{\delta_1}{\longrightarrow} \prod_{w_0,w_1,w_2}
        \msc{D}_{w_0w_1w_2}^{(k)} \overset{\delta_2}{\longrightarrow} \cdots$$
where all indices range over $V(\mf T)$ and
the differentials are alternating sums of
restriction maps. Setting $\msc D_\emptyset^{(k)}:=\ker\delta_0$
extends the presheaf to the terminal object:
its restriction to $\msc D_I^{(k)}$ is the
projection to $\msc D_w^{(k)}$ followed by
localization, for any $w\in I$. The defining
compatibility condition in $\ker\delta_0$
makes this independent of $w$.
The displayed complex is then precisely the
\v{C}ech complex of this presheaf associated
with the family
$\{\{w\}\to\emptyset\}_{w\in V(\mf T)}$. We write $H^{\bullet}(\cu{X}_{\Gamma^{\vee}}^{\nc},\msc{D}_{\Gamma^{\vee}}^{(k)})$ for its cohomology, and define
$$\Hom_A(\cu{B}_{cc}^{(k)},\cu{B}_{cc}^{(k)}):=(H^{\bullet}(\cu{X}_{\Gamma^{\vee}}^{\nc},\msc{D}_{\Gamma^{\vee}}^{(k)}),\star_{k^{-1}}).$$

We now return to the proof of Proposition \ref{Proposition: Laurent phenomenon}. We temporarily enlarge the lattice to
$$\til{N} := N^\circ + h^{-1}(M).$$
The inclusion $N^\circ\subset\tilde{N}$ has finite index, since $Dh^{-1}(M) \subset Dh^{-1}(M^\circ) \subset N^\circ$ by Assumption \ref{ass:nondeg}. The product $\star_{k^{-1}}$ extends to $\bb{C}[\tilde{N}]$ by the same formula: $Z^n \star_{k^{-1}} Z^{n'} = q^{-\frac{1}{2}h(n, n')} Z^{n+n'}$ for $n, n' \in \til{N}$. Moreover, for every $\gamma \in I_{\uf}$, $h(h^{-1}(M), e_\gamma) = \langle M, e_\gamma \rangle \subset \bb{Z}$. Thus, the quantum mutation formula \eqref{eqn:quantum_wall} also makes sense in the fraction field of the enlarged quantum torus. We first consider the subalgebra $(\bb{C}[h^{-1}(M)],\star_{k^{-1}})$, to which we will apply
the quantum Laurent phenomenon at roots of unity.

\begin{lemma}\label{Lemma: Laurent phenomenon}
    Let $P$ be a mutation path, $\{f_\alpha|\alpha \in I\}$ be the basis of $M^\circ$ associated with its initial seed and $F_P = \prod_{\alpha\in I}Z^{\mu_P(f_\alpha)}$. For all $m \in M^\circ$, there exists $r_m \in \bb{Z}_{\geq 0}$ such that
    \[
        \iota\left( \mu_P^*\left( F_P \right) \right)^{r_m} \star_{k^{-1}} \widehat{\mu}_P^*(Z^{h^{-1}(m)}) \in \bb{C}[h^{-1}(M)].
    \]
\end{lemma}
\begin{proof}
    We verify the hypotheses of \cite[Theorem 3.10]{NguTraYak2025} and identify our quantum mutations with the seed mutations defined in \cite[Section 3.1]{NguTraYak2025}. We use the basis $\{ h^{-1}(e_\alpha^*) | \alpha \in I \}$ to identify $h^{-1}(M)$ with $\bb{Z}^I$. Assumption \ref{ass:nondeg} and $M \subset M^\circ$ give $\Lambda_{\alpha\beta} := D h^{-1}(e_\alpha^*, e_\beta^*)\in \bb Z$. Thus $\Lambda = (\Lambda_{\alpha\beta})_{\alpha, \beta \in I}$ is an integral skew-symmetric matrix. By the definition of the fixed data $\Gamma$, $\til{B} := (-\epsilon_{\alpha\gamma})_{\alpha \in I, \gamma \in I_{\uf}}$ is an integral matrix satisfying $D d_\alpha (-\epsilon_{\alpha\beta}) = -Dd_\beta (-\epsilon_{\beta\alpha})$. Moreover, for all $\alpha \in I$ and $\gamma \in I_{\uf}$,
\[
    \sum_{\beta \in I} (-\epsilon_{\beta\gamma}) \cdot D h^{-1}(e_\beta^*, e_\alpha^*) = D \sum_{\beta \in I} h(e_\beta, d_\gamma e_\gamma)  h^{-1}(e_\alpha^*, e_\beta^*) = D h(h^{-1} (e_\alpha^*), d_\gamma e_\gamma) = \delta_{\alpha \gamma} Dd_\gamma.
\]
Therefore, the pair $(\Lambda, \til{B})$ is $4kD^2$-compatible in the sense of \cite[Definition 3.2]{NguTraYak2025}.

Setting $\varepsilon^{1/2} = q^{\frac{1}{2D}}$, the root of unity based quantum torus $\cu{T}_\varepsilon(\Lambda)$ introduced in \cite[Section 3.1]{NguTraYak2025} becomes $(\bb{C}[h^{-1}(M)], \star_{k^{-1}})$ after extending coefficients to $\bb C$. Under this identification, our quantum mutations agree with
the seed mutations of \cite[Proposition 3.5]{NguTraYak2025}. Indeed, \eqref{eqn:quantum_wall} gives
\[
    \widehat\mu_\gamma^*(Z^{h^{-1}(\mu_\gamma(e_\alpha^*))})= 
    \begin{dcases}
    Z^{-h^{-1}(e_\gamma^*)+\sum_{\beta \in I}[-\epsilon_{\beta\gamma}]_+h^{-1}(e_\beta^*)}
    +
    Z^{-h^{-1}(e_\gamma^*)+\sum_{\beta \in I} [\epsilon_{\beta\gamma}]_+h^{-1}(e_\beta^*)} & \text{ if }\alpha=\gamma,\\
    Z^{h^{-1}(e_\alpha^*)} & \text{ if } \alpha\neq \gamma,
\end{dcases}
\]
which is precisely the exchange relation determined by
the $\gamma$-th column of $\widetilde B$ appeared in \cite[Proposition 3.6]{NguTraYak2025}. Thus \cite[Theorem 3.10]{NguTraYak2025} applies and for each $\alpha \in I$, it yields
\[
    Y_\alpha := \widehat{\mu}_P^* \left( Z^{h^{-1}(\mu_P(e_\alpha^*))} \right) \in \bb{C}[h^{-1}(M)].
\]
Compatibility of quantum mutation with $\iota$, together with
$e_\alpha^*=d_\alpha f_\alpha$, gives
\[
    \iota\left(\mu_P^*(Z^{\mu_P(f_\alpha)})\right)
    =
    Y_\alpha^{\frac{2kD}{d_\alpha}} \in \bb{C}[h^{-1}(M)].
\]
For general $m\in M$, write $m=\sum_{\alpha\in I}a_\alpha\mu_P(e_\alpha^*)$, where $a_\alpha\in\bb Z$. Choose $r_m \in \bb{Z}_{\geq0}$ such that $a_\alpha+r_m \frac{2kD}{d_\alpha} \geq0$ for every $\alpha \in I$. Since the $Y_\alpha$ quasi-commute, $\iota\left( \mu_P^*\left(F_P\right) \right)^{r_m} \star_{k^{-1}}\widehat\mu_P^*(Z^{h^{-1}(m)})$ is a quantum product of the terms $Y_\alpha^{a_\alpha+r_m \frac{2kD}{d_\alpha}}$ up to a complex scalar multiple and hence lies in $\bb C[h^{-1}(M)]$.
\end{proof}

\begin{proof}[Proof of Proposition \ref{Proposition: Laurent phenomenon}]
Define $F_P := \prod_{\alpha\in I} Z^{\mu_P(f_\alpha)}$. Fix $n \in N^\circ$. Decompose $n$ as 
\[
    n = h^{-1}(m) + (n-h^{-1}(m)),
\]
where we set $m := \sum_{\gamma \in I_{\uf}} h(n, e_\gamma) e_\gamma^* \in M$ so that $h(n-h^{-1}(m), N_{\uf}) = 0$ and thus by \eqref{eqn:quantum_wall},
\[
    \widehat{\mu}_P^* \left( Z^{n-h^{-1}(m)} \right) = Z^{n-h^{-1}(m)} \in \bb{C}[\til{N}].
\]
Using $Z^n = q^{\frac{1}{2} h(h^{-1}(m), n)} Z^{h^{-1}(m)} \star_{k^{-1}} Z^{n-h^{-1}(m)}$ and applying Lemma \ref{Lemma: Laurent phenomenon} to $m \in M$ yield
\begin{align*}
    \iota(\mu_P^*(F_P))^{r_{n}} \star_{k^{-1}} \widehat{\mu}_P^* \left( Z^n \right) \in \bb{C}[\til{N}],
\end{align*}
for some $r_n \in \bb{Z}_{>0}$. The fact that $\iota(\mu_P^*(F_P))^{r_{m}}$ and $\widehat{\mu}_P^* \left( Z^n \right)$ lie in the noncommutative fraction field of $(\bb{C}[N^\circ], \star_{k^{-1}})$ then forces that $\iota(\mu_P^*(F_P))^{r_{m}} \star_{k^{-1}} \widehat{\mu}_P^* \left( Z^n \right) \in \bb{C}[N^\circ]$.
\end{proof}

\section{The mirror B-brane}\label{sec:B-brane}

This section is devoted to the construction of a B-brane $\check{\cu{B}}_{cc}^{(k)}$, which we view as the mirror B-brane of $\cu{B}_{cc}^{(k)}$. The idea is to apply geometric quantization on each fiber $M_{\bb{R}}/M^{\circ}$ of $\cu{X}_{{\bf{s}}^{\vee}}$ via a choice of real polarization determined by the integral symplectic form $Dh^{-1}$. Let $x, y, \check{y}, \check z_{(k)}$ be the coordinates for the seed charts introduced in Subsection \ref{Subsection: symplectic and complex structures}. Henceforth, we drop the subscript $(k)$ in $\check z_{(k)}$ for the ease of notations.

To construct the mirror B-brane, we first choose a real polarization for $(M_{\bb{R}}/M^{\circ},Dh^{-1}|_{M_{\bb{R}}/M^{\circ}})$ induced by a Lagrangian torus fibration (cf. \cite{SueYau2026}). By non-degeneracy and integrality of $Dh^{-1}$ on $M^{\circ}$, we can choose integral affine coordinates $(y^i)$ on $M_{\bb{R}}$ such that
$$Dh^{-1}=\sum_{i=1}^dh_idy^i\wedge dy^{i+d}$$
for some unique positive integers $h_i$'s so that $h_1|\,h_2|\cdots|\,h_d$. Note that the affine coordinates $(y^i)$ here may not agree with the affine coordinate induced by any seeds. Such coordinate induces a Lagrangian splitting
$$M^{\circ}=M_1\oplus M_2,$$
where
\begin{align*}
    M_1:=\,\Span_{\bb{Z}}\left(\pd{}{y^1},\dots,\pd{}{y^d}\right), \quad M_2:=\,\Span_{\bb{Z}}\left(\pd{}{y^{1+d}},\dots,\pd{}{y^{2d}}\right).
\end{align*}
Dually, we have the Lagrangian (with respect to $h$) splitting $N^{\circ}=N_1\oplus N_2$ with
\begin{align*}
    N_1:=\,\Span_{\bb{Z}}\left(dy^1,\dots,dy^d\right), \quad N_2:=\,\Span_{\bb{Z}}\left(dy^{1+d},\dots,dy^{2d}\right).
\end{align*}
For each $n\in N^{\circ}$ and $m\in M^{\circ}$, we write $n=(n_1,n_2)\in N_1\oplus N_2$ and $m=(m_1,m_2)\in M_1\oplus M_2$. Define
$$K:=N_1/2kDh^{-1}(M_2)=\bigoplus_{i=1}^d\bb{Z}/2kh_i\bb{Z}\cdot dy^i$$
and for each seed $w$, the free $\cu{O}_{TN_{\bb{R}}}$-module
$$\check{E}^{(k)}:=\text{Map}(K,\bb{C})\otimes_{\bb{C}}\cu{O}_{TN_{\bb{R}}}=\bigotimes_{i=1}^d\cu{O}_{TN_{\bb{R}}}^{\oplus 2kh_i}\cong\cu{O}_{TN_{\bb{R}}}^{\oplus R},$$
where $R:=\Pf(2kDh^{-1})=2^dk^dh_1\cdots h_d$ is the Pfaffian of $2kDh^{-1}$.

\begin{remark}
    One can regard $\text{Map}(K,\bb{C})$ as the space of real-polarized sections of the level $k$ pre-quantum line bundle $(L^{\otimes k}|_{M_{\bb{R}}/M^{\circ}},\nabla^{\otimes k}|_{M_{\bb{R}}/M^{\circ}})$ on the symplectic torus $(M_{\bb{R}}/M^{\circ},F_{\nabla}|_{M_{\bb{R}}/M^{\circ}})$. Via the real polarization $M_{\bb{R}}/M^{\circ}\to M_{1,\bb{R}}/M_1$, the set of Bohr-Sommerfeld fibers of $(M_{\bb{R}}/M^{\circ},L^{\otimes k}|_{M_{\bb{R}}/M^{\circ}},\nabla^{\otimes k}|_{M_{\bb{R}}/M^{\circ}})$ are identified with the set of lattices points in $M_{1,\bb{R}}/M_1$, which is the subset
    $$BS_k:=\left\{\sum_{i=1}^d\frac{m_i}{2kh_i}\pd{}{y^i} \text{ mod }M_1\,\bigg|\,m_i\in\bb{Z}\right\}\subset M_{1,\bb{R}}/M_1.$$
    For $n_1 \in N_1$, let $[n_1]$ denotes its equivalence class in $K$. The discrete Fourier transform
    $$f\mapsto\left(b\mapsto\sum_{[n_1]\in K}f([n_1])e^{2\pi\sqrt{-1}\inner{n_1,b}}\right)$$
    defines an isomorphism $\text{Map}(K,\bb{C})\cong\text{Map}(BS_k,\bb{C})$.
\end{remark}

Define $\rho:N^{\circ}\to Aut(\check{E}^{(k)})$ by
$$(\rho(n)\cdot f)(v):=q^{h\left(n_2, v + \frac{1}{2} n_1\right)}f(v+[n_1]).$$
We write $\rho(n)$ in matrix form with respect to the frame $(f_{[\vec{j}]})_{[\vec{j}]\in K}$ of $\check{E}^{(k)}$ over $TN_{\bb{R}}$, where for all $v \in K$,
\begin{equation}
    \label{Equation: standard frame}
    f_{[\vec{j}]}(v):=\begin{dcases}
    1 & \text{ if } v=[\vec{j}],\\
    0 & \text{ if } v \neq [\vec{j}].
\end{dcases}
\end{equation}
It is obvious that $\rho(n)$ acts on the basis element by
\begin{equation}
    \label{Equation: component formula of rho}
    \rho(n)f_{[\vec{j}]}=q^{h\left(n_2, \vec{j}-\frac{1}{2}\right)}f_{[\vec{j}-n_1]}.
\end{equation}
Writing $\vec{j} = j_1 dy^1 + \cdots + j_d dy^d$, we have $f_{[\vec{j}]} =f_{1j_1}\otimes\cdots\otimes f_{dj_d}$, where
$$f_{ij}(v):=\begin{dcases}
    1 & \text{ if }v=jdy^i \text{ mod }2kh_i,\\
    0 & \text{ otherwise}.
\end{dcases}$$
Let
$$q_i:=e^{\frac{\pi\sqrt{-1}}{kh_i}}$$
be a $2kh_i$-root of unity. Define the corresponding $2kh_i\times 2kh_i$ shift and clock matrices
$$S_i:=
\begin{pmatrix}
0 & 1 & 0 & \cdots & 0 & 0\\
0 & 0 & 1 & \cdots & 0 & 0\\
0 & 0 & 0 & \cdots & 0 & 0\\
\vdots & \vdots & \ddots & \vdots & \vdots\\
0 & 0 & 0 & \cdots & 0 & 1\\
1 & 0 & 0 & \cdots & 0 & 0
\end{pmatrix},\quad 
C_i:=\begin{pmatrix}
1 & 0 & 0 & \cdots & 0\\
0 & q_i^2 & 0 & \cdots & 0\\
0 & 0 & q_i & \cdots & 0\\
\vdots & \vdots & \vdots & \ddots & \vdots\\
0 & 0 & 0 & \cdots & q_i^{2kh_i-1} 
\end{pmatrix}.$$
Then for each $n=(n_1,n_2)=(n_1^{(1)},\dots,n_1^{(d)},n_2^{(1)},\dots,n_2^{(d)})\in N^{\circ}$, the matrices
\begin{align*}
    S^{n_1}=S_1^{n_1^{(1)}}\otimes\cdots\otimes S_d^{n_1^{(d)}}\\
    C^{n_2}=C_1^{n_2^{(1)}}\otimes\cdots\otimes  C_d^{n_2^{(d)}}
\end{align*}
acts on $\cu{O}_{TN_{\bb{R}}}^{\oplus R}$.  Using the commutation relation
$$\begin{dcases}
    S_iC_j=q_i\delta_{ij}C_jS_i,\\
    [S_i,S_j]=[C_i,C_j]=0,
\end{dcases}$$
one obtains the fundamental commutation relation:
$$S^{n_1}C^{n_2}=q^{-h(n_1,n_2)}C^{n_2}S^{n_1}.$$
With respect to the basis $(f_{[\vec{j}]})_{[\vec{j}] \in K}$, we have
$$\rho(n)=q^{\frac{1}{2}h(n_1,n_2)}S^{n_1}C^{n_2}.$$

\begin{proposition}\label{prop:rho properties}
    $\rho(n)$ satisfies
    \begin{enumerate}
        \item $\rho(n)=\Id_R$ if and only if $n\in 2kDh^{-1}(M^{\circ})$.
        \item $\rho(n+n')=q^{\frac{1}{2}h(n,n')}\rho(n)\rho(n')$,
        \item $\rho(n)\rho(n')=q^{-h(n,n')}\rho(n')\rho(n)$,
    \end{enumerate}
    for all $n,n'\in N^{\circ}$.
\end{proposition}

Define
$$\check{\tau}(\check{z},n):=\exp\left(\frac{\pi}{2D}h(n,\check{z})\right)\rho(n).$$
A straightforward checking gives the following

\begin{corollary}
    $\check{\tau}(\check{z},n)$ defines a fiberwise automorphic factor and hence induces a rank $\Pf(2kDh^{-1})$ holomorphic vector bundle $\check{E}^{(k)}$ on $TN_{\bb{R}}/N^{\circ}$.
\end{corollary}

To each seed ${\bf{s}}$, we associate a copy $\check{E}_{{\bf{s}}}^{(k)}$ of $\check{E}^{(k)}$. Next, we glue $\{\check{E}_{{\bf{s}}_w}^{(k)}\}_{w\in V(\mf{T})}$ to a holomorphic vector bundle on $\cu{A}_{\Gamma}$, that is, we need to show that $\mu_{\gamma}^*\check{\tau}_{\mu_{\gamma}({\bf{s}})}$ is gauge equivalent to $\check{\tau}_{{\bf{s}}}$. The argument is similar to the gluing of $(L,\nabla)$ in Section \ref{sec:B_cc} but with a more complicated gauge. Choose a branch $V\subset TN_{\bb{R}}$ of $\log(1+ Z^{h(e_{\gamma},-)})$ and define the gauge transformation
\begin{align*}
    \check{g}_{\gamma}^{(k)}(\check{z}):=&\, \exp\left(\frac{\sqrt{-1}}{4k\pi d_{\gamma}^{\vee}}\til{L}(Z^{h(e_{\gamma},-)})\right)P_{\gamma}(X_{\gamma,k})
\end{align*}
where $X_{\gamma,k}:=e^{\frac{\pi}{D} h(d_{\gamma}e_{\gamma},\check{z})}\rho(d_{\gamma}e_{\gamma})$ and $P_\gamma := P_{2kd_\gamma^\vee}(-; q^{\frac{d_\gamma}{2}})$ is the cyclic dilogarithm function (see \eqref{eqn: cyclic dilogarithm function}). Explicitly,
$$P_{\gamma}(X_{\gamma,k})=\prod_{j=0}^{2kd_{\gamma}^{\vee}-1}\left(\Id+q^{\frac{d_{\gamma}}{2}(2j+1)}X_{\gamma,k}\right)^{\frac{2j-2kd_{\gamma}^{\vee}+1}{4kd_{\gamma}^{\vee}}}.$$

Let us explain the definition of $\check{g}_{\gamma}^{(k)}$. First of all, we define each factor of $\check{g}_{\gamma}^{(k)}$ by power series on $| Z^{h(e_{\gamma},-)}|<\delta$, for $\delta>0$ sufficiently small. Then we analytic continue $\check{g}_{\gamma}^{(k)}$ to $V$ by choosing a path from a point $p_0\in V$ where $|Z^{h(e_{\gamma},-)}(p_0)|<\delta$ to a point $p\in V$. Explicitly, we have
\begin{align*}
    \log(1+ Z^{h(e_{\gamma},-)}(p))=&\,\log(1+ Z^{h(e_{\gamma},-)}(p_0))+\int_{p_0}^p\frac{1}{1+ Z^{h(e_{\gamma},-)}}d Z^{h(e_{\gamma},-)},\\
    \Li_2(- Z^{h(e_{\gamma},-)}(p))=&\,\Li_2(- Z^{h(e_{\gamma},-)}(p_0))-\int_{p_0}^p\frac{\log(1+ Z^{h(e_{\gamma},-)})}{ Z^{h(e_{\gamma},-)}}d Z^{h(e_{\gamma},-)},\\
    \log(\Id+q^{d_{\gamma}(j+\frac{1}{2})}X_{\gamma,k}(p))=&\,\log(\Id+q^{d_{\gamma}(j+\frac{1}{2})}X_{\gamma,k}(p_0))+\int_{p_0}^pq^{d_{\gamma}(j+\frac{1}{2})}(\Id+q^{d_{\gamma}(j+\frac{1}{2})}X_{\gamma,k})^{-1}dX_{\gamma,k}.
\end{align*}

\begin{proposition}\label{prop:gauge relation B-side}
    The following equality holds for all $n\in N^{\circ}$:
    $$\check{g}_{\gamma}^{(k)}\left(\check{z}+\frac{\sqrt{-1}}{k}n\right)\check{\tau}_{{\bf{s}}}(\check{z},n)=\mu_{\gamma}^*\check{\tau}_{\mu_{\gamma}({\bf{s}})}(\check{z},n)\check{g}_{\gamma}^{(k)}(\check{z}).$$
\end{proposition}
\begin{proof}
    We compute
    \begin{align*}
        & \check{g}_{\gamma}^{(k)}\left(\check{z}+\frac{\sqrt{-1}}{k}n\right)\\
        =&\, \exp\left(-\frac{\sqrt{-1}}{4kd_{\gamma}^{\vee}}h(e_{\gamma},\sqrt{-1}n)\log(1+ Z^{h(e_{\gamma},-)})\right)\exp\left(\frac{\sqrt{-1}}{4k\pi d_{\gamma}^{\vee}}\til{L}(Z^{h(e_{\gamma},-)})\right)P_{\gamma}(q^{h(d_{\gamma}e_{\gamma},n)}X_{\gamma,k})\\
        =&\,\exp\left(-\frac{1}{4kd_{\gamma}^{\vee}}h(n,e_{\gamma})\log(1+ Z^{h(e_{\gamma},-)})\right)\exp\left(\frac{\sqrt{-1}}{4k\pi d_{\gamma}^{\vee}}\til{L}(Z^{h(e_{\gamma},-)})\right)P_{\gamma}(q^{h(d_{\gamma}e_{\gamma},n)}X_{\gamma,k}).
    \end{align*}
    On the other hand
    $$\mu_{\gamma}^*\check{\tau}_{\mu_{\gamma}({\bf{s}})}(\check{z},n)=\exp\left(-\frac{1}{4kD}h(n,d_{\gamma}e_{\gamma})\log(1+ Z^{h(e_{\gamma},-})\right)\check{\tau}(\check{z},n).$$
    Using (3) in Proposition \ref{prop:rho properties}, we have
    $$\rho(n)P(X_{\gamma,k})=P(q^{-h(n,d_{\gamma}e_{\gamma})}X_{\gamma,k})\rho(n).$$
    Combining everything, the result follows.
\end{proof}


As in Section \ref{sec:B_cc}, we need to show that the gauges correspond to different branches of $\log(1+Z^{h(e_{\gamma},-)})$ induce the same map on the overlap. Let $V'\subset TN_{\bb{R}}$ be another branch of $\log(1+Z^{h(e_{\gamma},-)})$, then
$$V\cap V'=\bigsqcup_{\lambda\in\bb{Z}}V_{\lambda}$$
and on $V_{\lambda}$, the two branches differ by $2\pi\sqrt{-1}\inner{m_{\lambda},e_{\gamma}}$, for $\inner{m_{\lambda},e_{\gamma}}\in\bb{Z}$. Let $\check{g}_{\gamma}'^{(k)}$ be the new gauge defined on $V'$. 

\begin{proposition}\label{prop:change branch}
    Suppose that, on $V_\lambda$,
    $$\mu_{\gamma}'(\check{z})=\mu_{\gamma}(\check{z})-\frac{\sqrt{-1}}{k}n_{\lambda}d_{\gamma}e_{\gamma},$$
    for some $n_{\lambda}\in\bb{Z}$. Then for $\check z\in V_\lambda$,
    $$\check{g}_{\gamma}'^{(k)}(\check{z})=\mu_{\gamma}^*\check{\tau}_{\mu_{\gamma}({\bf{s}})}(\check{z},-n_{\lambda}d_{\gamma}e_{\gamma})\check{g}_{\gamma}^{(k)}(\check{z}).$$
\end{proposition}

To prove Proposition \ref{prop:change branch}, we need to determine the monodromy of $\log(\Id+q^{d_{\gamma}(j+\frac{1}{2})}X_{\gamma,k})$ induced from that of $\log(1+Z^{h(e_{\gamma},-)})$.

\begin{lemma}\label{lem:monodromy of log(1+X)}
    For $r=0,1,\dots,2kd_{\gamma}^{\vee}-1$, let
    $$M_r:=\frac{1}{2kd_{\gamma}^{\vee}}\sum_{l=0}^{2kd_{\gamma}^{\vee}-1}q^{-ld_{\gamma}r}\rho(ld_{\gamma}e_{\gamma}).$$
    Under the same assumption in Proposition \ref{prop:change branch}, the matrix-valued monodromy of $\log(\Id+q^{d_{\gamma}(j+\frac{1}{2})}X_{\gamma,k})$ is given by
    $$2\pi\sqrt{-1}n_{\lambda}M_{kd_{\gamma}^{\vee}-j-1}.$$
    Moreover, they satisfy
    \begin{enumerate}
        \item $\rho(d_{\gamma}e_{\gamma})M_r=q^{rd_{\gamma}}M_r$.
        \item $M_rM_{r'}=\delta_{rr'}M_r$.
        \item $\sum_{r=0}^{2kd_{\gamma}^{\vee}-1}M_r=\Id$.
    \end{enumerate}
\end{lemma}
\begin{proof}
    By (1) in Proposition \ref{prop:rho properties}, $\rho(d_{\gamma}e_{\gamma})$ has eigenvalues $q^{d_{\gamma}r}$, for $r=0,1,\dots,2kd_{\gamma}^{\vee}-1$. By definition, $M_r$ is obtained by solving the eigenvalue problem. Hence $M_r$ is the projector onto the $q^{rd_{\gamma}}$-eigenspace of $\rho(d_{\gamma}e_{\gamma})$ and (2) follows. Since $q^{d_{\gamma}}$ is a $2kd_{\gamma}^{\vee}$-th root of unity, we have
    $$\sum_{r=0}^{2kd_{\gamma}^{\vee}-1}(q^{-d_{\gamma}l})^r=\begin{dcases}
        2kd_{\gamma}^{\vee} & \text{ if }l=0,\\
        \frac{1-(q^{-d_{\gamma}l})^{2kd_{\gamma}^{\vee}}}{1-q^{d_{\gamma}l}}=0 & \text{ if }l\neq 0.
    \end{dcases}$$
    This gives (3).

    To see the monodromy of $\log(\Id+q^{d_{\gamma}(j+\frac{1}{2})}X_{\gamma,k})$, by (1), we have
    $$\left(\Id+q^{d_{\gamma}(j+\frac{1}{2})}X_{\gamma,k}\right)M_r=(1+q^{d_{\gamma}(j+r+\frac{1}{2})}e^{\frac{\pi}{D}h(d_{\gamma}e_{\gamma},\check{z})})M_r.$$
    Thus
    $$\log(\Id+q^{d_{\gamma}(j+\frac{1}{2})}X_{\gamma,k})M_r=\log(1+q^{d_{\gamma}(j+r+\frac{1}{2})}e^{\frac{\pi}{D}h(d_{\gamma}e_{\gamma},\check{z})})M_r.$$
    For $\log(1+q^{d_{\gamma}(j+r+\frac{1}{2})}e^{\frac{\pi}{D}h(d_{\gamma}e_{\gamma},\check{z})})$ to receive non-trivial monodromy, we need to loop around
    \begin{equation}\label{eqn:lifted branch locus}
        q^{d_{\gamma}(j+r+\frac{1}{2})}e^{\frac{\pi}{D}h(d_{\gamma}e_{\gamma},\check{z})}=-1.
    \end{equation}
    However, we only want the monodromy induced from that of $\log(1+Z^{h(e_{\gamma},-)})$, which is non-trivial only when looping around $ Z^{h(e_{\gamma},-)}=-1$. To determine it, note that
    $$\left(e^{\frac{\pi}{D}h(d_{\gamma}e_{\gamma},\check{z})}\right)^{2kd_{\gamma}^{\vee}}=e^{2k\pi h(e_{\gamma},\check{z})}= Z^{h(e_{\gamma},-)}.$$
    Thus $\log(1+q^{d_{\gamma}(j+r+\frac{1}{2})}e^{\frac{\pi}{D}h(d_{\gamma}e_{\gamma},\check{z})})$ receives monodromy induced by that of $\log(1+Z^{h(e_{\gamma},-)})$ only when looping around
    $$e^{\frac{\pi}{D}h(d_{\gamma}e_{\gamma},\check{z})}=e^{\frac{\pi\sqrt{-1}}{2kd_{\gamma}^{\vee}}}=q^{\frac{d_{\gamma}}{2}},$$
    which by \eqref{eqn:lifted branch locus}, is equivalent to
    $$j+r+1=kd_{\gamma}^{\vee}\text{ mod }2kd_{\gamma}^{\vee},$$
    and the monodromy is exactly given by $2\pi\sqrt{-1}n_{\lambda}M_{kd_{\gamma}^{\vee}-j-1}$ if we go around $ Z^{h(e_{\gamma},-)}=-1$ $n_{\lambda}$ times.
\end{proof}

\begin{proof}[Proof of Proposition \ref{prop:change branch}]
The scalar part of $\check{g}_{\gamma}^{(k)}$ has monodromy given by
$$\exp\left(\frac{\sqrt{-1}}{8k\pi d_{\gamma}^{\vee}}\left(2\pi n_{\lambda}\sqrt{-1}\log( Z^{h(e_{\gamma},-)})+4n_{\lambda}\pi^2\right)\right)=\exp\left(-\frac{\pi}{2D}h(n_{\lambda}d_{\gamma}e_{\gamma},\check{z})\right)q^{\frac{d_{\gamma}n_{\lambda}}{2}}$$
and by Lemma \ref{lem:monodromy of log(1+X)}, the matrix part has monodromy
$$\exp\left(2\pi\sqrt{-1}n_{\lambda}\sum_{j=0}^{2kd_{\gamma}^{\vee}-1}\left(\frac{j-kd_{\gamma}^{\vee}+\frac{1}{2}}{2kd_{\gamma}^{\vee}}\right)M_{kd_{\gamma}^{\vee}-j-1}\right).$$
By the (2) in Lemma \ref{lem:monodromy of log(1+X)}, we have
$$\exp\left(2\pi\sqrt{-1}n_{\lambda}\sum_{j=0}^{2kd_{\gamma}^{\vee}-1}\left(\frac{j-kd_{\gamma}^{\vee}+\frac{1}{2}}{2kd_{\gamma}^{\vee}}\right)M_{kd_{\gamma}^{\vee}-j-1}\right)=\sum_{j=0}^{2kd_{\gamma}^{\vee}-1}\exp\left(2\pi\sqrt{-1}n_{\lambda}\frac{j-kd_{\gamma}^{\vee}+\frac{1}{2}}{2kd_{\gamma}^{\vee}}\right)M_{kd_{\gamma}^{\vee}-j-1}.$$
Note that
$$\exp\left(2\pi\sqrt{-1}n_{\lambda}\frac{j-kd_{\gamma}^{\vee}+\frac{1}{2}}{2kd_{\gamma}^{\vee}}\right)=q^{n_{\lambda}d_{\gamma}(j-kd_{\gamma}^{\vee}+\frac{1}{2})}.$$
Hence by (1) and (3) in Lemma \ref{lem:monodromy of log(1+X)}, we have
$$\sum_{j=0}^{2kd_{\gamma}^{\vee}-1}\exp\left(2\pi\sqrt{-1}n_{\lambda}\frac{j-kd_{\gamma}^{\vee}+\frac{1}{2}}{2kd_{\gamma}^{\vee}}\right)M_{kd_{\gamma}^{\vee}-j-1}=\sum_{j=0}^{2kd_{\gamma}^{\vee}-1}q^{-\frac{d_{\gamma}n_{\lambda}}{2}}\rho(-n_{\lambda}d_{\gamma}e_{\gamma})M_{kd_{\gamma}^{\vee}-j-1}=q^{-\frac{n_{\lambda}d_{\gamma}}{2}}\rho(-n_{\lambda}d_{\gamma}e_{\gamma}).$$
Combining with the scalar monodromy, the constant $q^{\pm\frac{d_{\gamma}n_{\lambda}}{2}}$ cancel each other and we obtain
$$\check{g}_{\gamma}'^{(k)}(\check{z})=\mu_{\gamma}^*\check{\tau}_{\mu_{\gamma}({\bf{s}})}(\check{z},-n_{\lambda}d_{\gamma}e_{\gamma})\check{g}_{\gamma}^{(k)}(\check{z})$$
as desired.
\end{proof}

Next, in parallel to Section \ref{sec:B_cc}, we need to prove that for any mutation path $P=(\gamma_1,\dots,\gamma_t)$, the maximal domain of definition of $\check{g}_P^{(k)}$ contains that of $\mu_P$. To do so we need to assume the following identity, which will be proved in Section \ref{sec:mirror theorem}
$$(Ad_{(\check{g}_{\gamma}^{(k)})^{-1}}\circ\mu_{\gamma}^*)\circ\Phi^{(k)}=\Phi^{(k)}\circ\widehat{\mu}_{\gamma}^*,$$
where $\Phi^{(k)}:\msc{D}^{(k)}\to H^0(TN_{\bb{R}}/N^{\circ},\End(\check{E}^{(k)}))$ is given by
$$\Phi^{(k)}:e^{\frac{\pi}{D}h(n,z)}\mapsto e^{\frac{\pi}{D}h(n,\check{z})}\rho(n),$$
for $n\in N^{\circ}$. See also Lemma \ref{lem:sections of End} for well-definedness of $\Phi^{(k)}$.

Proposition \ref{Proposition: Laurent phenomenon} shows for any mutation path $P$, the quantum mutation map $\widehat{\mu}_P^*$ extended to the maximum domain of the $\cu{A}$-mutation map $\mu_P$. Thus $Ad_{\check{g}_P^{(k)}}$ also extends to the maximum domain of $\mu_P$.

\begin{lemma}\label{lem:g=fH}
    Let $U\subset TN_{\bb{R}}$ be a small neighbourhood around a point on the divisor $D_{\gamma}$. There exists $H_P\in GL_R(\cu{O}_U)$ and $f_P\in H^0(U\backslash D_{\gamma},\cu{O}_U^{\times})$ such that
    $$\check{g}_P^{(k)}|_U=f_PH_P.$$
\end{lemma}
\begin{proof}
    Since the bundle $\check{E}^{(k)}$ is trivial on the universal cover $TN_{\bb{R}}$, we fix a holomorphic frame $\{e_i\}$ for $\check{E}^{(k)}$. Let $E_{ij}$ be the unit matrix with respect to the chosen holomorphic frame and define
    $$F_{ij}:=Ad_{\check{g}_P^{(k)}}(E_{ij}).$$
    These matrices are all defined on $U$ because $Ad_{\check{g}_P^{(k)}}$ does. Since $E_{ij}$'s are unit matrices, $\{F_{ij}\}$ satisfies
    $$F_{ij}F_{kl}=\delta_{jk}F_{il}\quad\text{ and }\quad \sum_{i=1}^RF_{ii}=\Id.$$
    In particular, $F_{ii}$ is a rank 1 projector. Let $x_1\in \im(F_{11})$ be a nowhere vanishing section and define
    $$v_k:=F_{k1}x_1.$$
    Then
    $$F_{ij}v_k=F_{ij}F_{k1}x_1=\delta_{jk}F_{i1}=\delta_{jk}v_i.$$
    We claim that $\{v_k\}$ are linearly independent. Indeed if
    $$\sum_{k=1}^Ra_kv_k=0,$$
    we apply $F_{ii}$ to get
    $$0=\sum_{k=1}^Ra_kF_{ii}v_k=\sum_{k=1}^Ra_k\delta_{ik}v_i=a_iv_i.$$
    Thus $a_i=0$, as desired. Define
    $$H_P:=(x_1\,\dots\,v_R)\in GL_R(\cu{O}_U),$$
    where we view each section $v_i$ as a column vector in $H_P$. By definition, we have $H_Pe_i=v_i$. Hence
    $$F_{ij}H_Pe_k=F_{ij}v_k=\delta_{jk}v_i=H_PE_{ij}e_k,$$
    for all $i,j,k$. Thus $F_{ij}=H_PE_{ij}H_P^{-1}$ and so
    $$Ad_{\check{g}_P^{(k)}}(E_{ij})=Ad_{H_P}(E_{ij}).$$
    Since $E_{ij}$ are basis for the space of $R\times R$ matrices, we have $Ad_{\check{g}_P^{(k)}}=Ad_{H_P}$. Equivalently, $Ad_{\check{g}_P^{(k)}H_P^{-1}}=\Id$, meaning that $\check{g}_P^{(k)}H_P^{-1}$ commutes with all matrix. Hence $\check{g}_P^{(k)}H_P^{-1}$ is a scalar, that is
    $$\check{g}_P^{(k)}|_{U\backslash D_{\gamma}}=f_PH_P,$$
    for some scalar holomorphic function $f_P$, invertible away from $D_{\gamma}$.
\end{proof}

Lemma \ref{lem:g=fH} shows that the extendability of $\check{g}_P^{(k)}$ is completely determined by the scalar function $f_P$. Now taking the determinant of $\check{g}_P^{(k)}$, we have
$$\det(\check{g}_P^{(k)})=\exp\left(-\frac{R\sqrt{-1}}{4k\pi d_{\gamma}^{\vee}}\til{L}(Z^{h(e_{\gamma},-)})\right)\det(P_{\gamma}(X_{\gamma,k})).$$

\begin{lemma}\label{lem:det(P)=constant}
    $\det(P_{\gamma}(X_{\gamma,k}))=1$.
\end{lemma}
\begin{proof}
    We prove the lemma by showing $d\log(\det(P_{\gamma}(X_{\gamma,k})))=0$. We compute that
\begin{align*}
    d\log(\det(P_{\gamma}(X_{\gamma,k})))=&\,tr(d\log(P_{\gamma}(X_{\gamma,k})))\\
    =&\,\sum_{j=0}^{2kd_{\gamma}^{\vee}-1}\left(\frac{j-kd_{\gamma}^{\vee}+\frac{1}{2}}{2kd_{\gamma}^{\vee}}\right)tr\left(\left(\Id+q^{d_{\gamma}(j+\frac{1}{2})}X_{\gamma,k}\right)^{-1}X_{\gamma,k}\right)h(d_{\gamma}e_{\gamma},d\check{z})\\
    =&\,\sum_{j=0}^{2kd_{\gamma}^{\vee}-1}\left(\frac{j-kd_{\gamma}^{\vee}+\frac{1}{2}}{2kd_{\gamma}^{\vee}}\right)tr\left(\Id-\left(\Id+q^{d_{\gamma}(j+\frac{1}{2})}X_{\gamma,k}\right)^{-1}\right)h(d_{\gamma}e_{\gamma},d\check{z})\\
    =&\,-\sum_{j=0}^{2kd_{\gamma}^{\vee}-1}\left(\frac{j-kd_{\gamma}^{\vee}+\frac{1}{2}}{2kd_{\gamma}^{\vee}}\right)tr\left(\left(\Id+q^{d_{\gamma}(j+\frac{1}{2})}X_{\gamma,k}\right)^{-1}\right)h(d_{\gamma}e_{\gamma},d\check{z}),
\end{align*}
where we have used
\begin{equation}\label{eqn:sum exponent =0}
    \sum_{j=0}^{2kd_{\gamma}^{\vee}-1}\frac{j-kd_{\gamma}^{\vee}+\frac{1}{2}}{2kd_{\gamma}^{\vee}}=0.
\end{equation}
in the last equality to eliminate one of the identity matrix. Now, note that $tr(\rho(n))=0$ as long as $n\notin 2kDh^{-1}(M^{\circ})$. Indeed, write $n=(n_1,n_2)\in N_1\oplus N_2$. When $S^{n_1}\neq\Id_R$, $tr(\rho(n))=0$ because it consists of a shift matrix. When $n_1=0$, $tr(\rho(n))=tr(C^{n_2})=0$ too because
$$\sum_{r=0}^{2kh_i-1}q_i^{rn_2^{(i)}}=\frac{(q_i^{n_2^{(i)}})^{2kh_i}-1}{q_i^{n_2^{(i)}}-1}=0.$$
Thus $tr(X_{\gamma,k})=0$. Expand $\left(\Id+q^{d_{\gamma}(j+\frac{1}{2})}X_{\gamma,k}\right)^{-1}$ as a geometric series and use \eqref{eqn:sum exponent =0} again, we obtain $d\log(\det(P_{\gamma}(X_{\gamma,k})))=0$. By letting $e^{\frac{\pi}{D}h(e_{\gamma},x)}\to 0$, we have $P_{\gamma}(X_{\gamma,k})\to\Id$. Hence $\det(P_{\gamma}(X_{\gamma,k}))=1$.
\end{proof}

Now, we can prove the following

\begin{proposition}\label{prop:extend check g_P}
    Let $P$ be a mutation path. The maximal domain of definition $\check{g}_P^{(k)}$ contains that of $\mu_P$.
\end{proposition}
\begin{proof}
The proof is almost parallel to Proposition \ref{prop:extend g_P}. First of all, by Lemma \ref{lem:det(P)=constant} we have
$$\mu_{\gamma}^*h(\check{z},d\check{z})-h(\check{z},d\check{z})=\frac{D\sqrt{-1}}{Rk\pi}d\log(\det(\check{g}_{\gamma}^{(k)})).$$
Iterating, we have
$$\mu_P^*h(\check{z},d\check{z})-h(\check{z},d\check{z})=\frac{D\sqrt{-1}}{Rk\pi}d
\log(\det(\check{g}_P^{(k)})),$$
Thus, as in Proposition \ref{prop:extend g_P}, if $\mu_P$ can be extended to a divisor $D_{\gamma}\subset TN_{\bb{R}}$, so does $\det(\check{g}_P^{(k)})$. Since $\det(\check{g}_P^{(k)})=f_P^R\det(H_P)$ and $\det(H_P)\neq 0$, we deduce that $f_P^R$, and hence $f_P$ can be extended to $D_{\gamma}$. Because $H_P$ is already defined on $D_{\gamma}$, therefore, we conclude that $\check{g}_P^{(k)}=f_PH_P$ can be extended to $D_{\gamma}$.    
\end{proof}

We have finally succeeded in constructing a holomorphic vector bundle $\check{E}_{\Gamma}^{(k)}\to\cu{A}_{\Gamma}$. This gives a B-brane on $\cu{A}_{\Gamma}$ and we denote it by $\check{\cu{B}}_{cc}^{(k)}$. Put
$$\Hom_B(\check{\cu{B}}_{cc}^{(k)},\check{\cu{B}}_{cc}^{(k)}):=(H^{\bullet}(\cu{A}_{\Gamma},\End(\check{E}_{\Gamma}^{(k)})),\circ).$$
Here, $H^{\bullet}$ means the sheaf cohomology. Note that $\{\cu{A}_{{\bf{s}}_w}\}_{w\in V(\mf{T})}$ is a Stein cover of $\cu{A}_\Gamma$. Since any finite overlapping of open sets in $\{\cu{A}_{{\bf{s}}_w}\}_{w\in V(\mf{T})}$ is the complement of a principal divisor in $(\bb{C}^{\times})^{2d}$, any finite overlaps of this Stein cover is again Stein. Therefore, $H^{\bullet}$ can also be taken to be the \v{C}ech cohomology with respect to the cover $\{\cu{A}_{{\bf{s}}_w}\}_{w\in V(\mf{T})}$.

\section{The first mirror theorem}\label{sec:mirror theorem}

In this section, we prove the following

\begin{theorem}\label{thm:mirror theorem}
    There is a graded algebra isomorphism
    $$\Phi^{(k)}:\Hom_A(\cu{B}_{cc}^{(k)},\cu{B}_{cc}^{(k)})\xrightarrow{\simeq}\Hom_B(\check{\cu{B}}_{cc}^{(k)},\check{\cu{B}}_{cc}^{(k)}),$$
    for any $k\in\bb{Z}_{>0}$.
\end{theorem}

We begin with the following

\begin{lemma}\label{lem:sections of End}
    Any element $\Phi\in H^0(TN_{\bb{R}}/N^{\circ},\End(\check{E}^{(k)}))$ admits an expansion
    $$\Phi(\check{z})=\sum_{n\in N^{\circ}/2kDh^{-1}(M^{\circ})}f_n(\check{z})e^{\frac{\pi}{D} h(n,\check{z})}\rho(n),$$
    for some unique $f_n\in H^0(TN_{\bb{R}}/N^{\circ},\cu{O}_{TN_{\bb{R}}/N^{\circ}})$.
\end{lemma}
\begin{proof}
    Note that $S^{n_1}C^{n_2}$, for $n=(n_1,n_2)\in N^{\circ}/2kDh^{-1}(M^{\circ})$ form a basis for the space of $R\times R$-matrices. Thus we can write $\Phi$ as
    $$\Phi(\check{z})=\sum_{n\in N^{\circ}/2kDh^{-1}(M^{\circ})}f_n(\check{z})e^{\frac{\pi}{D}h(n,\check{z})}\rho(n),$$
    for some unique $f_n\in H^0(TN_{\bb{R}},\cu{O}_{TN_{\bb{R}}})$. Being a section of $H^0(TN_{\bb{R}}/N^{\circ},\End(\check{E}^{(k)}))$ means
    $$\Phi\left(\check{z}+\frac{\sqrt{-1}}{k}n\right)\check{\tau}(\check{z},n)=\check{\tau}(\check{z},n)\Phi(\check{z}).$$
    Expanding both sides and using (2) in Propositio  \ref{prop:rho properties} to compare coefficients on both sides, we find that
    $$f_n\left(\check{z}+\frac{\sqrt{-1}}{k}n\right)=f_n(\check{z}),$$
    so they descend to holomorphic functions on $TN_{\bb{R}}/N^{\circ}$.
\end{proof}

\begin{proof}[Proof of the mirror theorem:]
    To $w_0,w_1,\dots,w_q\in V(\mf{T})$, let $P_i$ be a mutation path from $w_0$ to $w_i$ and
    $$\cu{A}_{w_0w_1\dots w_q}\subset\cu{A}_{{\bf{s}}_{w_0}}$$
    be the subset where all $\mu_{P_i}$'s are invertible, for $i=0,1,\dots,q$. We define
    $$\Phi_{w_0w_1\dots w_q}^{(k)}:\msc{D}_{w_0w_1\dots w_q}^{(k)}\to H^0(\cu{A}_{w_0w_1\dots w_q},\End(\check{E}^{(k)}))$$
    by
    $$\Phi_{w_0w_1\dots w_q}^{(k)}:e^{\frac{\pi}{D}h(n,z)}\mapsto e^{\frac{\pi}{D} h(n,\check{z})}\rho(n),$$
    for $n\in N^{\circ}/2kDh^{-1}(M^{\circ})$. By (2) in Proposition \ref{prop:rho properties}, this is an algebra homomorphism and by (1) there, the localized elements, up to cancellations, maps to $1+e^{2k\pi h(e_{\gamma},\check{z})}$, which are invertible on $\cu{A}_{w_0w_1\dots w_q}$. By Lemma \ref{lem:sections of End}, $\Phi_{w_0w_1\dots w_q}^{(k)}$ is bijective.

    Finally, we need to prove that $\Phi^{(k)}$ commutes with (quantum) mutations,  i.e.
    $$(Ad_{(\check{g}_{\gamma}^{(k)})^{-1}}\circ\mu_{\gamma}^*)\circ\Phi^{(k)}=\Phi^{(k)}\circ\widehat{\mu}_{\gamma}^*.$$
    We begin with the obvious
    $$\mu_{\gamma}^*\circ\Phi^{(k)}:e^{\frac{\pi}{D}h(n,z)}\mapsto e^{\frac{\pi}{D}h(n,\check{z})}(1+e^{2k\pi h(e_{\gamma},\check{z})})^{-\frac{h(n,d_{\gamma}e_{\gamma})}{2kD}}.$$
    For $Ad_{(\check{g}_{\gamma}^{(k)})^{-1}}$, we have $Ad_{(\check{g}_{\gamma}^{(k)})^{-1}}=Ad_{P_{\gamma}(X_{\gamma,k})^{-1}}$. By (3) in Proposition \ref{prop:rho properties}, we have
    $$\Phi^{(k)}(e^{\frac{\pi}{D}h(n,z)})X_{\gamma,k}=q^{-h(n,d_{\gamma}e_{\gamma})}X_{\gamma,k}\Phi^{(k)}(e^{\frac{\pi}{D}h(n,z)}).$$
    Thus
    $$\Phi^{(k)}(e^{\frac{\pi}{D}h(n,z)})P_{\gamma}(X_{\gamma,k})=P_{\gamma}(q^{-h(n,d_{\gamma}e_{\gamma})}X_{\gamma,k})\Phi^{(k)}(e^{\frac{\pi}{D}h(n,z)}).$$
    Therefore, we need to calculate $P_{\gamma}(X_{\gamma,k})^{-1}P_{\gamma}(q^{-h(n,d_{\gamma}e_{\gamma})}X_{\gamma,k})$. When $h(n,e_{\gamma})>0$, using the fact that
    $$\prod_{j=0}^{2kd_{\gamma}^{\vee}-1}(1+q^{d_{\gamma}(j+\frac{1}{2})}X_{\gamma,k})=(1+e^{2k\pi h(e_{\gamma},\check{z})})\Id_R,$$
    a somewhat tedious but straightforward calculation show that
    $$P_{\gamma}(X_{\gamma,k})^{-1}P_{\gamma}(q^{-h(n,d_{\gamma}e_{\gamma})}X_{\gamma,k})=(1+e^{2k\pi h(e_{\gamma},\check{z})})^{\frac{h(n,e_{\gamma})}{2k d_{\gamma}^{\vee}}}\prod_{j=1}^{h(n,e_{\gamma})}(1+q^{d_{\gamma}(j-\frac{1}{2})}X_{\gamma,k})^{-1}$$
    holds on where $| Z^{h(e_{\gamma},-)}|<1$. The same identity holds by analytic continuation. Similarly, for $h(n,e_{\gamma})<0$,
    $$P_{\gamma}(X_{\gamma,k})^{-1}P_{\gamma}(q^{-h(n,d_{\gamma}e_{\gamma})}X_{\gamma,k})=(1+e^{2k\pi h(e_{\gamma},\check{z})})^{\frac{h(n,e_{\gamma})}{2k d_{\gamma}^{\vee}}}\prod_{j=1}^{-h(n,e_{\gamma})}(1+q^{-d_{\gamma}(j-\frac{1}{2})}X_{\gamma,k}).$$
    As a whole we have
    $$(Ad_{P_{\gamma}(X_{\gamma,k})^{-1}}\circ\mu_{\gamma}^*)(\Phi^{(k)}(e^{\frac{\pi}{D}h(n,z)}))=\begin{dcases}
        e^{\frac{\pi}{D}h(n,\check{z})}\rho(n)\prod_{j=1}^{h(n,e_{\gamma})}(1+q^{d_{\gamma}(j-\frac{1}{2})}X_{\gamma,k})^{-1} & \text{ if }h(n,e_{\gamma})>0.\\
        e^{\frac{\pi}{D}h(n,\check{z})}\rho(n)\prod_{j=1}^{-h(n,e_{\gamma})}(1+q^{-d_{\gamma}(j-\frac{1}{2})}X_{\gamma,k}) & \text{ if }h(n,e_{\gamma})<0,\\
        e^{\frac{\pi}{D}h(n,\check{z})}\rho(n) & \text{ if }h(n,e_{\gamma})=0.
    \end{dcases}$$
    The right hand side is exactly $(\Phi^{(k)}\circ\widehat{\mu}_{\gamma}^*)(e^{\frac{\pi}{D}h(n,z)})$.
    
    It follows immediately that $\Phi^{(k)}=(\Phi_{w_0w_1\dots w_q}^{(k)})$ induces a graded algebra isomorphism
    $$\Phi^{(k)}:H^{\bullet}(\cu{X}_{\Gamma^{\vee}}^{\nc},\msc{D}_{\Gamma^{\vee}}^{(k)})\xrightarrow{\simeq} H^{\bullet}(\cu{A}_{\Gamma},\End(\check{E}^{(k)})).$$
    This completes the proof of the mirror theorem.
\end{proof}

\begin{remark}
    Indeed, we have proved a stronger statement that $\Phi^{(k)}=(\Phi_{w_0w_1\dots w_q}^{(k)})$ is a cochain isomorphism.  
\end{remark}

\section{The second mirror theorem}\label{sec:sec mirror thm}

Let $L_0:=\cu{X}_{\Gamma^{\vee}}(\bb{R}_{>0})$ be the positive real locus. It is Lagrangian with respect to $\omega_{\Gamma^{\vee}}$
and symplectic with respect to $\operatorname{Re}\Omega$. Our goal in this section is to define $\Hom_A^0(L_0,\cu{B}_{cc}^{(k)})$ and prove our second mirror theorem. Gukov--Witten brane quantization proposal \cite{GukWit2009} relates this morphism space to geometric quantization of $(L_0,k\operatorname{Re}\Omega|_{L_0})$ with the prequantum line bundle $(L^{\otimes k}|_{L_0},\nabla^{\otimes k}|_{L_0})$ and a suitable polarization. 
Together with Fock--Goncharov's perspective on
quantum spaces and their representations
\cite[Section 5]{FocGon2009c}, this suggests a heuristic interpretation of $\Hom_A^0(L_0,\cu{B}_{cc}^{(k)})$ as the space of global sections of a sheaf of
$\mathscr{D}_{\Gamma^\vee}^{(k)}$-modules over
$\cu{X}_{\Gamma^\vee}^{\nc}$, whose local sections
are described by the local quantization spaces.
Guided by this interpretation, we construct a
quantization space on each dual seed chart, together with transition operators, and
define $\Hom_A^0(L_0,\cu{B}_{cc}^{(k)})$ as the
space of families of local states compatible
under the transition operators.

\subsection{Constructions on a seed chart}
We first work on a seed chart $\cu{X}_{{\bf{s}}^{\vee}}$, where $L_{0,{\bf{s}}^{\vee}}:=L_0\cap\cu{X}_{{\bf{s}}^{\vee}}$ is the zero section of the Lagrangian torus fibration
$T^*N_{\bb{R}}/M^{\circ}\to N_{\bb{R}}$. The identification $L_{0,{\bf{s}}^{\vee}}\cong N_{\bb{R}}$ gives
\begin{equation}
    \label{Equation: symplectic on positive locus}
    \operatorname{Re}\Omega
    \big|_{L_{0,\mathbf{s}^\vee}}
    =\tfrac{1}{4D}h(dx,dx),
\end{equation}
making $N_{\mathbb R}$ a symplectic vector space. With respect to this symplectic form, the splitting $N^\circ=N_1\oplus N_2$ determines a real polarization whose leaves are the fibres of the projection
\[
    L_{0,{\bf{s}}^{\vee}}\to N_{1,\bb{R}},
    \quad (x_1,x_2)\mapsto x_1.
\]
The map $\psi\mapsto
    \bigl((x_1,x_2)\mapsto
    e^{\frac{k\pi\sqrt{-1}}{2D}h(x_1,x_2)}\psi(x_1)\bigr)$ identifies $\mathcal{C}^\infty(N_{1,\bb{R}},\bb{C})$ with the space of smooth real-polarized sections of
$L_{\mathbf{s}^{\vee}}^{\otimes k}|_{L_{0,\mathbf{s}^{\vee}}}$.
We use this identification implicitly and work directly with functions on $N_{1,\bb{R}}$.

Under this identification, Schr\"odinger quantization gives the Hilbert space $L^2(N_{1,\bb{R}})$. As Gukov and Witten explain in \cite[Section 2.4]{GukWit2009}, an inner product on an A-model morphism space requires additional data. In the absence of such data, we have no reason to require a Hilbert space structure on the space of wavefunctions that realizes
\[
    \Hom_A^0\bigl(L_{0,\mathbf{s}^{\vee}},
    \cu{B}_{cc}^{(k)}|_{\cu{X}_{\mathbf{s}^{\vee}}}\bigr).
\]
What the $A$-model does supply is a natural left action on this
morphism space by $\Hom_A^0\bigl(
    \cu{B}_{cc}^{(k)}|_{\cu{X}_{{\bf{s}}^{\vee}}},
    \cu{B}_{cc}^{(k)}|_{\cu{X}_{{\bf{s}}^{\vee}}}
\bigr)$, acting by postcomposition. In our setting, this degree-zero endomorphism algebra is realized by the analytic quantum torus $\msc{D}_{\mathbf{s}^{\vee}}^{(k)}$. We therefore seek a space of wavefunctions on which the monomial operators act and their action extends to the convergent Laurent series in this algebra.

The motivation for using analytic wavefunctions is already visible in the one-dimensional model. The position and momentum operators
\[
q\mapsto q\cdot,
\qquad
p\mapsto \tfrac{\sqrt{-1}}{k}\tfrac{\partial}{\partial q}
\]
suggest representing the corresponding exponential observables by multiplication and imaginary translation. This naturally leads us to consider entire functions on $N_{1,\mathbb C}:=N_1\otimes_{\mathbb Z}\mathbb C$. With respect to the Lagrangian splitting $N^\circ=N_1\oplus N_2$, we write the complex coordinates $z$ on $N_{\bb{C}}$ introduced in
Subsection \ref{Subsection: symplectic and complex structures} as
$z=(z_1,z_2)$. On a dual seed chart, we associate to each character $Z^n = e^{\frac{\pi}{D}h(n,z)}$, where $n = n_1 + n_2 \in N^\circ$, the operator $\cu{X}_{n, k}: \cu{O}(N_{1, \bb{C}}) \to \cu{O}(N_{1, \bb{C}})$ defined by
\begin{equation}
    \label{Equation: monomial operator}
    (\cu{X}_{n,k}\psi)(z_1) :=\, \exp\left(\frac{\pi}{D} h\left(n_2, z_1 + \frac{\sqrt{-1}}{2k} n_1 \right)\right) \psi\left(z_1+\frac{\sqrt{-1}}{k}n_1\right).
\end{equation}
With $q=e^{\frac{\pi\sqrt{-1}}{kD}}$, a direct computation gives
$$\cu{X}_{n, k} \circ \cu{X}_{n', k}=q^{-\frac{1}{2}h(n,n')} \cu{X}_{n+n', k}.$$
Thus the assignment $Z^n\mapsto\cu{X}_{n,k}$ defines a representation of the algebraic quantum torus
$(\mathbb{C}[N^\circ],\star_{k^{-1}})$ on $\cu{O}(N_{1,\bb{C}})$. Extending this representation to $\msc{D}_{\mathbf{s}^{\vee}}^{(k)}$ requires control of infinite Laurent series. For each element  $\sum_{n\in N^\circ}a_n Z^n$ of $\msc{D}_{\mathbf{s}^{\vee}}^{(k)}$ and each wavefunction $\psi$ in the chosen space, the series $\sum_{n\in N^\circ}a_n\,\cu{X}_{n,k}\psi$ must converge to a wavefunction in the same space. An entire function can grow arbitrarily rapidly along the imaginary translates
$z_1+\frac{\sqrt{-1}}{k}n_1$ that occur in this sum. We therefore
impose a decay condition in the imaginary directions, uniformly for the real part of $z_1$ in compact sets. 

Let $\cu{S}_{\sqrt{-1}\bb{R}}(N_{1,\bb{C}})$ denote the space of all entire functions $\psi$ on $N_{1,\bb{C}}$ satisfying
\begin{equation}
    \label{Equation: exponential decay condition}
    \sup_{|\operatorname{Re} z_1|\le R}
    e^{\alpha|\operatorname{Im} z_1|}
    \bigl|\psi(z_1)\bigr|<\infty
    \qquad\text{for every }\alpha,R>0.
\end{equation}
By standard estimates (cf. \cite[Section 5.2]{ChaLeuLiSueYau2026}), this space satisfies the above convergence requirement, so the monomial action extends to a representation of $\msc{D}_{\mathbf{s}^{\vee}}^{(k)}$ on this space. We denote by $\sqrt{|dz_1|}$ the holomorphic extension of the half-density $\sqrt{|dx_1|}$ from $N_{1,\mathbb R}$ to $N_{1,\mathbb C}$. Here the absolute-value notation records its real half-density origin; it does
not denote a pointwise absolute value in the complex variables. We define
$\Hom_A^0\bigl(L_{0,{\bf{s}}^{\vee}},
\cu{B}_{cc}^{(k)}|_{\cu{X}_{{\bf{s}}^{\vee}}}\bigr)$
as the space
$$\cu{H}_{{\bf{s}}^{\vee}}^{(k)}=\cu{S}_{\sqrt{-1}\mathbb{R}}(N_{1, \mathbb{C}}) \cdot \sqrt{|dz_1|}.$$
We extend the $\msc{D}_{\mathbf{s}^{\vee}}^{(k)}$-action to
$\cu{H}_{\mathbf{s}^{\vee}}^{(k)}$ by letting it act on the
wavefunction factor alone, leaving $\sqrt{|dz_1|}$ fixed.

Under the local semi-flat SYZ mirror correspondence
in \eqref{Equation: local semi-flat SYZ mirror pair}, the zero section corresponds to the structure sheaf $\cu{O}_{\cu{A}_{\bf{s}}}$,
and the mirror of $\cu{B}_{cc}^{(k)}$ is represented on
$\cu{A}_{\bf{s}} \cong TN_{\bb{R}}/N^\circ$ by the holomorphic vector bundle $\check{E}^{(k)}$.
Mirror symmetry thus predicts an isomorphism
\[
    \Hom_A^0(L_{0,{\bf{s}}^{\vee}},\cu{B}_{cc}^{(k)} |_{\mathcal{X}_{\bf{s}^\vee}}) \simeq \Hom_B^0(\cu{O}_{\cu{A}_{{\bf{s}}}}, \check{\cu{B}}_{cc}^{(k)} |_{\mathcal{A}_{\bf{s}}}) = H^0( TN_{\bb{R}}/N^\circ, \check{E}^{(k)} ).
\]
We outline how a vector bundle version (cf. \cite[Proposition 4.6]{ChaLeuLiSueYau2026}) of the Weil--Brezin transform \cite{BaiMouNun2010} provides the above prediction, and then state and prove the precise correspondence in Proposition \ref{prop:section of E}.

For the outline, consider the compact fibre torus
\[
    T_0:=\{x=0\}\cong N_{\bb{R}}/N^\circ
    \subset TN_{\bb{R}}/N^\circ.
\]
It is maximally totally real, thus restriction induces an injective map $H^0(TN_{\bb{R}}/N^\circ,\check{E}^{(k)})
    \to
    \Gamma\bigl(T_0,\check{E}^{(k)}|_{T_0}\bigr)$. The splitting defining our real polarization also determines how we apply the Weil--Brezin transform. Expand a smooth section of
$\check{E}^{(k)}|_{T_0}$ in Fourier modes in the $N_2$-directions. The factor of automorphy identifies its coefficients with lattice translates of a single Schwartz function on $\sqrt{-1} N_{1,\bb{R}}$. This
gives an isomorphism
\[
    \mathcal{S}(\sqrt{-1} N_{1,\bb{R}})
    \xrightarrow{\;\sim\;}
    \Gamma\bigl(T_0,\check{E}^{(k)}|_{T_0}\bigr).
\]
A smooth section of $\check{E}^{(k)}|_{T_0}$ extends holomorphically over the whole seed chart precisely when its inverse transform extends to a function in $\cu{S}_{\sqrt{-1}\bb{R}}(N_{1,\bb{C}})$.

Recall that $K = N_1/2kDh^{-1}(M_2)$. The space $H^0(TN_{\bb{R}}/N^{\circ}, \check{E}^{(k)})$ is naturally identified with the space of $Map(K,\bb{C})$-valued holomorphic functions $s$ on $TN_{\bb{R}}$ satisfying the quasi-periodicity condition
    $$s\left(\check{z}+\frac{\sqrt{-1}}{k}n\right)=e^{\frac{\pi}{2D}h(n,\check{z})}\rho(n)s(\check{z}).$$
We use this identification throughout. Also recall that \((f_{\vec{j}})_{\vec{j}\in K}\) is the frame given in \eqref{Equation: standard frame}.

\begin{proposition}\label{prop:section of E}
The map
$$\Psi^{(k)}: \cu{S}_{\sqrt{-1}\bb{R}}(N_{1, \bb{C}}) \cdot \sqrt{|dz_1|} \to H^0(TN_{\bb{R}}/N^{\circ}, \check{E}^{(k)}), \quad \psi \sqrt{|dz_1|}\mapsto s_{\psi},$$
given by
\begin{equation}
    \label{Equation: Weil-Brezin transform}
    s_{\psi}(\check{z}):=e^{\frac{k\pi\sqrt{-1}}{2D}h(\check{z}_1,\check{z}_2)}\sum_{n_1\in N_1}\psi\left(\check{z}_1+\frac{\sqrt{-1}}{k}n_1\right)e^{-\frac{\pi}{D}h(n_1,\check{z}_2)}f_{[n_1]},
\end{equation}
defines a linear isomorphism. Here $[n_1]\in K$ denotes the equivalence class of $n_1$ and $\check{z}_1$ is identified with $z_1$.
\end{proposition}
\begin{proof}
    By the exponential decay condition \eqref{Equation: exponential decay condition}, the series in \eqref{Equation: Weil-Brezin transform} and all its termwise derivatives converges absolutely and uniformly on compact subsets of $TN_{\bb{R}}$. Its sum is therefore a $Map(K,\bb{C})$-valued holomorphic function on $TN_{\bb{R}}$. To check that it descends to a section, write a holomorphic function $s$ in the form
\[
    s(\check{z})
    =e^{\frac{k\pi\sqrt{-1}}{2D}h(\check{z}_1,\check{z}_2)}
    \sum_{[\vec{j}]\in K}\til{s}_{[\vec{j}]}(\check{z})f_{[\vec{j}]}.
\]
By \eqref{Equation: component formula of rho}, the quasi-periodicity
condition for $s$ is equivalent to the identities
\begin{equation}\label{eqn:modified section}
\begin{aligned}
    \til{s}_{[\vec{j}]}\!\left(\check{z}+\frac{\sqrt{-1}}{k}n_1\right)
    &=
    e^{\frac{\pi}{D}h(n_1,\check{z}_2)}
    \til{s}_{[\vec{j}+n_1]}(\check{z}),\\
    \til{s}_{[\vec{j}]}\!\left(\check{z}+\frac{\sqrt{-1}}{k}n_2\right)
    &=
    e^{-\frac{\pi\sqrt{-1}}{kD}h(\vec{j},n_2)}
    \til{s}_{[\vec{j}]}(\check{z}),
\end{aligned}
\end{equation}
for all $\vec{j},n_1\in N_1$ and $n_2\in N_2$.
For $s=s_\psi$, the component $\til{s}_{[\vec{j}]}$ is the sum in
\eqref{Equation: Weil-Brezin transform} over indices
$l \in [\vec{j}]$, after removing the common
prefactor. Reindexing by $l'=l+n_1$ gives the first identity.
The second follows from $h(l-\vec{j},n_2)\in 2kD\bb{Z}$. Thus $s_\psi$ descends to a holomorphic section, and the assignment
$\psi\sqrt{|dz_1|}\mapsto s_\psi$ is linear.

Conversely, let $s\in H^0(TN_{\bb{R}}/N^\circ,\check{E}^{(k)})$,
and write its lift as above. For each $\vec{j}\in N_1$, set
    $$\til{s}_{\vec{j}}(\check{z}):=e^{\frac{\pi}{D}h(\vec{j},\check{z}_2)}\til{s}_{[\vec{j}]}(\check{z}).$$
    By the second identity in \eqref{eqn:modified section},
$\til{s}_{\vec{j}}$ is periodic in $\check{z}_2$ with period lattice $\frac{\sqrt{-1}}{k}N_2$. Its Fourier expansion is thus
\[
    \til{s}_{\vec{j}}(\check{z})
    =
    \sum_{m\in h^{-1}(M_2)}
    \psi_{\vec{j},m}(\check{z}_1)e^{2\pi k h(m,\check{z}_2)},
\]
where the coefficients depend holomorphically on $\check{z}_1$.

    Since $[\vec{j}-2kDm]=[\vec{j}]$, we have $\til{s}_{\vec{j} - 2kDm}(\check{z})=e^{-\frac{\pi}{D}h(2kDm,\check{z}_2)}\til{s}_{\vec{j}}(\check{z})$. Moreover, the first identity in \eqref{eqn:modified section} gives $\til{s}_{\vec{j}}\left(\check{z}+\frac{\sqrt{-1}}{k}n_1\right) = \til{s}_{\vec{j}+n_1}(\check{z})$. Taking the constant Fourier coefficient in each identity yields
\[
    \psi_{\vec{j},m}=\psi_{\vec{j}-2kDm,0},
    \qquad
    \psi_{\vec{j}+n_1,0}(\check{z}_1)
    =\psi_{\vec{j},0}\!\left(\check{z}_1+\frac{\sqrt{-1}}{k}n_1\right).
\]
    Thus, with $\psi:=\psi_{0,0}$, we obtain
    $$\psi_{\vec{j},m}(\check{z}_1)
    =\psi\left(\check{z}_1+\frac{\sqrt{-1}}{k}(\vec{j}-2kDm)\right).$$
    The standard Fourier coefficient estimates for holomorphic periodic functions, uniform for $\check{z}_1$ in compact sets, give \eqref{Equation: exponential decay condition} for $\psi$ via this identity and the finiteness of $K$. Hence $\psi\in\cu{S}_{\sqrt{-1}\bb{R}}(N_{1,\bb{C}})$. Substituting these coefficients into the expansion of $\til{s}_{\vec{j}}$ and reindexing by $n_1=\vec{j}-2kDm$ recovers \eqref{Equation: Weil-Brezin transform}. Indeed, as $\vec{j}$ runs over a set of representatives of $K$ and $m$ runs over $h^{-1}(M_2)$, $n_1$ runs over $N_1$ exactly once. Thus $s=s_\psi$. The function $\psi$ is uniquely recovered from $s$ as the constant Fourier coefficient of $\til{s}_0$, which proves the claim.
\end{proof}

For each seed $\mathbf{s}$, the above construction yields an isomorphism
\[
    \Psi_{\mathbf{s}}^{(k)}: \cu{H}_{\mathbf{s}^{\vee}}^{(k)}
    \to H^0(\cu{A}_{\mathbf{s}},\check{E}^{(k)}).
\]
Recall that the mirror isomorphism $\Phi^{(k)}$ between the endomorphism algebras sends each monomial $Z^n$, $n\in N^\circ$, to the holomorphic section $X_n:=e^{\frac{\pi}{D}h(n,\check{z})}\rho(n)$ of $\operatorname{End} (\check{E}^{(k)})$ over the seed chart. The following lemma shows that, under this identification,
$\Psi_{\mathbf{s}}^{(k)}$ intertwines the two representations.

Write $\cu{X}_{n, k}(\psi \sqrt{|dz_1|}) = (\cu{X}_{n, k}\psi) \sqrt{|dz_1|}$ for $\psi \in \cu{S}_{\sqrt{-1}\bb{R}}(N_{1, \bb{C}})$.

\begin{lemma}\label{lem:induced X on A-side}
    For any $n\in N^{\circ}$, we have $\cu{X}_{n,k} =(\Psi_{{\bf{s}}}^{(k)})^{-1}\circ X_n\circ\Psi_{{\bf{s}}}^{(k)}$. 
\end{lemma}
\begin{proof}
    Using \eqref{Equation: component formula of rho} and that $q = e^{\frac{\pi\sqrt{-1}}{kD}}$, we obtain
    \begin{align*}
        X_nf_{[n_1']} =& \exp \left( \tfrac{\pi}{D}h(n,\check{z}) + \tfrac{\pi\sqrt{-1}}{kD} h\left(n_2, n_1'-\tfrac{1}{2}n_1\right) \right) f_{[n_1'-n_1]}\\
        = & \exp \left( \tfrac{\pi}{D}h(n_1,\check{z}_2) +\tfrac{\pi}{D} h\left(n_2, \check{z}_1 + \tfrac{\sqrt{-1}}{k} \left(n_1'-\tfrac{1}{2}n_1\right)\right) \right) f_{[n_1'-n_1]}.
    \end{align*}
    Replacing the index $n'_1$ by $n'_1+n_1$ in the summation yields
    \begin{align*}
        X_ns_{\psi}(\check{z})=&\,e^{\frac{k\pi\sqrt{-1}}{2D}h(\check{z}_1,\check{z}_2)}\sum_{n_1'\in N_1}\psi\left(\check{z}_1+\frac{\sqrt{-1}}{k}(n_1'+n_1)\right) e^{\frac{\pi}{D} h\left(n_2, \check{z}_1 + \frac{\sqrt{-1}}{k} \left(n_1'+\frac{1}{2}n_1\right)\right)} e^{-\frac{\pi}{D}h(n_1',\check{z}_2)} f_{[n_1']}
    \end{align*}
    for each $\psi \in \cu{S}_{\sqrt{-1}\bb{R}}(N_{1, \bb{C}})$, giving us the desired identity.
\end{proof}

\subsection{Global constructions and the second mirror theorem}

Cluster mutation restricts to a symplectomorphism
between the positive loci of adjacent seed charts,
equipped with the symplectic forms in \eqref{Equation: symplectic on positive locus}. Identifying both loci with $N_{\mathbb R}$, we write this restriction as
\begin{equation}
    \label{Equation: cluster symplectomorphism}
    \mu_\gamma:
    x\mapsto x'
    =x-\frac{D}{\pi}
    \log\left(1+e^{\frac{\pi}{D}h(d_\gamma e_\gamma,x)}\right)
    e_\gamma,
\end{equation}
Here $e^{\frac{\pi}{D}h(d_\gamma e_\gamma,x)}>0$, 
so the real logarithm is well defined for every
$x\in N_{\mathbb R}$.

Heuristically, the quantization spaces $\{ \cu{H}_{{\bf{s}}_w^{\vee}}^{(k)} \}_{w \in V(\frak{T})}$ should describe local sections of a sheaf of $\msc{D}_{\Gamma^\vee}^{(k)}$-modules on $\cu{X}_{\Gamma^\vee}^{\nc}$, whose cohomology would define $\Hom_A(L_0,\cu{B}_{cc}^{(k)})$. Here we restrict attention to degree zero and construct $\Hom_A^0(L_0,\cu{B}_{cc}^{(k)})$ directly as a space of compatible quantum states, without developing the full sheaf-theoretic framework.

To compare these states, we construct transition
operators $\widehat{g}_\gamma^{(k)}$ for adjacent
vertices of the mutation tree, intertwining the quantum-torus actions with quantum mutations. Once these transitions are defined, comparisons between arbitrary vertices are obtained by composition along the unique mutation path, on the corresponding common domains. We then define
\[
\Hom_A^0(L_0,\cu{B}_{cc}^{(k)}) := \left\{
        (\phi_w)_{w\in V(\mf{T})}
        \in
        \prod_{w\in V(\mf{T})}
        \cu{H}_{\mathbf{s}_w^\vee}^{(k)}
        \;\middle|\;
        \phi_{w'}
        =\widehat{g}_\gamma^{(k)}\cdot\phi_w
        \text{ whenever }
        \mathbf{s}_{w'}=\mu_\gamma(\mathbf{s}_w)
    \right\}.
\]
Each transition identity is understood on the
mutation overlap, with base points identified by
the classical mutation. The intertwining property
makes this space a module over $\Hom_A^0(\cu{B}_{cc}^{(k)},\cu{B}_{cc}^{(k)})$.

The guiding expectation is that
$\widehat{g}_\gamma^{(k)}$ quantizes the
symplectomorphism \eqref{Equation: cluster symplectomorphism}
of the positive loci; we examine this interpretation
through semi-classical analysis in the next section.
In this subsection, we specify the transitions using
the local mirror transforms $\Psi_{\mathbf{s}}^{(k)}: \cu{H}_{\mathbf{s}^{\vee}}^{(k)} \to H^0(\cu{A}_{\mathbf{s}},\check{E}^{(k)})$ and the B-side gauge transformations $\check{g}_\gamma^{(k)}$. Requiring compatibility with these mirror transforms leads to our definition of the operators $\widehat{g}_{\gamma}^{(k)}$ in \eqref{Equation: transition of quantum states}, expressed through Faddeev's quantum dilogarithm $\Phi_b^F$ with $b=(2kd_\gamma^\vee)^{-1/2}$.

We start with introducing the operator
$$\log(X_{n,k}):=\frac{\sqrt{-1}}{k}\partial_n+\frac{\pi}{2D}h(n,\check{z})$$
acting on local sections of $\check{E}^{(k)}$ for each $n \in N^\circ$. Write $\log(X_{\gamma,k}) = \log(X_{d_{\gamma}e_{\gamma},k})$. Observe that
$$\exp(\log(X_{\gamma,k}))=X_{\gamma,k},\quad\quad \exp(2kd_{\gamma}^{\vee}\log(X_{\gamma,k}))=Z^{h(e_{\gamma},-)}\Id.$$
The expression for $\check{g}_{\gamma}^{(k)}$ can thus be interpreted locally through functional calculus of $\log(X_{\gamma,k})$.


\begin{remark}
    The above identities 
    do not identify $2kd_{\gamma}^{\vee}\log(X_{\gamma,k})$
    with $\log(Z^{h(e_{\gamma},-)})\Id$.
\end{remark}

We construct the A-side counterpart of $\log(X_{n,k})$. The formula \eqref{Equation: monomial operator} for $\cu{X}_{n,k}$ extends to every $n\in N_{\bb{C}}$ and preserves $\cu{S}_{\sqrt{-1}\bb{R}}(N_{1,\bb{C}})$. Fix $n \in N^\circ$. For $t\in\bb{C}$, the operators $\cu{X}_{tn,k}$ form a holomorphic one-parameter group on $\cu{S}_{\sqrt{-1}\bb{R}}(N_{1,\bb{C}})$, whose infinitesimal generator we denote by $\log(\cu{X}_{n,k})$. Explicitly,
\begin{equation}
    \label{Equation: log monomial operator}
    \bigl(\log(\cu{X}_{n,k})\psi\bigr)(z_1)
    := \frac{d}{dt}\left( \cu{X}_{tn, k} \psi\right) \left(z_1\right) \bigg|_{t=0}
    =\left(\frac{\sqrt{-1}}{k}\partial_{n_1}+\frac{\pi}{D}h(n_2,z_1)\right)\psi(z_1).
\end{equation}
Thus $\exp\bigl(t\log(\cu{X}_{n,k})\bigr)=\cu{X}_{tn,k}$ on
$\cu{S}_{\sqrt{-1}\bb{R}}(N_{1,\bb{C}})$ for every \(t\in\mathbb C\). 

\begin{lemma}\label{lem:conjugate by second mirror transform}
    Write $\log(\cu{X}_{n,k})(\psi \sqrt{|dz_1|}) = \left( \log(\cu{X}_{n,k})\psi \right) \sqrt{|dz_1|}$. We have
    $$\log(\cu{X}_{n,k})=(\Psi_{{\bf{s}}}^{(k)})^{-1}\circ\log(X_{n,k})\circ\Psi_{{\bf{s}}}^{(k)}.$$
\end{lemma}
\begin{proof}
    The proof is straightforward, so we leave it for the reader.
\end{proof}

\begin{proposition}\label{prop:Faddeev's gauge}
    We have
    $$\check{g}_{\gamma}^{(k)}\cdot s_{\mathrm{{\bf{s}}}}=\Phi_b^F\left(\frac{\log(X_{\gamma,k})}{2\pi b}\right)^{-1}s_{{\bf{s}}},$$
    where $b=(2kd_{\gamma}^{\vee})^{-1/2}$, and the identity is understood to be written in terms of the $\cu{A}_{\Gamma}$-mutated coordinate $\check{z}'$.
\end{proposition}
\begin{proof}
    We prove the equality under the assumption $|X_{\gamma,k}|<1$. The general case follows from analytic continuation. Recall that
    $$\check{g}_{\gamma}^{(k)}=\exp\left(\frac{\sqrt{-1}}{4k\pi d_{\gamma}^{\vee}}\til{L}(Z^{h(e_{\gamma},-)})\right)P_{\gamma}(X_{\gamma,k})$$
    and $X_{\gamma,k}^{2kd_{\gamma}^{\vee}}=Z^{h(e_{\gamma},-)}\Id$.
    In terms of the mutated coordinates $\check{z}'=\mu_{\gamma}(\check{z})$, we have
    \begin{align*}
        & (\check{g}_{\gamma}^{(k)}\cdot s_{\mathrm{{\bf{s}}}^{\vee}})(\check{z}')\\
        =\,&\exp\left(\frac{\sqrt{-1}}{4k\pi d_{\gamma}^{\vee}}\til{L}(Z^{h(e_{\gamma},-)})\right)P_{\gamma}(X_{\gamma,k})s_{{\bf{s}}^{\vee}}\left(\check{z}'+\frac{1}{2k\pi}\log(1+Z^{h(e_{\gamma},-)})d_{\gamma}e_{\gamma}\right)\\
        =\,&\exp\left(\frac{\sqrt{-1}}{4k\pi d_{\gamma}^{\vee}}\til{L}(Z^{h(e_{\gamma},-)})\right)P_{\gamma}(X_{\gamma,k})\\
        &\left(\exp\left(-\frac{\sqrt{-1}}{2\pi}\log(1+Z^{h(e_{\gamma},-)})\left(\log(X_{\gamma,k})-\frac{\pi}{2D}h(d_{\gamma}e_{\gamma},\check{z}')\right)\right)s_{{\bf{s}}^{\vee}}\right)(\check{z}')\\
        =\,&\exp\left(-\frac{\sqrt{-1}}{4k\pi d_{\gamma}^{\vee}}\left(\Li_2(-Z^{h(e_{\gamma},-)})+\frac{1}{2}\log(1+Z^{h(e_{\gamma},-)})\log(Z^{h(e_{\gamma},-)})\right)\right)P_{\gamma}(X_{\gamma,k})\\
        &\left(\exp\left(-\frac{\sqrt{-1}}{2\pi}\log(1+Z^{h(e_{\gamma},-)})\left(\log(X_{\gamma,k})-\frac{1}{4kd_{\gamma}^{\vee}}\log(Z^{h(e_{\gamma},-)})\right)\right)s_{{\bf{s}}^{\vee}}\right)(\check{z}')\\
        =\,&\left(\exp\left(-\frac{\sqrt{-1}}{4k\pi d_{\gamma}^{\vee}}\left(\Li_2(-Z^{h(e_{\gamma},-)})+2kd_{\gamma}^{\vee}\log(1+Z^{h(e_{\gamma},-)})\log(X_{\gamma,k})\right)\right)P_{\gamma}(X_{\gamma,k})s_{{\bf{s}}^{\vee}}\right)(\check{z}').        
    \end{align*}
    By the application \eqref{eqn:Faddeev DQ identity} of Theorem \ref{thm:Faddeev DQ identity} with
    $$M=1,\quad N=2kd_{\gamma}^{\vee} \in 2 \bb{Z},\quad u=\log(X_{\gamma,k}),$$
    the operator
    $$\exp\left(-\frac{\sqrt{-1}}{4k\pi d_{\gamma}^{\vee}}\left(\Li_2(-Z^{h(e_{\gamma},-)})+2kd_{\gamma}^{\vee}\log(1+Z^{h(e_{\gamma},-)})\log(X_{\gamma,k})\right)\right)P_{\gamma}(X_{\gamma,k})$$
    is exactly the reciprocal of the Faddeev's quantum dilogarithm $\Phi_b^F(u/2\pi b)$. 
    This proves the proposition.
\end{proof}

This proposition, together with Lemma \ref{lem:conjugate by second mirror transform}, suggests to define the A-side gauge action as
$$\psi_{{\bf{s}}^{\vee}}\mapsto\Phi_b^F\left(\frac{\log(\cu{X}_{\gamma,k})}{2\pi b}\right)^{-1}\psi_{{\bf{s}}^{\vee}}.$$
On the B-side, the corresponding expression is interpreted pointwise using matrix functional calculus. We now give a precise meaning to the A-side operator $\Phi_b^F\left(\frac{\log(\cu{X}_{\gamma,k})}{2\pi b}\right)^{-1}$ by constructing a suitable functional calculus for the differential operator $\log(\cu{X}_{\gamma,k})$.
From now on, we write $\cu{X}_{\gamma,k}^t = \cu{X}_{td_{\gamma}e_{\gamma},k}$ for $t \in \mathbb{R}$, and $d_{\gamma}e_{\gamma}=(e_1,e_2)\in N_1\oplus N_2$. The construction proceeds in the following two cases.

\textbf{Case (1):} Suppose $e_1 = 0$. In this case, by \eqref{Equation: log monomial operator}, $\log(\cu{X}_{\gamma,k})$ is multiplication by $\frac{\pi}{D} h(e_2, z_1) = \frac{\pi}{D} h(d_\gamma e_\gamma, z_1)$. Hence, for $\psi \in \cu{S}_{\sqrt{-1}\bb{R}}(N_{1, \bb{C}})$, we define
    \begin{equation}
        \left( \Phi_b^F\left(\frac{\log(\cu{X}_{\gamma,k})}{2\pi b}\right)^{-1}\psi \right)(z_1) := \Phi_b^F\left(\frac{1}{2\pi b}\frac{\pi}{D}h(d_\gamma e_\gamma,z_1)\right)^{-1}\, \cdot \psi\left(z_1\right).
    \end{equation}
    The resulting function is a meromorphic function on $N_{1, \bb{C}}$ and need not belong to $\cu{S}_{\sqrt{-1}\bb{R}}(N_{1,\bb{C}})$, since the meromorphic multiplier may introduce poles. It follows from the standard zero locations of $\Phi_b^F$ that poles of this resulting function must be contained in the hypersurface $1 + e^{2\pi k h(e_\gamma, z_1)} = 0$.

    \textbf{Case (2):} Suppose $e_1 \neq 0$. Then by \eqref{Equation: monomial operator} and the defining decay condition of $\cu{S}_{\sqrt{-1}\bb{R}}(N_{1,\bb{C}})$, for every $\psi\in\cu{S}_{\sqrt{-1}\bb{R}}(N_{1,\bb{C}})$, the function $t \mapsto
    (\cu{X}_{\gamma,k}^t\psi)(z_1)
    =
    (\cu{X}_{td_\gamma e_\gamma,k}\psi)(z_1)$ decays faster than every exponential as $|t|\to\infty$, locally uniformly in $z_1$. Its bilateral Laplace transform
    \begin{equation}
        \label{Equation: bilateral Laplace transform}
        \mathcal{B}_{\gamma, k}(\psi)(u, z_1) := \int_{\bb{R}}e^{-ut}\left(\cu{X}_{\gamma,k}^t\psi\right)(z_1)dt
    \end{equation}
    therefore converges absolutely and locally uniformly on $\bb{C}\times N_{1,\bb{C}}$, and defines a holomorphic function on this space. 
    Fourier inversion, together with differentiation under the integral sign, gives
    $$\frac{1}{2\pi\sqrt{-1}}\int_{u_0+\sqrt{-1}\bb{R}}u^j e^{tu} \, \mathcal{B}_{\gamma, k}(\psi)(u, z_1) \, du=((\log(\cu{X}_{\gamma,k}))^j \cu{X}_{\gamma,k}^t \psi)(z_1)$$
    for every $u_0\in\bb{R}$ and $j\in\bb{Z}_{\geq0}$ and $t \in \bb{R}$, where the contour is oriented upwards. This motivates defining the desired operator by inserting the multiplier $\Phi_b^F\left(\frac{u}{2\pi b}\right)^{-1}$ into the inversion formula.

    We claim that, for every $u_0 < 0$, there exist constants $C_{\gamma,k},\alpha_{\gamma,k}>0$ such that
    \begin{equation}
        \label{Equation: Fadeev decay}
        \left|\Phi_b^F\left(\frac{u}{2\pi b}\right)^{-1}\right|\leq C_{\gamma,k}e^{\alpha_{\gamma,k} |u|}, \quad \text{on the line } u_0+\sqrt{-1}\bb{R}.
    \end{equation}
    On other hand, the following estimate holds
        \[
\sup_{(\re (u), z_1)\in K}
\left|\mathcal B_{\gamma,k}(\psi)(u,z_1)\right| e^{\alpha|\im(u)|}
< \infty
\]
for every \(\alpha>0\) and every compact subset \(K\subset \mathbb{R} \times N_{1,\mathbb C}\). We defer the proof to Lemma \ref{Lemma: vertical decay} in the next section. These bounds ensure that the following integral converges absolutely and locally uniformly in $z_1$. We therefore define
\begin{equation}\label{eqn:Faddeev integral}
    \left( \Phi_b^F\left(\frac{\log(\cu{X}_{\gamma,k})}{2\pi b}\right)^{-1}\psi \right)(z_1) := \frac{1}{2\pi\sqrt{-1}} \int_{-1+\sqrt{-1}\bb{R}}\Phi_b^F\left(\frac{u}{2\pi b}\right)^{-1} \cu{B}_{\gamma, k} (\psi)(u, z_1) du.
\end{equation}
As we will show in Lemma \ref{lem:change of domain},
the integral is unchanged when the contour is replaced
by $u_0+\sqrt{-1}\mathbb R$ for any $u_0<0$.

We now prove the claimed growth estimate \eqref{Equation: Fadeev decay}. Fix $u_0 < 0$. As $u$ varies along $u_0+\sqrt{-1}\bb{R}$, the quantities $e^u$ and $e^{2kd_{\gamma}^{\vee} u}$ lie on the compact circles
$|w|=e^{u_0}<1$ and $|w|=e^{2kd_{\gamma}^{\vee} u_0}<1$, respectively.  
Applying \eqref{eqn:Faddeev DQ identity} with $M = 1$ and $N = 2kd_{\gamma}^{\vee} \in 2\bb{Z}$ yields
\begin{equation}\label{eqn:Faddeev QD on vertical line}
    \Phi_b^F\left(\frac{u}{2\pi b}\right)^{-1}=\exp\left(-\frac{\sqrt{-1}}{4kd_{\gamma}^{\vee}\pi}\Li_2(-e^{2kd_{\gamma}^{\vee}u})-\frac{\sqrt{-1}}{2\pi}u\log(1+e^{2kd_{\gamma}^{\vee}u})\right)P_\gamma(e^u).
\end{equation}
Here the dilogarithm and logarithm are evaluated using their
convergent power series, and $P_\gamma$ is interpreted using
its previously specified branch on the unit disk. Since these branches of $\Li_2(-w)$, $\log(1+w)$, and $P_\gamma(w)$ are holomorphic on the unit disk, compactness of the corresponding circles implies that $\Li_2(-e^{2kd_\gamma^\vee u})$, $\log(1+e^{2kd_\gamma^\vee u})$ and $P_\gamma(e^u)$ are bounded along $u_0+\sqrt{-1}\bb{R}$. 
This gives the claimed growth estimate.

In both cases, for all seed $\bf{s}$ and all $\psi \sqrt{|dz_1|} \in \cu{H}_{{\bf{s}}^{\vee}}^{(k)}$, we define
\begin{equation}
    \label{Equation: transition of quantum states}
    \bigl(\widehat{g}_{\gamma}^{(k)}\cdot \bigl(\psi \sqrt{|dz_1|} \bigr)\bigr)(z'_1):= \left( \Phi_b^F\left(\frac{\log(\cu{X}_{\gamma,k})}{2\pi b}\right)^{-1}\psi \right)(z'_1) \cdot \sqrt{|dz'_1|}.
\end{equation}
The right-hand side is interpreted as a holomorphic coefficient
function tensored with $\sqrt{|dz'_1|}$, on the largest open subset of $N_{1,\bb{C}}$ where that coefficient is holomorphic.

Let $U\subset\cu{A}_{\mu_\gamma(\mathbf{s})}$ be
the image of the maximal domain of $\mu_\gamma$.
We interpret $\check{g}_\gamma^{(k)}$ as sending
sections on $\cu{A}_{\mathbf{s}}$ to sections on
$U$, using the mutation to identify base points.
On the right-hand side below,
$\Psi_{\mu_\gamma(\mathbf{s})}^{(k)}$ denotes the formula \eqref{Equation: Weil-Brezin transform} applied
to the image of $\widehat{g}_\gamma^{(k)}$,
with values in local holomorphic sections on $U$.

\begin{proposition}
    Both compositions below are well defined as maps $\cu{H}_{{\bf{s}}^{\vee}}^{(k)} \to H^0(U, \check{E}^{(k)})$ and satisfy
    \begin{equation}\label{eqn:A side section}
    \check{g}_{\gamma}^{(k)}\circ\Psi_{\bf{s}}^{(k)}=\Psi_{\mu_{\gamma}(\bf{s})}^{(k)}\circ\widehat{g}_{\gamma}^{(k)}.
    \end{equation}
\end{proposition}
\begin{proof}
    The case $e_1=0$ follows easily from Proposition \ref{prop:Faddeev's gauge}, so it remains to consider $e_1\neq 0$.
    
    When $|e^u|<1$, by the formula \eqref{eqn:Faddeev DQ identity}, we can express the inverse of the Faddeev's quantum dilogarithm as
    $$\Phi_b^F\left(\frac{u}
    {2\pi b}\right)^{-1}=\sum_{j\geq 0}p_j(u)e^{ju},$$
    where each $p_j(u)$ is a polynomial in $u$. This follows from expanding each factor of the Faddeev's quantum dilogarithm into power series in $e^u$. For $|X_{\gamma,k}|<1$, we have
    $$\Phi_b^F\left(\frac{\log(X_{\gamma,k})}
    {2\pi b}\right)^{-1}=\sum_{j\geq 0}p_j(\log(X_{\gamma,k}))X_{\gamma,k}^j.$$
    By Lemma \ref{lem:conjugate by second mirror transform}, we have
    $$\Phi_b^F\left(\frac{\log(X_{\gamma,k})}
    {2\pi b}\right)^{-1}\circ\Psi_{\bf{s}}^{(k)}=\Psi_{\mu_{\gamma}(\bf{s})}^{(k)}\circ\sum_{j\geq 0}p_j(\log(\cu{X}_{\gamma,k}))\cu{X}_{\gamma,k}^j.$$
    Vertical exponential decay implies the infinite sum
    $$\sum_{j\geq 0}p_j(\log(\cu{X}_{\gamma,k}))\cu{X}_{\gamma,k}^j\psi_{{\bf{s}}^{\vee}}$$
    converges absolutely.
    We then have
    $$\Phi_b^F\left(\frac{\log(\cu{X}_{\gamma,k})}{2\pi b}\right)^{-1} \psi_{{\bf{s}}^{\vee}}= \sum_{j\geq 0}p_j(\log(\cu{X}_{\gamma,k}))\cu{X}_{\gamma,k}^j \psi_{{\bf{s}}^{\vee}}.$$
    This proves the identity for $|X_{\gamma,k}|<1$. The general case follows from analytic continuation.
\end{proof}

Then $(\Psi_{{\bf{s}}_w}^{(k)})_{w\in V(\mf{T})}$ gives the following mirror theorem

\begin{theorem}\label{thm:sec mirror theorem}
    The isomorphisms $(\Psi_{{\bf{s}}_w}^{(k)})_{w\in V(\mf{T})}$ induce an isomorphism
    $$\Psi^{(k)}:\Hom_A^0(L_0,\cu{B}_{cc}^{(k)})\xrightarrow{\sim} \Hom_B^0(\cu{O}_{\cu{A}_{\Gamma}},\check{\cu{B}}_{cc}^{(k)}).$$
\end{theorem}

The mirror theorem also allows us to explicitly realize Gukov-Witten brane quantization proposal for the Lagrangian brane $L_0\subset\cu{X}_{\Gamma^{\vee}}$. Define
$$\Hom_A^0(\cu{B}_{cc}^{(k)},\cu{B}_{cc}^{(k)})\otimes \Hom_A^0(L_0,\cu{B}_{cc}^{(k)})\to \Hom_A^0(L_0,\cu{B}_{cc}^{(k)})$$
on each dual seed chart $\cu{X}_{{\bf{s}}^{\vee}_w}$ by
$$e^{\frac{\pi}{D}h(n,z)}:\phi_{w} \mapsto \cu{X}_{n, k} \phi_{w}.$$

\begin{corollary}\label{cor:brane quantization for L_0}
    There is a commutation diagram
    \begin{center}
    \begin{tikzcd}
    \Hom_A^0(\cu{B}_{cc}^{(k)},\cu{B}_{cc}^{(k)})\otimes \Hom_A^0(L_0,\cu{B}_{cc}^{(k)}) \arrow{r}{} \arrow[swap]{d}{\Phi^{(k)}\otimes\Psi^{(k)}} & \Hom_A^0(L_0,\cu{B}_{cc}^{(k)}) \arrow{d}{\Psi^{(k)}} \\
    \Hom_B^0(\check{\cu{B}}_{cc}^{(k)},\check{\cu{B}}_{cc}^{(k)})\otimes \Hom_B^0(\cu{O}_{\cu{A}_{\Gamma}},\check{\cu{B}}_{cc}^{(k)}) \arrow{r}{} & \Hom_B^0(\cu{O}_{\cu{A}_{\Gamma}},\check{\cu{B}}_{cc}^{(k)})
    \end{tikzcd}
\end{center}
    where the vertical maps are isomorphisms, and the bottom horizontal arrow is given by the obvious action of $H^0(\cu{A}_{\Gamma},\End(\check{E}_{\Gamma}))$ on $H^0(\cu{A}_{\Gamma},\check{E}_{\Gamma})$. 
\end{corollary}

\section{Asymptotic expansion of the transition operator}\label{sec:asymptotic of Faddeev}

Just as quantum mutations deform classical mutations, we expect the transition maps between their modules to quantize the
classical mutations together with their lifts to $L^{\otimes k}$
given by the $A$-side gauge transformations. We examine this expectation
by studying the semiclassical action of $\widehat{g}_\gamma^{(k)}$
on a WKB state associated with the zero section
$\{x_2=0\}\subset N_{\bb{R}}\simeq T^*N_{1,\bb{R}}$. In the chosen
trivialization, the state has zero phase and $k$-independent amplitude
$\phi = \psi \sqrt{|dz_1|}$.


Our last main result gives the leading term of the transformed state at $x_1'$, where $(x_1',x_2')=\mu_\gamma(x_1,0)$. We write $g_\gamma(x)$ for $g_\gamma(x,0)$, its restriction to the positive locus, where $x\in N_{\bb R}$ and the angular
coordinate vanishes. Since the modified Rogers dilogarithm is real-valued on $\bb R_{>0}$, this restriction is
$$g_\gamma(x) = \exp\left(-\frac{d_{\gamma}^{\vee}\sqrt{-1}}{\pi}\til{L}(e^{\frac{\pi}{D}h(d_\gamma e_\gamma,x)})\right).$$

\begin{theorem}\label{thm:Faddeev asymptotic}
    Let $\phi \in \cu{H}_{{\bf{s}}_w^{\vee}}^{(k)}$,
    and, for $x_1\in N_{1,\bb R}$, set $x'=(x_1',x_2'):=\mu_\gamma(x_1,0)$. Then there exists $r>0$ such that, whenever $e^{\frac{\pi}{D}h(d_\gamma e_\gamma,x_1)}<r$, the following pointwise estimate holds as $k \to \infty$:
    \begin{equation}\label{eqn:Faddev approximation}
        (\widehat{g}_{\gamma}^{(k)}\cdot \phi)(x_1')
        = e^{-\frac{k\pi\sqrt{-1}}{2D}h(x_1',x_2')} \cdot (g_{\gamma}(x'))^k \cdot \phi (x_1)+O(k^{-1}).
    \end{equation}
\end{theorem}

\begin{remark}
    Formula \eqref{eqn:Faddev approximation} does not establish that the function component of $\widehat{g}_{\gamma}^{(k)}\cdot\phi$ belongs
    to $\cu{S}_{\sqrt{-1}\bb{R}}(N_{1,\bb{C}})$.
\end{remark}

We explain the WKB interpretation of the theorem and the role of the smallness condition $e^{\frac{\pi}{D}h(d_\gamma e_\gamma,x_1)}<r$. By \eqref{Equation: cluster symplectomorphism}, the first
component of $\mu_\gamma(x_1,0)$ defines a map
$x_1\mapsto x_1'(x_1)$ on $N_{1,\mathbb R}$.
Its differential at $x_1$ is
\[
    d(x_1')_{x_1}(v)
    =
    v-\frac{h(e_2,v)}{d_\gamma}
    \frac{e^{\frac{\pi}{D}h(d_\gamma e_\gamma,x_1)}}
         {1+e^{\frac{\pi}{D}h(d_\gamma e_\gamma,x_1)}}e_1,
    \qquad v\in N_{1,\mathbb R}.
\]
The rank-one determinant formula therefore gives
\[
    \det d(x_1')_{x_1}
    =
    1+\frac{h(e_1,e_2)}{d_\gamma}
    \frac{e^{\frac{\pi}{D}h(d_\gamma e_\gamma,x_1)}}
         {1+e^{\frac{\pi}{D}h(d_\gamma e_\gamma,x_1)}}.
\]
One role of choosing $r>0$ sufficiently small is to
ensure that this determinant is nonzero whenever
$e^{\frac{\pi}{D}h(d_\gamma e_\gamma,x_1)}<r$. Under this condition,
$x_1\mapsto x_1'(x_1)$ is a local diffeomorphism. Through its local inverse $x_1'\mapsto x_1(x_1')$, the second component $x_2'$
also becomes a function of $x_1'$. Thus the Lagrangian
image $\mu_\gamma(N_{1,\mathbb R}\times\{0\})$ is
locally the section $x_1'\mapsto(x_1',x_2'(x_1'))$. Under the symplectic identification $N_{\mathbb R} \to T^*N_{1,\mathbb R}$ given by $(x_1,x_2)\mapsto
    \left(x_1,\frac{1}{2D}h(x_2,-)\right)$, this section
is locally the graph of $d\varphi$ for a real-valued
function $\varphi$. Normalizing its additive constant by the gauge factor, we have
\[
    e^{-\frac{k\pi\sqrt{-1}}{2D}h(x_1',x_2')}
    (g_\gamma(x'))^k
    =
    e^{2\pi\sqrt{-1}k\varphi(x_1')}.
\]
Thus the combined exponential factors in
\eqref{eqn:Faddev approximation} form the WKB phase associated with this Lagrangian section.

We now prove the special case $e_1=0$; the case $e_1\neq 0$ will occupy the remaining section.

\begin{proof}
[The proof of Theorem \ref{thm:Faddeev asymptotic} for $e_1 = 0$] For each $k \in \mathbb{Z}_{>0}$, set $b=(2kd_{\gamma}^{\vee})^{-1/2}$. With $e_1=0$, we have $h(d_\gamma e_\gamma, x_1') = h(d_\gamma e_\gamma, x')$. By Lemma \ref{lem:scalar Faddeev along real line},
$$\log\Phi_b^F\left(\frac{1}{2\pi b}\frac{\pi}{D}h(d_\gamma e_\gamma,x_1')\right)=-\frac{kd_{\gamma}^{\vee}\sqrt{-1}}{\pi}\Li_2(-e^{\frac{\pi}{D}h(d_\gamma e_\gamma, x')})+O(k^{-1}).$$
Formula \eqref{Equation: cluster symplectomorphism} implies $h(d_\gamma e_\gamma, x) = h(d_\gamma e_\gamma, x')$ and hence $x_2' = -\frac{d_\gamma^\vee}{\pi}
    \log\left(1+e^{\frac{\pi}{D}h(d_\gamma e_\gamma,x')}\right)
    e_2$. Then
$$\frac{k\pi\sqrt{-1}}{2D}h(x_1',x_2')=\frac{kd_{\gamma}^{\vee}\sqrt{-1}}{\pi} \frac{1}{2}\log(1+e^{\frac{\pi}{D}h(d_\gamma e_\gamma, x')})\frac{\pi}{D}h(d_\gamma e_\gamma, x').$$
Using \eqref{Equation: mrdilog}, we get
$$\log\Phi_b^F\left(\frac{1}{2\pi b}\frac{\pi}{D}h(d_\gamma e_\gamma,x_1')\right)=\frac{kd_{\gamma}^{\vee}\sqrt{-1}}{\pi}\til{L}(e^{\frac{\pi}{D}h(d_\gamma e_\gamma, x')})+\frac{k\pi\sqrt{-1}}{2D}h(x_1',x_2')+O(k^{-1}).$$
This establishes the case $e_1=0$.
\end{proof}

The proof of Theorem \ref{thm:Faddeev asymptotic}
in the case $e_1\neq0$ uses the stationary phase approximation. Write $\phi = \psi \sqrt{|dz_1|}$. The action of $\widehat{g}_\gamma^{(k)}$ on the function component $\psi$ is given by
\begin{equation*}
    \left( \Phi_b^F\left(\frac{\log(\cu{X}_{\gamma,k})}{2\pi b}\right)^{-1}\psi \right)(x'_1) = -\frac{k}{2\pi} \int_{-1+\sqrt{-1}\bb{R}} \int_{\sqrt{-1}\bb{R}}\Phi_b^F\left(\frac{u}{2\pi b}\right)^{-1} e^{\sqrt{-1}ktu}\left(\cu{X}_{\gamma,k}^{-\sqrt{-1}kt}\psi \right)(x'_1)dt du.
\end{equation*}
This follows from \eqref{eqn:Faddeev integral} and
\eqref{Equation: bilateral Laplace transform} by the
substitution $t\mapsto-\sqrt{-1}kt$. Both contours are oriented upwards. For fixed $x_1'$, the integrand defines a meromorphic
$2$-form on $\bb{C}^2$.

Two preparatory steps are needed. First, we use the
semiclassical asymptotics of Faddeev's quantum
dilogarithm, away from its poles, to identify the phase
function and amplitude. Second, since the original
contour need not pass through the relevant critical
points, we justify the necessary contour deformations.

\subsection{Phase function}
Lemma \ref{lem:scalar Faddeev along real line} gives
the semiclassical expansion
    $$\log \Phi_b^F\left(\frac{u}{2\pi b}\right)=-\frac{\sqrt{-1}}{2\pi b^2}\Li_2(-e^u)+O(b^2) \quad \text{as } b \to 0^+$$
    on horizontal strips $|\im(u)|<\pi-\delta$,
where $\delta\in(0,\pi)$. For our contour-deformation
argument, we also need an expansion uniform on a
left half-plane, with no restriction on
$\im (u)$.

\begin{lemma}\label{lem:approximate Faddeev}
    Let $r>0$. For each $N\in\mathbb Z_{>0}$, set $b=\frac{1}{\sqrt{N}}$. Then, as $N\to\infty$,
    $$\log\Phi_b^F\left(\frac{u}{2\pi b}\right)=-\frac{\sqrt{-1} }{2\pi b^2}\Li_2(-e^u)+\frac{\sqrt{-1}}{2\pi}u\log(1+(-1)^N e^{Nu})+O(N^{-1}),$$
    uniformly on the half plane $\bb{R}_{\leq -r}+\sqrt{-1}\bb{R}$.
\end{lemma}
\begin{proof}
    Set $\zeta = e^{\pi\sqrt{-1}/N}$. Recall from Equation \eqref{eqn:Faddeev DQ identity} that
    $$\log\Phi_b^F\left(\frac{u}{2\pi b}\right)=\frac{\sqrt{-1}}{2\pi N}\Li_2(-(-1)^N e^{N u})+\frac{\sqrt{-1}}{2\pi}u\log(1+(-1)^N e^{N u})-\log(P_N(e^u; \zeta)).$$
    We have seen that the first term of the right hand side contributes an $O(e^{-N r})$-bound. It remains to show
    \begin{equation}
        \label{Equation: estimate of log cyclic}
        \log(P_N(e^u; \zeta)) - \frac{\sqrt{-1} N}{2\pi}\Li_2(-e^u) = O(N^{-1})
    \end{equation}
    uniformly for $\operatorname{Re}u\leq-r$ as
$N\to\infty$. Since $|e^u|\leq e^{-r}<1$, expanding each $\log(1+\zeta^{2j+1}e^u)$ in its power series gives
    \begin{align*}
        \log(P_N(e^u; \zeta))=
        \,\sum_{l=1}^{\infty}\frac{(-1)^{l+1}}{l}e^{l u}\sum_{j=0}^{N-1}\left(\frac{2j-N+1}{2N}\right) \zeta^{l(2j+1)}.
    \end{align*}
    The inner sum equals
    $$\sum_{j=0}^{N-1}\left(\frac{2j-N+1}{2N}\right)\zeta^{l(2j+1)}=\begin{dcases}
        \frac{\zeta^l}{\zeta^{2l}-1} = -\frac{\sqrt{-1}}{2\sin(\pi l/N)} & \text{ if }N\nmid\,l,\\
        0 & \text{ if }N|\,l.
    \end{dcases}$$
    Then using $\Li_2(-e^u) = \sum_{l=1}^{\infty}
    \frac{(-1)^l}{l^2} e^{l u}$, we split the left hand side of \eqref{Equation: estimate of log cyclic} as $\Sigma_1+\Sigma_2$, where
    \begin{align*}
    \Sigma_1
    &:=
    \frac{\sqrt{-1}}{2}
    \sum_{l=1}^{N/2}
    \frac{(-1)^l e^{l u}}{l}
    \left(
        \frac{1}{\sin(\pi l/N)}
        -\frac{N}{\pi l}
    \right),\\
    \Sigma_2
    &:=
    \frac{\sqrt{-1}}{2}
    \sum_{\substack{l>N/2\\N\nmid l}}
    \frac{(-1)^l e^{l u}}
         {l\sin(\pi l/N)}
    -
    \frac{\sqrt{-1}N}{2\pi}
    \sum_{l=N/2+1}^\infty
    \frac{(-1)^l e^{l u}}{l^2}.
\end{align*}
    The first sum requires no divisibility restriction, since $N\nmid l$ whenever $1\leq l\leq N/2$.
    
    For $x\in (0,\frac{\pi}{2}]$, the following elementary inequality holds:
    $$\left|\frac{1}{\sin(x)}-\frac{1}{x}\right|\leq\frac{\pi}{12}x.$$
    Puting $x= \pi l/N$ to this inequality for each $1 \leq l \leq N/2$ yields
    $$|\Sigma_1|\leq \sum_{l=1}^{N/2}
    \frac{\pi^2}{24N}|e^{l u} |\leq \frac{\pi^2}{24N}\sum_{l=1}^{N/2}e^{-l r}\leq\frac{\pi^2}{24N}\frac{e^{-r}}{1-e^{-r}}.$$
    When $N \nmid l$, we have $\left|\sin\left(\pi l/N\right)\right|\geq\sin\left(\pi/N\right)\geq2/N$. Therefore,
    \[
        |\Sigma_2| \leq \sum_{l =N/2+1}^\infty \left( \frac{1}{2} \frac{N/2}{l} + \frac{1}{\pi} \frac{N/2}{l^2} \right) |e^{l u} | \leq  \left(\frac{1}{2} + \frac{1}{\pi} \right)\sum_{l = N/2+1}^\infty e^{-l r} \leq \left(\frac{1}{2} + \frac{1}{\pi} \right) \frac{e^{-Nr/2}}{1-e^{-r}}.
    \]
    Combining the norm estimates of $\Sigma_1$ and $\Sigma_2$ yields \eqref{Equation: estimate of log cyclic}, which completes the proof of the lemma.
\end{proof}

Using the principal branch of $\Li_2$, define the holomorphic function
\begin{equation}
    S_{\gamma}(u,t;x_1'):=\frac{d_{\gamma}^{\vee}}{\pi}\Li_2(-e^u)+ut-\frac{\pi}{D}h\left(t e_2,x_1' + \frac{t}{2} e_1\right)
\end{equation}
on $\left\{u\in\mathbb C:e^u\notin(-\infty,-1]\right\}
\times\mathbb C$. This domain contains all $(u,t)\in\mathbb C^2$ satisfying either $\operatorname{Re}u<0$ or
$|\operatorname{Im}u|<\pi$. The three terms arise, respectively, from the dilogarithmic term in the semiclassical expansion of
$\log\Phi_b^F\left(\frac{u}{2\pi b}\right)^{-1}$, the factor
$e^{\sqrt{-1}ktu}$, and the exponential multiplier
in \eqref{Equation: monomial operator} for
$(\cu{X}_{\gamma,k}^{-\sqrt{-1}kt}\psi)(x_1')$. 
We take $S_{\gamma}(u,t;x_1')$ as the phase
function and defer verification of the required
amplitude estimates for the remaining factors.

\begin{lemma}\label{lem:Rogers phase}
    The function $S_{\gamma}(u,t;x_1')$ has a non-degenerate critical point $(u_0,t_0) \in \bb{R}^2$, where
    \begin{equation*}
\begin{split}
    u_0:=&\, \frac{\pi}{D}h(d_\gamma e_\gamma,x_1) = \frac{\pi}{D}h(d_\gamma e_\gamma,x'),\\
    t_0:=&\,\frac{d_{\gamma}^{\vee}}{\pi}\log(1+e^{u_0}).
\end{split}
\end{equation*}
    Moreover, its value at $(u_0, t_0)$ is given by
    $$S_{\gamma}(u_0,t_0;x_1')=-\frac{d_{\gamma}^{\vee}}{\pi}\til{L}(e^{\frac{\pi}{D}h(d_\gamma e_\gamma,x')})-\frac{\pi}{2D}h(x_1',x_2'),$$
    and the determinant of $\mathrm{Hess}(S_{\gamma})(u_0,t_0;x_1')$ is given by
$$\det(\mathrm{Hess}(S_{\gamma}(u_0,t_0;x_1')))=-\left(1+\frac{h(e_1,e_2)}{d_{\gamma}}\frac{e^{\frac{\pi}{D}h(d_\gamma e_\gamma,x_1)}}{1+e^{\frac{\pi}{D}h(d_\gamma e_\gamma,x_1)}}\right).$$
\end{lemma}
\begin{proof}
The partial holomorphic derivatives are
\begin{align*}
    \frac{\partial S_{\gamma}}{\partial u} =&\,t-\frac{d_{\gamma}^{\vee}}{\pi}\log(1+e^u),\\
    \frac{\partial S_{\gamma}}{\partial t} =&\,u-\frac{\pi}{D}h(e_2,x_1'+te_1).
\end{align*}
Hence, a critical point $(u, t)$ of $S_{\gamma}$ satisfies
\begin{align*}
    u = \frac{\pi}{D} h \left(e_2, x' + \frac{D}{\pi} \log (1 + e^u) e_\gamma \right) \quad \text{and} \quad t = \frac{d_\gamma^\vee}{\pi} \log (1 + e^u).
\end{align*}
A direct verification using \eqref{Equation: cluster symplectomorphism} shows that $(u, t) = (u_0,t_0)$ is a solution to these equations.

To check the non-degeneracy of $(u_0, t_0)$, we compute
\begin{align*}
    \frac{\partial^2 S_{\gamma}}{\partial u^2}(u_0, t_0)=-\frac{d_{\gamma}^{\vee}}{\pi} \frac{e^{u_0}}{1+e^{u_0}}, \qquad 
    \frac{\partial^2 S_{\gamma}}{\partial t^2}(u_0, t_0)= \frac{\pi}{D}h(e_1,e_2), \qquad \frac{\partial^2 S_{\gamma}}{\partial u \partial t}(u_0, t_0) = 1.
\end{align*}
The computation of $\det(\text{Hess}(S_{\gamma}(u_0,t_0;x_1')))$ follows immediately. Since $r > 0$ is chosen to be sufficiently small, our assumption $e^{\frac{\pi}{D}h(d_\gamma e_\gamma,x_1)} < r$ ensures that $\det(\text{Hess}(S_{\gamma}(u_0,t_0;x_1')))$ is non-zero. Therefore, the critical point $(u_0, t_0)$ is non-degenerate.

Using \eqref{Equation: mrdilog} and $e^{u_0} = e^{\frac{\pi}{D}h(d_\gamma e_\gamma,x')}$, the first term in the definition of $S_{\gamma}(u_0, t_0; x'_1)$ is given by
$$\frac{d_\gamma^\vee}{\pi}\Li_2(-e^{u_0})=-\frac{d_\gamma^\vee}{\pi}\til{L}(e^{u_0})-\frac{1}{2} t_0 u_0=-\frac{d_\gamma^\vee}{\pi}\til{L}(e^{\frac{\pi}{D}h(d_\gamma e_\gamma,x')})-\frac{1}{2} t_0 u_0.$$
Using $u_0 = \frac{\pi}{D} h(d_\gamma e_\gamma, x_1) = \frac{\pi}{D} h(e_2, x_1)$, $x'_1 = x_1 - t_0e_1$ and $x'_2 = -t_0 e_2$, the last term in the definition of $S_{\gamma}(u_0, t_0; x'_1)$ is given by
\begin{align*}
    -\frac{\pi}{D}h\left(t_0 e_2,x_1' + \frac{t_0}{2} e_1\right) = -\frac{1}{2} t_0u_0 + \frac{\pi}{D}h\left(t_0 e_2, \frac{1}{2}x_1-x_1' - \frac{t_0}{2} e_1\right) = -\frac{1}{2} t_0u_0 - \frac{\pi}{2D} h(x'_1, x'_2).
\end{align*}
Thus, summing the three terms in the definition of $S_{\gamma}(u_0, t_0; x'_1)$ gives its desired formula.
\end{proof}

\subsection{Contour deformation}
For any piecewise smooth functions $u_1,t_1:\bb{R}\to\bb{R}$, define
$$\cu{D}_{u_1,t_1}:=\left\{(u_1(\sigma)+\sqrt{-1}\sigma,t_1(\sigma)+\sqrt{-1}\tau)\,|\,(\sigma,\tau)\in\bb{R}^2\right\}.$$

\begin{lemma}\label{lem:change of domain}
    Let $u_1,t_1:\bb{R}\to\bb{R}$ be bounded piecewise smooth functions such that $u_1(\sigma)<0$ for all $\sigma\in\bb{R}$. Suppose $e_1\neq 0$ and $\psi \in \cu{S}_{\sqrt{-1}\bb{R}}(N_{1, \bb{C}})$. Then for all $z_1 \in N_{1, \bb{C}}$,
    \begin{equation}\label{eqn:Faddeev kernel}
    \left( \Phi_b^F\left(\frac{1}{2\pi b}\log(\cu{X}_{\gamma,k})\right)^{-1}\psi \right)(z_1)=\,-\frac{k}{2\pi}\iint_{(u,t)\in\cu{D}_{u_1,t_1}}\Phi_b^F\left(\frac{u}{2\pi b}\right)^{-1}e^{\sqrt{-1}ktu}\left(\cu{X}_{\gamma,k}^{-\sqrt{-1}kt}\psi \right)(z_1)dtdu.
    \end{equation}
\end{lemma}
\begin{proof}
    We first prove the statement assuming
    Lemmas \ref{Lemma: Bilateral Laplace transform}
    and \ref{Lemma: vertical decay}, which will be
    established below. Write
    $$u=u_1(\sigma)+\sqrt{-1}\sigma, \quad t=t_1(\sigma)+\sqrt{-1}\tau.$$
    For all $\sigma \in \bb{R}$, applying Lemma \ref{Lemma: Bilateral Laplace transform} with $t_0 = -k t_1(\sigma)$ and using the change of variables $t \mapsto -\sqrt{-1}kt$ give
    \begin{equation}
        \mathcal{B}_{\gamma, k}(\psi)(u, z_1) = -\sqrt{-1}k\int_{t_1(\sigma)+\sqrt{-1}\bb{R}}e^{\sqrt{-1}ktu}\left(\cu{X}_{\gamma,k}^{-\sqrt{-1}kt}\psi \right)(z_1)dt.
    \end{equation}
    where $\mathcal{B}_{\gamma, k}(\psi)$ is the bilateral Laplace transform given in \eqref{Equation: bilateral Laplace transform}.

    We consider the domain $D_T$ enclosed by the curve $u_1(\bb{R})+\sqrt{-1}\bb{R}$, the line $-1+\sqrt{-1}\bb{R}$ and the two horizontal lines with boundary points $-1\pm\sqrt{-1}T,u_1(T)\pm\sqrt{-1}T$ with $T>0$. Cauchy theorem implies
    $$\int_{\partial D_T}\Phi_b^F\left(\frac{u}{2\pi b}\right)^{-1} \mathcal{B}_{\gamma, k}(\psi)(u, z_1) du=0.$$
    It remains to prove that
    $$\lim_{T\to\infty}\int_{-1\pm\sqrt{-1}T}^{u(T)\pm\sqrt{-1}T}\Phi_b^F\left(\frac{u}{2\pi b}\right)^{-1} \mathcal{B}_{\gamma, k}(\psi)(u, z_1) du=0.$$
    We only handle the positive case, parametrizing the horizontal edge from $-1+\sqrt{-1}T$ to $u_1(T)+\sqrt{-1}T$ by
    $$u(s)=-1+s(1+u_1(T))+\sqrt{-1}T, \quad s \in [0, 1].$$
    Since $u_1$ is a bounded function, by an argument similar  to the proof of the estimate \ref{Equation: Fadeev decay}, we can show that there exist constants $\alpha,C>0$, independent of $s \in [0, 1]$ and $T>0$, such that
    $$\left|\Phi_b^F\left(\frac{u(s)}{2\pi b}\right)^{-1}\right|\leq C e^{\alpha T}.$$
    Now, we choose $\alpha'>\alpha$. By Lemma \ref{Lemma: vertical decay}, there exists a constant $C'>0$, again independent of $s \in [0, 1]$ and $T > 0$, such that $|\mathcal{B}_{\gamma, k}(\psi)(u(s), z_1)|\leq C' e^{-\alpha' T}$. Combining the estimates, we obtain
    $$\left|\int_{-1+\sqrt{-1}T}^{u_1(T)+\sqrt{-1}T}\Phi_b^F\left(\frac{u}{2\pi b}\right)^{-1} \mathcal{B}_{\gamma, k}(\psi)(u, z_1) du\right|\leq CC'|u_1(T)+1|e^{-(\alpha'-\alpha)T}\to 0$$
    as $T\to\infty$. Again, we used the fact that $u_1$ is a bounded function. This finishes the proof of the lemma.
\end{proof}

\begin{lemma}
    \label{Lemma: Bilateral Laplace transform}
        Let $e_1 \neq 0$, $\psi \in \cu{S}_{\sqrt{-1}\bb{R}}(N_{1, \bb{C}})$ and $t_0 \in \bb{R}$. Then for all $(u, z_1) \in \mathbb{C} \times N_{1, \bb{C}}$,
        \begin{equation}
        \mathcal{B}_{\gamma, k}(\psi)(u, z_1) = \int_{\bb{R} + \sqrt{-1}t_0} e^{-ut}\left(\cu{X}_{\gamma,k}^{t}\psi\right)(z_1)dt.
    \end{equation}
    \end{lemma}
    \begin{proof}
        Let $T>0$ be fixed. The integrand is holomorphic in variable $t$ in the rectangle $R_T$ with vertices $\pm T,\pm T + \sqrt{-1} t_0$. Cauchy theorem then implies $\int_{\partial R_T}e^{-ut}\left(\cu{X}_{\gamma,k}^{t}\psi\right)(z_1)dt=0$. It remains to claim that
        \begin{equation}
            \label{Equation: vertical edge}
            \lim_{T\to+\infty}\int_{\pm T}^{\pm T + \sqrt{-1}t_0}e^{-ut}\left(\cu{X}_{\gamma,k}^t\psi \right)(z_1)dt=0.
        \end{equation}
    We only prove this for the vertical edge from $T$ to $T+\sqrt{-1}t_0$, parametrized by $[0, 1] \ni s \mapsto t(s) := T+\sqrt{-1}st_0$, since the case for the other edge is similar. Under this parametrization,
    $$\int_{T}^{T + \sqrt{-1}t_0}e^{-ut}\left(\cu{X}_{\gamma,k}^t\psi \right)(z_1)dt=\int_0^1 t_0e^{-u t(s)}\left(\cu{X}_{\gamma,k}^{t(s)}\psi \right)(z_1)ds.$$
    We first note that $\left|e^{-u t(s)}\right|=e^{-\re(u) \cdot T} \cdot e^{st_0\im(u)}$. By \eqref{Equation: monomial operator},
    \begin{equation}
    (\cu{X}_{\gamma,k}^{t(s)} \psi)(z_1) =\, \exp\left(\frac{\pi}{D} h\left(t(s) e_2, z_1 + \frac{\sqrt{-1}}{2k} t(s) e_1 \right)\right) \psi\left(z_1+\frac{\sqrt{-1}}{k} t(s) e_1\right).
\end{equation}
Choose a constant $\beta > 0$ such that $\left|\frac{\pi}{D} h\left( e_2, \re (z_1) + \frac{s't_0}{k} e_1 \right)\right| \leq \beta$ for all $s' \in [0, 1]$. The modulus of the above exponential factor is then bounded by
\[
    e^{\beta T} \cdot \exp\left(-st_0 \cdot\frac{\pi}{D} h\left(e_2, \im (z_1) \right)\right).
\]
Choose a constant $R > 0$ such that $|\re (z_1)+\frac{s't_0}{k} e_1|\leq R$ for all $s' \in [0, 1]$. By the decay condition \eqref{Equation: exponential decay condition}, for any $\alpha>0$, we can find a constant $C_{\alpha,R}>0$, independent of $s \in [0, 1]$, such that
    $$\left| \psi\left(z_1+\frac{\sqrt{-1}}{k} t(s) e_1\right) \right|\leq C_{\alpha,R} \cdot e^{-\alpha T}.$$
    Choose $\alpha > 0$ such that $\alpha' := -\re (u) + \beta - \alpha < 0$. Combining all the estimates yields
    $$\left|t_0 e^{-ut(s)} \left(\cu{X}_{\gamma,k}^{t(s)} \psi \right)(z_1)\right|\leq e^{\alpha' T} \cdot t_0 C_{\alpha,R}  \exp\left(st_0 \left(\im (u)- \frac{\pi}{D} h\left(e_2, \im (z_1) \right)\right)\right).$$
    Since $\alpha' < 0$, the integral of the right-hand side over the vertical edge from $T$ to $T + \sqrt{-1}t_0$ tends to zero as $T \to +\infty$. Squeeze theorem then implies the equality \eqref{Equation: vertical edge} for the positive case. This proves our lemma.
    \end{proof}

    \begin{lemma}
        \label{Lemma: vertical decay}
        Let $e_1 \neq 0$ and $\psi \in \cu{S}_{\sqrt{-1}\bb{R}}(N_{1, \bb{C}})$. Then for every \(\alpha>0\) and every compact subset \(K\subset \mathbb{R} \times N_{1,\mathbb C}\),
        \[
\sup_{(\re (u), z_1)\in K}
\left|\mathcal B_{\gamma,k}(\psi)(u,z_1)\right| e^{\alpha|\im(u)|}
< \infty.
\]
    \end{lemma}
    \begin{proof}
        Without loss of generality, we only consider $K= K_0 \times K_1$ for a compact subset $K_0 \subset \mathbb{R}$ and a compact subset $K_1 \subset N_{1, \bb{C}}$. Fix $\alpha > 0$. Let $(u, z) \in \mathbb{C} \times N_{1, \bb{C}}$ such satisfies $\re(u) \in K_0$ and $z \in K_1$. Set $t_0 = -\alpha$ if $\im(u) \geq 0$; and set $t_0 = \alpha$ if $\im(u)<0$. By Lemma \ref{Lemma: Bilateral Laplace transform},
    \begin{equation}
        \mathcal{B}_{\gamma, k}(\psi)(u, z_1) = \int_{\bb{R}} e^{-u(t + \sqrt{-1}t_0)}\left(\cu{X}_{\gamma,k}^{t+\sqrt{-1}t_0}\psi\right)(z_1)dt.
    \end{equation}
    Fix $t \in \bb{R}$. Choose a constant $R_0 > 0$ such that $|\re (u') | \leq R_0$ for all $u' \in \mathbb{C}$ with $\re (u') \in K_0$. Then
    $$|e^{-u(t + \sqrt{-1}t_0)}| \leq e^{t_0 \im (u)} \cdot e^{R_0|t|}.$$
    On the other hand, by \eqref{Equation: monomial operator},
    \begin{equation*}
    (\cu{X}_{\gamma,k}^{t + \sqrt{-1}t_0} \psi)(z_1) =\, \exp\left(\frac{\pi}{D} h\left((t + \sqrt{-1}t_0) e_2, z_1 + \frac{\sqrt{-1}}{2k} (t + \sqrt{-1}t_0) e_1 \right)\right) \psi\left(z_1+\frac{\sqrt{-1}}{k} (t + \sqrt{-1}t_0) e_1\right).
\end{equation*}
Choose constants $R_1, C_1 > 0$ such that for all $z'_1 \in K_1$ and all $\tau \in \{-\alpha, \alpha\}$,
\[
    \left|\frac{\pi}{D} h\left( e_2, \re (z'_1) + \frac{\tau}{k} e_1 \right) \right| \leq R_1 \quad \text{and} \quad \exp\left(-\tau \cdot\frac{\pi}{D} h\left(e_2, \im (z'_1) \right)\right) \leq C_1.
\]
The modulus of the above exponential factor is then bounded by $C_1 \cdot e^{R_1|t|}$. Choose a constant $\alpha_1 > 0$ such that $\alpha_1 > R_0 + R_1$. By the decay condition \eqref{Equation: exponential decay condition}, there exists a constant $C_2>0$ such that for all $z'_1 \in K_1$, $t \in \bb{R}$ and $\tau \in \{-\alpha, \alpha\}$,
    $$\left| \psi\left(z'_1+\frac{\sqrt{-1}}{k} (t + \sqrt{-1}\tau) e_1\right) \right|\leq C_2 \cdot e^{-\alpha_1 | t |}.$$
    The integral $\int_{\bb{R}} e^{(R_0+R_1-\alpha_1)|t|} dt$ converges and hence there exists a constant $C > 0$, independent of $u \in K_0$ and $z_1 \in K_1$, such that
    $$|\mathcal{B}_{\gamma, k}(\psi)(u, z_1)|\,e^{\alpha|\im(u)|}\leq C \cdot e^{t_0 \im(u)+\alpha |\im(u)|} = C.$$
    This completes the proof.
    \end{proof}

\subsection{Stationary phase approximation}
We continue the proof of Theorem \ref{thm:Faddeev asymptotic} in the case $e_1 \neq 0$. We aim to construct bounded piecewise smooth functions $u_1,t_1:\bb{R}\to\bb{R}$, with $u_1(0) = u_0$ and $t_1(0) = t_0$, such that
\begin{enumerate}
    \item $\cu{D}_{u_1,t_1}$ contains $(u_0, t_0)$ and $(u_0, t_0)$ is the unique critical point of $S_\gamma$ in $\cu{D}_{u_1,t_1}$ which is a global minimum of $\im \left( S_\gamma \right) |_{\cu{D}_{u_1,t_1}}$, and
    \item The term
    $$e^{-k\im(S_{\gamma}(u,t;x_1'))}\exp\left(-\frac{\sqrt{-1}}{2\pi}u\log(1+e^{2kd_{\gamma}^{\vee}u})\right)\psi_{{\bf{s}}^{\vee}}(x_1'+te_1)$$
    has an exponential decay in both $|u|$ and $\im(t)$ so that the stationary phase approximation of the oscillatory integral \eqref{eqn:Faddeev kernel} with complex phase $S_{\gamma}(u,t;x_1')$ localizes at the stationary point.
\end{enumerate}

We start with analysing the first required condition. By Lemma \ref{lem:Rogers phase}, the critical value $S_{\gamma}(u_0,t_0;x_1')$ is a real number, hence its imaginary part is zero.
Parametrize $\cu{D}_{u_1,t_1}$ by
$$u=u_1(\sigma)+\sqrt{-1}\sigma,\quad t=t_1(\sigma)+\sqrt{-1}\tau,$$
for $(\sigma, \tau) \in \bb{R}^2$. A direct computation gives
\begin{align*}
    \im \left( S_{\gamma}(u,t;x_1') \right)
    =&\frac{d_{\gamma}^{\vee}}{\pi}\im (\Li_2(-e^u))+ \sigma t_1(\sigma)+\tau \left( (u_1(\sigma) - u_0) + \frac{\pi}{D}h\left(e_1,e_2 \right) (t_1(\sigma)-t_0) \right).
\end{align*}
Since $\tau$ ranges over all of $\bb{R}$,
non-negativity of $\im S_\gamma$ on
$\cu{D}_{u_1,t_1}$ requires the coefficient of
$\tau$ to vanish. Together with
$u_1(0)=u_0$ and $t_1(0)=t_0$, this allows us
to write
\begin{equation}
    u_1(\sigma) = u_0 - \frac{\pi}{D}h\left(e_1,e_2 \right) F(\sigma), \qquad t_1(\sigma) = t_0 + F(\sigma).
\end{equation}
where $F:\bb{R}\to\bb{R}$ is bounded and
piecewise smooth, with $F(0)=0$. It remains
to choose $F$ so that
\[
    \frac{d_\gamma^\vee}{\pi}\im(\Li_2(-e^u))
    +\sigma t_1(\sigma)\geq0.
\]

For this purpose, define the non-negative,
continuous, piecewise smooth function
\[
f(\sigma):=
\begin{dcases}
    \sigma^2, & |\sigma|\leq1,\\
    |\sigma|, & |\sigma|\geq1,
\end{dcases}
\]
and set $F(\sigma):=f(\sigma)/\sigma$ for
$\sigma\neq0$, extended continuously by
$F(0)=0$. Since $|F(\sigma)|\leq1$, the
resulting functions $u_1$ and $t_1$ are bounded.
Moreover, $u_1(\sigma)\leq u_0+\frac{\pi}{D}|h(e_1,e_2)|$. Thus, if $Z^{d_\gamma e_\gamma}(x')=e^{u_0}$
is sufficiently small, there exists
$r_{u_0}>0$ such that
$u_1(\sigma)\leq-r_{u_0}$ for every
$\sigma\in\bb{R}$. On this contour,
$$\im(S_{\gamma}(u,t;x_1'))=\frac{d_{\gamma}^{\vee}}{\pi}\im(\Li_2(-e^u))+t_0\sigma+f(\sigma).$$





\begin{lemma}\label{lem:task 1 and 2}
    There exists constants $c_{u_0},c'_{u_0},C_{u_0}>0$ such that
    $$\im(S_{\gamma}(u,t;x_1'))\geq c_{u_0}f(\sigma)\geq 0,$$
    and that for all $(u,t)\in\cu{D}_{u_1,t_1}$,
    $$\left|e^{-k\im(S_{\gamma}(u,t;x_1'))}\exp\left(-\frac{\sqrt{-1}}{2\pi}u\log(1+e^{2kd_{\gamma}^{\vee}u})\right)\right|\leq C_{u_0}e^{-kc_{u_0}'f(\sigma)}.$$
\end{lemma}
\begin{proof}
    Write
    $$\im \left( S_{\gamma}(u,t;x_1') \right)=\frac{d_{\gamma}^{\vee}}{\pi}\im\left(\Li_2(-e^u)-\Li_2(-e^{u_0+\sqrt{-1}\sigma})\right)+\left( \frac{d_{\gamma}^{\vee}}{\pi} \im(\Li_2(-e^{u_0+\sqrt{-1}\sigma}))+t_0\sigma\right)+f(\sigma).$$
    We estimate the absolute values of the first two terms
by $c_{u_0}^{(1)}f(\sigma)$ and
$c_{u_0}^{(4)}f(\sigma)$, respectively, with constants
$c_{u_0}^{(1)}$ and $c_{u_0}^{(4)}$ independent of $\sigma$. We show that their sum $c_{u_0}^{(1)}+c_{u_0}^{(4)} < 1$ for sufficiently negative $u_0$, so that the final term dominates these contributions.

    To estimate the first term, we use the mean value theorem. For any $v=v_1+\sqrt{-1}\sigma$ with $\re(v)$ between $u_0,u_1(\sigma)<0$,
    $$\left|\frac{d}{dv_1}\im(\Li_2(-e^v))\right|=\left|\log(1+e^v)\right|\leq\sum_{j=1}^{\infty}\frac{e^{jv_1}}{j}|\sin(j\sigma)|\leq\sum_{j=1}^{\infty}e^{jv_1}|\sigma|=\frac{e^{v_1}}{1-e^{v_1}} |\sigma|.$$
    Thus
    $$\left|\frac{d_{\gamma}^{\vee}}{\pi}\im\left(\Li_2(-e^u)-\Li_2(-e^{u_0+\sqrt{-1}\sigma})\right)\right|\leq \frac{e^{v_1}}{1-e^{v_1}} |\sigma|\cdot \frac{d_{\gamma}^{\vee}}{\pi}|u_1(\sigma)-u_0|=\frac{|h(e_1,e_2)|e^{v_1}}{d_{\gamma}(1-e^{v_1})}f(\sigma)=c_{u_0}^{(1)}f(\sigma).$$

    For the second term, observe that
    $$\frac{d_{\gamma}^{\vee}}{\pi}\im(\Li_2(-e^{u_0+\sqrt{-1}\sigma)}))+t_0\sigma=\sigma \frac{d_{\gamma}^{\vee}}{\pi}\int_0^1\log\left(\frac{1+e^{u_0}}{|1+e^{u_0+\sqrt{-1}\sigma t}|}\right)dt.$$

    We have two cases:
    If $|\sigma|\geq 1$, then
    $$0\leq |\sigma|\frac{d_{\gamma}^{\vee}}{\pi}\log\left(\frac{1+e^{u_0}}{|1+e^{u_0+\sqrt{-1}\sigma t}|}\right)\leq |\sigma|\frac{d_{\gamma}^{\vee}}{\pi}\log\left(\frac{1+e^{u_0}}{1-e^{u_0}}\right)=c_{u_0}^{(2)}f(\sigma).$$
    If $|\sigma|\leq 1$, we have
    $$\frac{d_{\gamma}^{\vee}}{\pi}\log\left(\frac{1+e^{u_0}}{|1+e^{u_0+\sqrt{-1}\sigma t}|}\right)=\frac{d_{\gamma}^{\vee}}{2\pi}\log\left(1+\frac{2e^{u_0}(1-\cos(\sigma t))}{|1+e^{u_0+\sqrt{-1}\sigma t}|^2}\right)\leq\frac{d_{\gamma}^{\vee}}{\pi}\frac{e^{u_0}(1-\cos(\sigma t))}{|1+e^{u_0+\sqrt{-1}\sigma t}|^2}\leq\frac{d_{\gamma}^{\vee}e^{u_0}}{2\pi(1-e^{u_0})^2}t^2\sigma^2.$$
    Integrating and using $|\sigma| \leq 1$, we get
    $$|\sigma|\frac{d_{\gamma}^{\vee}}{\pi}\int_0^1\log\left(\frac{1+e^{u_0}}{|1+e^{u_0+\sqrt{-1}\sigma t}|}\right)dt\leq\frac{d_{\gamma}^{\vee}e^{u_0}}{6\pi(1-e^{u_0})^2}\sigma^2=c_{u_0}^{(3)}f(\sigma).$$
    According to the definition of $f$, in any case, we have
    $$0\leq\frac{d_{\gamma}^{\vee}}{\pi}\int_0^1\log\left(\frac{1+e^{u_0}}{|1+e^{u_0+\sqrt{-1}\sigma t}|}\right)dt\leq c_{u_0}^{(4)} f(\sigma).$$
    Note that as $u_0\to-\infty$, the constants $c_{u_0}^{(1)},c_{u_0}^{(2)},c_{u_0}^{(3)},c_{u_0}^{(4)}\to 0$. Thus we can choose $u_0$ small enough so that
    $$c_{u_0}:=1-c_{u_0}^{(1)}-c_{u_0}^{(4)}>0.$$
    This proves
    $$\im(S_{\gamma}(u,t;x_1'))\geq c_{u_0} f(\sigma)\geq 0.$$

    For the second estimate, let
    $$-r_0:=\sup_{\sigma\in\bb{R}}u_1(\sigma)<0.$$
    Then we have
    $$\left|\exp\left(-\frac{\sqrt{-1}}{2\pi}u\log(1+e^{2kd_{\gamma}^{\vee}u})\right)\right|\leq\exp\left(-\frac{|u|}{2\pi}\log(1-e^{2kd_{\gamma}^{\vee}u_1(\sigma)})\right)\leq\exp\left(-\frac{r_{u_0}+|\sigma|}{2\pi}\log(1-e^{-2kd_{\gamma}^{\vee}r_{u_0}})\right).$$
    Using the elementary fact $|\sigma|\leq 1+f(\sigma)$ for all $\sigma\in\bb{R}$, we have
    \begin{align*}
        \left|\exp\left(-\frac{\sqrt{-1}}{2\pi}u\log(1+e^{2kd_{\gamma}^{\vee}u})\right)\right|\leq &\,\exp\left(-\frac{r_{u_0}+1+f(\sigma)}{2\pi}\log(1-e^{-2kd_{\gamma}^{\vee}r_{u_0}})\right)\\
        \leq &\,C_{u_0}\exp\left(-\frac{\log(1-e^{-2kd_{\gamma}^{\vee}r_{u_0}})}{2\pi}f(\sigma)\right).
    \end{align*}
    Combining with the estimate for $\im(S_{\gamma}(u,t;x_1'))$, we have
    \begin{align*}
        \left|e^{-k\im(S_{\gamma}(u,t;x_1'))}\exp\left(-\frac{\sqrt{-1}}{2\pi}u\log(1+e^{2kd_{\gamma}^{\vee}u})\right)\right|\leq &\,C_{u_0}\exp\left(\left(-kc_{u_0}-\frac{\log(1-e^{-2kd_{\gamma}^{\vee}r_{u_0}})}{2\pi}\right)f(\sigma)\right)\\
        \leq &\,C_{u_0}\exp\left(-k\left(c_{u_0}+\frac{\log(1-e^{-2d_{\gamma}^{\vee}r_{u_0}})}{2\pi}\right)f(\sigma)\right)
    \end{align*}
    Recall that $c_{u_0}\to 1$ as $u_0\to-\infty$, while $\log(1-e^{-2d_{\gamma}^{\vee}r_{u_0}})\to 0$ as $u_0\to-\infty$ because $r_{u_0}\to\infty$. By choosing $u_0$ small enough, we have
    $$-k\left(c_{u_0}+\frac{\log(1-e^{-2d_{\gamma}^{\vee}r_{u_0}})}{2\pi}\right)<0.$$
    This complete the proof of the second estimate.
\end{proof}


We then have

\begin{lemma}
    The point $(u_0,t_0)$ is the unique critical point of
    $S_\gamma(u,t;x'_1)$ at which $\im \, S_\gamma(u,t;x'_1)$ attains its global
    minimum on $\cu{D}_{u_1,t_1}$.
\end{lemma}
\begin{proof}
By Lemma \ref{lem:task 1 and 2}, we see that $(u_0,t_0)$ is a global minimum of $\im \, S_{\gamma}(u,t;x_1')$ with $\im(S_{\gamma}(u_0,t_0;x_1'))=0$. If a critical point $(u, t)$ of $S_{\gamma}(u,t;x_1')$ is a global minimum $\im\, S_{\gamma}(u,t;x_1')$, then by Lemma \ref{lem:task 1 and 2} again, we must have $\sigma=0$. Hence $u=u_0$ and $t=t_0+\sqrt{-1}\tau$. Thus
$$0=\partial_uS_{\gamma}(u_0,t_0+\sqrt{-1}\tau;x_1')=t_0+\sqrt{-1}\tau-\frac{d_{\gamma}^{\vee}}{\pi}\log(1+e^{u_0})=\sqrt{-1}\tau,$$
giving us $\tau=0$ and so $t=t_0$. This proves uniqueness.
\end{proof}

\begin{proof}[The proof of Theorem \ref{thm:Faddeev asymptotic} for $e_1 \neq 0$]
We would like to apply the complex stationary phase approximation to
\eqref{eqn:Faddeev kernel} in the variables
$(\sigma,\tau)$ with complex phase $S_{\gamma}(u(\sigma, \tau),t(\sigma, \tau);x_1')$. We first compute that
\begin{align*}
    &\text{Hess}_{(\sigma,\tau)}(-\sqrt{-1}S_{\gamma})(0,0;x_1')\\
    =&\,\begin{pmatrix}
    \displaystyle{-\frac{d_{\gamma}^{\vee}\sqrt{-1}}{\pi}\frac{e^{u_0}}{1+e^{u_0}}\left(1+\frac{\pi\sqrt{-1}}{D}h(e_1,e_2)\right)^2}+2+\frac{\pi\sqrt{-1}}{D}h(e_1,e_2) & \sqrt{-1}\\
    \sqrt{-1} & \displaystyle{\frac{\pi\sqrt{-1}}{D}h(e_1,e_2)}
\end{pmatrix}.
\end{align*}
Taking determinant, we have
$$\det\left(\text{Hess}_{(\sigma,\tau)}(-\sqrt{-1}S_{\gamma})(0,0;x_1')\right)=\left(1+\frac{h(e_1,e_2)}{d_{\gamma}}\frac{e^{u_0}}{1+e^{u_0}}\right)\left(1+\sqrt{-1}\frac{\pi}{D}h(e_1,e_2)\right)^2.$$
The square-root
$$\sqrt{\det\left(\text{Hess}_{(\sigma,\tau)}(-\sqrt{-1}S_{\gamma})(0,0;x_1')\right)}$$
is defined to be the product of the principal square-root of its eigenvalues. Let's compute it. The real part of $\text{Hess}_{(\sigma,\tau)}(-\sqrt{-1}S_{\gamma})(0,0;x_1')$ is given by
$$\begin{pmatrix}
    2\left(1+\displaystyle{\frac{h(e_1,e_2)}{d_{\gamma}}\frac{e^{u_0}}{1+e^{u_0}}}\right) & 0\\
    0 & 0
\end{pmatrix}.$$
If $v=(a,b)\in\bb{C}^2$ is an eigenvector of $\text{Hess}_{(\sigma,\tau)}(-\sqrt{-1}S_{\gamma})(0,0;x_1')$ with eigenvalue $\lambda$, then
$$\re(\lambda)\|v\|^2=2\left(1+\displaystyle{\frac{h(e_1,e_2)}{d_{\gamma}}\frac{e^{u_0}}{1+e^{u_0}}}\right)|a|^2\geq 0,$$
as long as $e^{u_0}$ is small. Thus, any eigenvalues of $\text{Hess}_{(\sigma,\tau)}(-\sqrt{-1}S_{\gamma})(0,0;x_1')$ has non-negative real part. Hence the product of the principal square-root of its eigenvalues continue to have non-negative real part, and therefore,
\begin{align*}
    \sqrt{\det\left(\text{Hess}_{(\sigma,\tau)}(-\sqrt{-1}S_{\gamma})(0,0;x_1')\right)}=&\,\sqrt{1+\frac{h(e_1,e_2)}{d_{\gamma}}\frac{e^{u_0}}{1+e^{u_0}}}\left(1+\sqrt{-1}\frac{\pi}{D}h(e_1,e_2)\right)\\
    =&\,\sqrt{-\det\left(\text{Hess}(S_{\gamma})(u_0,t_0;x_1')\right)}\left(1+\sqrt{-1}\frac{\pi}{D}h(e_1,e_2)\right).
\end{align*}

Let $\chi\in C_c^\infty(\bb{C}^2)$ satisfy
$0\leq\chi\leq1$ and $\chi=1$ near the critical point
$(u_0,t_0)$. We take its support sufficiently small that
\[
    \operatorname{supp}\chi
    \subset
    \{(u,t)\in\bb{C}^2:
      |\operatorname{Im}u|<\pi-\delta\}
\]
for some $\delta\in(0,\pi)$. We decompose the integral \eqref{eqn:Faddeev kernel} with $z_1 = x'_1$ as 
\[
    \left( \Phi_b^F\left(\frac{1}{2\pi b}\log(\cu{X}_{\gamma,k})\right)^{-1}\psi \right)(x_1') = I_1(x_1') + I_2(x_1'),
\]
where $I_1(x_1')$ and $I_2(x_1')$ are obtained by inserting $\chi(u,t)$ and $1-\chi(u,t)$, respectively, into the integrand. Then by Lemma \ref{lem:scalar Faddeev along real line} and the complex stationary phase approximation, we obtain
\begin{align*}
    I_1(x'_1) =& \,
    -\frac{k}{2\pi} \iint_{(u,t)\in\cu{D}_{u_1,t_1}} e^{\sqrt{-1}kS_\gamma(u,t;x'_1)} \chi(u,t)
    \psi(x'_1+te_1)\bigl(1+O(k^{-1})\bigr) dtdu\\
    =& \,\left(-\frac{k}{2\pi}\right)\left(-\frac{2\pi}{k}\right)\frac{\exp\left(\sqrt{-1}kS_{\gamma}(u_0,t_0;x_1')\right)}{\sqrt{-\det\left(\text{Hess}(S_{\gamma})(u_0,t_0;x_1')\right)}} \psi(x_1)+O(k^{-1}).
\end{align*}
Here we used $x_1'+t_0e_1 = x_1$ by \eqref{Equation: cluster symplectomorphism}, whence $\phi(x_1'+t_0e_1) = \psi(x_1)$. 
The minus sign of the factor $-2\pi/k$ comes from the Jacobian
$$dtdu=-\left(1+\sqrt{-1}\frac{\pi}{D}h(e_1,e_2)\right)d\tau d\sigma.$$
By Lemma \ref{lem:Rogers phase},
$$\exp (\sqrt{-1} k S_{\gamma}(u_0,t_0;x_1')) = (g_\gamma(x'))^k \cdot e^{-\frac{k\pi\sqrt{-1}}{2D}h(x_1',x_2')}.$$


Finally, the second estimate in Lemma \ref{lem:task 1 and 2} gives
\[
    I_2(x'_1)=O\left(\frac{1}{k}e^{-c_{u_0}'k}\right)\leq O(k^{-1})
\]
Since $(\widehat{g}_{\gamma}^{(k)}\cdot \phi)(x_1') = (I_1(x_1') + I_2(x_1')) \sqrt{|dz_1'|}$, this completes the proof of Theorem \ref{thm:Faddeev asymptotic}.
\end{proof}

	\bibliographystyle{amsplain}
	\bibliography{References}

\end{document}